\documentclass[a4paper,onecolumn,11pt]{quantumarticle}
\pdfoutput=1
\usepackage[utf8]{inputenc}
\usepackage[english]{babel}
\usepackage[T1]{fontenc}
\usepackage{amsmath, amssymb}
\usepackage{hyperref}
\usepackage{ulem}

\usepackage{cite}
\usepackage{lipsum}
\usepackage{mathrsfs}

\usepackage{bm}
\usepackage{verbatim}
\usepackage[numbers]{natbib}

\newcommand{\ket}[1]{\ensuremath{|#1\rangle}}
\newcommand{\bra}[1]{\ensuremath{\langle #1|}}
\newcommand{\braket}[2]{\ensuremath{\langle #1|#2\rangle}}
\newcommand{\ketbra}[1]{\ket{#1}\bra{#1}}

\newcommand{\ev}[1]{\ensuremath{\mathop{\mathbb{E}}_{#1}}}

\newcommand{\sket}[1]{\ensuremath{|#1\rangle\!\rangle}}
\newcommand{\sbra}[1]{\ensuremath{\langle\!\langle #1|}}
\newcommand{\sbraket}[2]{\ensuremath{\langle\!\langle #1|#2\rangle\!\rangle}}

\newtheorem{theorem}{Theorem}
\newtheorem{lemma}{Lemma}

\begin{document}

\title{Replica theory of quantum resource-induced deep thermalization transitions}

\author{Xiaozhou Feng}
\affiliation{Department of Physics, The University of Texas at Austin, Austin, TX 78712, USA}
\affiliation{Department of Mechanical Engineering $\&$ Department of Physics, University of Washington, Seattle, WA 98195, USA}
\email{xzfengphys@gmail.com}

\author{Chang Liu}
\affiliation{Department of Physics, National University of Singapore, Singapore 117551}
\affiliation{Centre for Quantum Technologies, National University of Singapore,   Singapore 117543}

\author{Zihan Cheng}
\affiliation{Department of Physics, National University of Singapore, Singapore 117551}
\affiliation{Centre for Quantum Technologies, National University of Singapore,   Singapore 117543}

\author{Romain Vasseur}
\affiliation{Department of Theoretical Physics, University of Geneva, 24 quai Ernest-Ansermet, 1211 Gen\`eve, Switzerland}

\affiliation{Geneva Quantum Center, University of Geneva}
\author{Wen Wei Ho}
\affiliation{Department of Physics, National University of Singapore, Singapore 117551}
\affiliation{Centre for Quantum Technologies, National University of Singapore,   Singapore 117543}

\author{Matteo Ippoliti}
\affiliation{Department of Physics, The University of Texas at Austin, Austin, TX 78712, USA}
\email{ippoliti@utexas.edu}

\maketitle

\begin{abstract}
Measuring part of a quantum many-body system leaves an ensemble of states on the unmeasured subsystem. Under chaotic dynamics, these projected ensembles typically approach universal maximum-entropy distributions, a phenomenon called deep thermalization. However, dynamics that conserves a quantum resource (such as coherence or magic) may evade this outcome: resource injected in the system by the input state and measurement basis may fail to localize in the unmeasured subsystem, leaving an ensemble of resource-free states that violates the maximum-entropy principle of deep thermalization. Here we develop a replica theory of these transitions, mapping them onto the statistical mechanics of a single effective spin valued in a commutant algebra of the resource-free unitary subgroup. For coherence and magic, we identify the ground state energy of the spin model at all replica numbers and find a level crossing between resourceful and resource-free configurations at a universal threshold in the injected resource. The transition is first-order, with the standard finite size scaling exponent $\nu = 1$ broadened to $\nu = 2$ by two independent sources of fluctuations; this explains the distinct exponents previously observed in different microscopic models of the coherence transition. 
For imaginarity, the same approach shows that the resource localizes smoothly, with no transition. These results are a rare instance of an information transition in post-measurement states with an analytically tractable replica limit.
\end{abstract}

\tableofcontents


\section{Introduction \label{sec:intro}}

\subsection{Motivation and background} \label{subsec:background}
Programmable quantum simulators offer a new level of experimental access to the dynamics of quantum many-body systems. Through granular measurements of individual degrees of freedom, one can probe not only local expectation values, but also non-local, conditional correlations in a system, revealing new universal phenomena both in and out of equilibrium. Deep thermalization~\cite{MarkEtAl2026} is one such phenomenon: it describes the emergence of universality in wavefunction distributions on a subsystem obtained by conditioning on measurement outcomes of its complement. These post-measurement wavefunctions, weighted by the corresponding Born probabilities, form the \textit{projected ensemble} (PE)~\cite{choi2023preparing,Cotler2023StateDesigns}. At late times under chaotic dynamics, it has been shown that the PE approaches universal forms dictated by a maximum-entropy principle~\cite{mark_maximumentropy_2024,MarkEtAl2026}. Most notably, when the system's dynamics lacks any constraints or conservation laws, the PE approaches the unitarily invariant (Haar) ensemble. 
Deep thermalization thus extends the usual notion of thermalization from the marginal state, captured by the reduced density matrix, to conditional states, captured by the PE.
Indeed, the latter can be understood as a physically motivated unraveling of the former, offering a strictly stronger notion of equilibration. 

\begin{figure}
    \centering
    \includegraphics[width=0.99\linewidth]{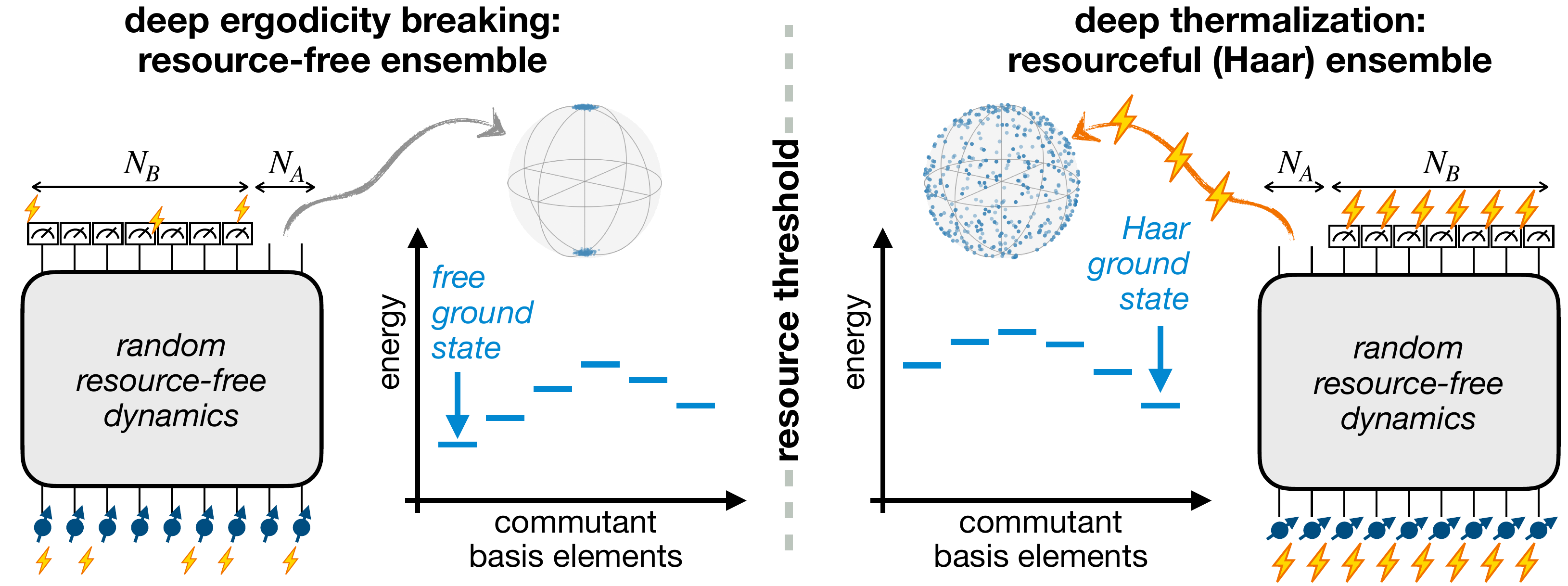}
    \caption{Main ideas of this work. For a given QRT, we study projected ensembles formed by evolving an input state under random resource-free dynamics and measuring a large subsystem, as sketched in the left and right diagrams. As a function of the amount of resources contained in the input state and measurement basis (represented by the lightning bolts), one can have a sharp transition between a deep-ergodicity breaking phase, where the projected ensemble is asymptotically resourceless (left), and a deep-thermalizing phase, where the injected resource localizes into the projected states and gives rise to a maximum-entropy (Haar) distribution. We develop an understanding of this transition based on a statistical mechanics mapping, where the threshold is understood as a level crossing between different possible ground states of an underlying classical model. The state space of this model comprises basis elements of the commutant algebra of the subgroup of resource-free unitaries. }
    \label{fig:concept}
\end{figure}

Endowing dynamics with local conservation laws, such as energy and charge, yields a richer and more structured set of maximum-entropy ensembles: the \textit{generalized Scrooge ensembles}, which account for the measurements' ability to learn about the conserved quantity.
Despite the change in limiting ensembles, the qualitative picture of deep thermalization remains unchanged. 
However, recent work has shown that a different kind of constraint---captured by quantum resource theories (QRTs)---can lead to a sharp transition from a maximum-entropy PE to the {\it minimum-entropy} PE consistent with the appropriate density matrix~\cite{liu_coherence_2026,feng2026resource}. 
This transition, as illustrated in Fig.~\ref{fig:concept}, arises by tuning the amount of resource (for example coherence or magic) injected into the system at the initial time--through the choice of input state, and at the final time--through the choice of measurement basis; the system's dynamics is otherwise assumed to be resource-free, so that it cannot create or destroy resource, but only scramble it across the system. 
This phenomenon, signaling a violation of the maximum-entropy principle, is analogous to ergodicity-breaking transitions in the standard theory of thermalization~\cite{abanin_RMPlocalization_2019}. We thus refer to it as ``deep-ergodicity breaking''. 

The first instance of such a transition was discovered in Ref.~\cite{liu_coherence_2026} in systems undergoing random permutation dynamics~\cite{Iaconis2021Automaton,feng_pseudoentanglement_2025,Bertini2025Permutation}. It was interpreted as a transition in the QRT of coherence~\cite{Baumgratz2014Coherence,WinterYang2016Coherence,Streltsov2017CoherenceReview}, where computational-basis states are free and superpositions are resourceful. Random permutation dynamics, mapping the computational basis into itself, is resource-free; different choices of initial state and measurement basis can tune the amount of coherence in the system and give rise to a phase transition in the PE. 
Subsequently, Ref.~\cite{feng2026resource} generalized the same picture to a wider family of QRTs called subspace coherence resources~\cite{aberg2006quantifyingsuperposition,mani_2024_subspacecoherence}; these encompass not just coherence but also imaginarity, asymmetry (for Abelian groups), and proxies for the resources of magic and non-Gaussianity. 
Ref.~\cite{feng2026resource} uncovered a dichotomy between ``smoothly localizable'' (SL) resources and ``threshold localizable'' (TL) resources: the former give a PE whose resource content evolves smoothly with the overall injected resource, while the latter exhibit a sharp threshold below which the PE is perfectly resource-free. The SL-TL distinction is traced back to a quantitative feature of each subspace-coherence QRT, namely the distribution of dimensions of the subspaces or ``blocks'' containing free states. TL behavior is predicted when all blocks are exponentially small, with a resource threshold given by the collision entropy of the block distribution. 

While previous works \cite{liu_coherence_2026, feng2026resource} have established the existence of resource-induced deep thermalization transitions and provided a universal criterion for their locations, several open questions remain.
First, the nature of the critical point is not fully resolved. 
In particular, in the coherence transition of Ref.~\cite{liu_coherence_2026}, two microscopically different models of the same putative universal transitions were found to give inconsistent numerical finite-size scaling exponents, $\nu \approx 1.0$ and $\nu \approx 1.3$, from $N\lesssim 24$-qubit exact simulations; while the former was well understood analytically and matched the expected behavior of a first-order transition, the latter exponent remained unexplained. 
Second, the threshold for the magic phase transition was derived in Ref.~\cite{feng2026resource} under a simplifying assumption on how Clifford gates permute Pauli operators which is not rigorously justified; while numerics strongly corroborates the validity of the result, analytically establishing the threshold location without this approximation remained an outstanding question. 
Finally, Ref.~\cite{SierantTurkeshi2026} reported a numerical estimate of $\nu = 2$ for the critical exponent of the magic transition, which is not yet  explained theoretically. 
Our work addresses all these questions in a unified way, as we explain next. 

\subsection{Methods and results} \label{subsec:methods}

We address the problem of resource-induced deep thermalization transitions through an approach based on replica statistical mechanics, which is complementary to prior work~\cite{feng2026resource}. 
This approach allows us to directly probe the nature of the resource-induced criticality in the QRTs of coherence and magic, the primary examples of TL behavior; it also gives a tractable account of imaginarity's SL behavior.

\begin{figure}
    \centering
    \includegraphics[width=0.99\linewidth]{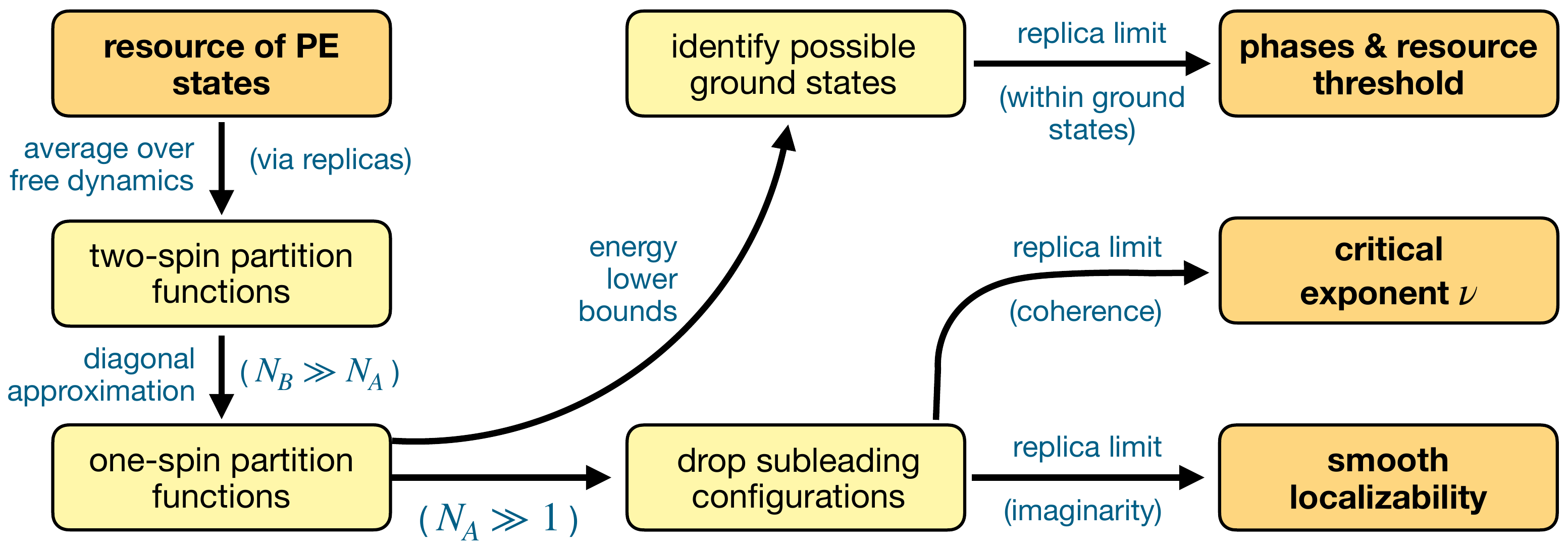}
    \caption{Flow chart of our approach to the study of resource-induced transitions in projected ensemble, outlined in Sec.~\ref{subsec:methods}.}
    \label{fig:flowchart}
\end{figure}

Our approach is illustrated pictorially in Fig.~\ref{fig:concept} and summarized with a flowchart in Fig.~\ref{fig:flowchart}.
We start with a resource monotone averaged over the ensemble of post-measurement states.
We separately average it over realizations of the resource-free dynamics\footnote{
Note that we are ultimately interested in the behavior of {\it typical} individual realizations, but we argue in Sec.~\ref{subsec:mapping} that the resource content of typical instances concentrates around the mean.
} $U\in G_\text{free}$. A replica trick maps this quantity onto a family of partition functions for two effective spins valued in the commutant algebra of $G_\text{free}$, subject to a strong ferromagnetic interaction as well as effective fields arising from the input state and measurement basis. The bath size $N_B$ acts as an inverse temperature in these partition functions, so for $N_B\gg 1$ we neglect misaligned states of the two spins (the ``diagonal approximation''), thereby retaining a family of one-spin partition functions. 
Taking $N_B\to \infty$ singles out the ground states of these partition function; we identify families of candidate ground states by proving lower bounds on the energy in each QRT and finding classes of states that saturate them. 
For coherence and magic, these candidate ground states exhibit a level crossing at a universal threshold in the injected resource, corresponding to a first-order transition; assuming the leading configurations continue to the replica limit, this yields the physical resource transition. 
In the case of coherence and imaginarity, we are further able to take the replica limit by systematically dropping configurations that are suppressed in powers of $1/d_A$ (the {\it subsystem}'s Hilbert space dimension), which requires $N_A \gg 1$ as well as $N_B \gg N_A$; under these assumptions, the replica limit can be taken analytically, giving fine-grained control of the critical crossover for coherence and a quantitative result on the amount of localized resource for imaginarity.

Our approach shows that the phase transition is first-order, but also identifies conditions under which the standard finite-size crossover $\sim 1/N$, expected from competing free-energy saddles $e^{-Nf_1(x)} + e^{-Nf_2(x)}$ ($x$ being a control parameter), is broadened to a $\sim 1/\sqrt{N}$ crossover. 
This explains the discrepancy between finite-size scaling exponents observed in Ref.~\cite{liu_coherence_2026}: the estimated $\nu \approx 1.3$ exponent in one of the models is now understood as consistent with a slow drift toward the true asymptotic value $\nu = 2$. This similarly explains the finding of $\nu = 2$ for the magic transition in Ref.~\cite{SierantTurkeshi2026}, and furthermore allows us to predict a ``clean'' model for the magic transition with exponent $\nu = 1$, which we verify numerically. 

In addition to these insights about the criticality, the replica statistical mechanics approach also sheds light on the phases themselves. For the magic phase transition, the method reveals that the competition is not controlled by magic itself, but rather by a quantity termed ``Pauli coherence'' which is a necessary but insufficient ingredient for magic. In Ref.~\cite{feng2026resource}, the role of Pauli coherence was deduced by analogy with the coherence transition; here it emerges automatically from the solution to the replica stat-mech problem. The magic transition is thus more properly understood as a Pauli coherence transition. This is further highlighted by the presence of isolated points in parameter space that lie inside the Pauli-coherent phase \textit{without any magic}, which are understood in the replica stat-mech picture as points with enhanced ground state degeneracy. 
For the QRT of imaginarity, the replica method not only confirms the expected SL behavior, but further shows that (in the limit of large subsystem size) {\it all} the resource injected by the parent input state and measurement basis localizes in the PE states. 
Finally, this approach explains why the resources injected by the input state and by the measurement basis contribute to the overall resource threshold on exactly the same footing; this is a structural feature of the replica stat-mech problem as long as the Weingarten functions of the resource-free subgroup are asymptotically diagonal, which holds for all examples studied in this work. 

Our results represent a rare instance in which nontrivial quantum information phase transitions in ensembles of post-measurement states can be studied analytically. Prior results of this type include measurement-induced phase transitions in the limit of large local Hilbert space dimension~\cite{SkinnerRuhmanNahum2019,JianYouVasseurLudwig2020,BaoChoiAltman2020} (which reduce to percolation) and on dynamical trees~\cite{NahumRoySkinnerRuhman2021,FengSkinnerNahum2023} (where recursive structure enables an exact solution), 
as well as results on monitored critical ground states~\cite{GarrattWeinsteinAltman2023,WeinsteinEtAl2023,MurcianoEtAl2023,PatilLudwig2024, KhannaVasseur2026,KhannaMurcianoVasseur2026} (where analytical control is provided by conformal field theory machinery). 
A related instance of a controlled replica limit {\it within} a phase is the purification dynamics of $(0+1)$-dimensional quantum dots measured infrequently, mapping to a one-dimensional ``kink gas'' where the replica limit and a spacetime scaling limit can be taken jointly~\cite{DeLucaEtAl2025,BulchandaniSondhiChalker2024,lami_confinement_2026}.
This work adds a qualitatively new entry to this list: random unitary dynamics restricted to resource-free operations. 
The relevant symmetry-breaking order is not in spacetime (which has no geometry here), but entirely within the replica space. 

\subsection{Structure of the paper}

In Sec.~\ref{sec:setup} we introduce essential mathematical formalism, briefly review the key concepts in deep thermalization and projected ensembles, and lay out the general structure of our mapping to statistical mechanics. 
We then specialize to the QRTs of coherence and nonstabilizerness (magic), both of which display a transition, in Sec.~\ref{sec:coherence} and \ref{sec:magic} respectively, with some heavy technical derivations carried out in Appendix~\ref{app:coherence} and \ref{appendix:magic_general_q_bound} respectively.
Sec.~\ref{sec:imag} studies the QRT of imaginarity, showing the absence of a transition and quantifying the localized resource. 
Finally, we summarize our results and outline open questions for future research in Sec.~\ref{sec:conclusion}. 


\section{Formalism and mapping to statistical mechanics \label{sec:setup}}

\subsection{Mathematical formalism}

We begin by introducing some essential mathematical formalism. We consider the Hilbert space of $N$ qubits, $\mathcal{H} = (\mathbb{C}^2)^{\otimes N}$, of total dimension $d = 2^N$. The space of bounded linear operators is denoted by $\mathcal{B}(\mathcal{H})$; the group of many-body unitary transformations is $U(d)$. 

Quantum resource theories~\cite{horodecki_resources_2013,chitambar2019quantum} describe limitations on the ability of a system to perform arbitrary quantum computations, and thus are associated to subgroups of the unitary group\footnote{More general free processes may be non-unitary, e.g., measurements or channels.}---the subgroups of ``free'' operators. 
Examples include the group of local unitaries $U(2)^{\otimes N}$, associated to the QRT of entanglement; the Clifford group $\mathcal{C}_N$, associated to the QRT of magic; and the group generated by diagonal unitaries $U(1)^{d}$ and permutation unitaries $S_d$, associated to the QRT of coherence. 

For each subgroup $G$ we can define the $k$-th {\it commutant algebra} 
\begin{equation}
    \mathrm{Com}(G^{\otimes k}) := \left \{ O\in\mathcal{B}(\mathcal{H}^{\otimes k}):\ \left[O, g^{\otimes k}\right] = 0\ \forall g\in G \right\}
\end{equation}
(it is easy to check that this set is closed under linear combinations and operator multiplication, thus forming an algebra). 
The $k$-th commutant algebra determines the $k$-th moment statistics of $G$-averaged quantities, through the twirling identity 
\begin{equation}
    \Phi^{(k)}_G(O) := \mathbb{E}_{g \in G} [ (g^\dagger)^{\otimes k} O g^{\otimes k}] = \Pi_{\mathrm{Com}(G^{\otimes k})} (O), 
\end{equation}
where the average over $G$ is taken according to the uniform measure (or Haar measure if $G$ is continuous) and $\Pi_{\mathrm{Com}(G^{\otimes k})}$ is the super-operator that projects general $k$-copy operators onto the commutant algebra. 
Letting $\{\Theta_i\}$ be a basis (not necessarily orthogonal) of the $k$-th commutant algebra, the projector can be expressed in super-operator form as 
\begin{equation}
    \Pi_{\mathrm{Com}(G^{\otimes k})} = \sum_{i,j} \sket{\Theta_i} (\mathcal{G}^{-1})_{ij} \sbra{\Theta_j},
\end{equation}
where $\mathcal{G}_{ij} := \sbraket{\Theta_i}{\Theta_j}$ is the Gram matrix (matrix of overlaps between basis elements) and $\mathcal{G}^{-1}$ is its matrix inverse. Here $\sket{O}$ is the vectorization (Choi state) of an operator, and the inner product is defined as $\sbraket{A}{B} = {\rm Tr}(A^\dagger B)$. Thus, in terms of a basis of the commutant algebra, the $k$-fold twirling channel is expressed as 
\begin{equation}
    \Phi^{(k)}_G(O) = \sum_{i,j} (\mathcal{G}^{-1})_{ij} \mathrm{Tr}(\Theta_j^\dagger O) \Theta_i .
    \label{eq:twirling_channel_def}
\end{equation}
When $G$ is the full unitary group $U(d)$, the coefficients $(\mathcal{G}^{-1})_{ij}$ (expressed in the basis of permutations, $\Theta_i \in S_d$) are known as Weingarten functions~\cite{AnnaMele_introductiontohaar_2024}. With a slight abuse of notation, we will call these coefficients ``Weingarten functions'' even for subgroups of $U(d)$, and denote $\mathsf{Wg}_d(\Theta_i, \Theta_j) := (\mathcal{G}^{-1})_{ij}$.

\subsection{Projected ensemble}

We consider the projected ensemble formed from some fixed initial state $\ket{\Psi_0}$ on a bipartite many-body system $AB$, evolved under random free dynamics $U \in G_\text{free}$, and measured in an arbitrary orthonormal basis on $B$: $\{\ket{\Phi_\mu}_B:\mu=1\dots d_B\}$.
The subsystems $A$ and $B$ comprise respectively $N_A$ and $N_B$ qubits, so that $d_A = 2^{N_A}$, $d_B = 2^{N_B}$, and $d = d_A d_B = 2^N$. 
The projected ensemble~\cite{Cotler2023StateDesigns,MarkEtAl2026} is given by 
\begin{equation}
    \mathcal{E}_U = \{ (p_U(\mu), \ket{\psi_U(\mu)}):\ \mu=1,\dots d_B\},
\end{equation}
where 
\begin{align}
    p_U(\mu) & = \bra{\Psi_0}U^\dagger (\mathbb{I}_A\otimes \ketbra{\Phi_\mu}_B )U\ket{\Psi_0}, \\
    \ket{\psi_U(\mu)} & = p_{U}(\mu)^{-1/2} (\mathbb{I}_A\otimes \bra{\Phi_\mu}_B) U\ket{\Psi_0}. 
    \label{eq:projected_state_def}
\end{align}
It is also convenient to introduce the unnormalized wavefunctions 
\begin{equation} 
\ket{ \widetilde{\psi}_U(\mu)} = (\mathbb{I}_A\otimes \bra{\Phi_\mu}_B) U\ket{\Psi_0} = p_U(\mu)^{1/2} \ket{\psi_U(\mu)}.
\end{equation}

\begin{figure}
    \centering
    \includegraphics[width=0.99\textwidth]{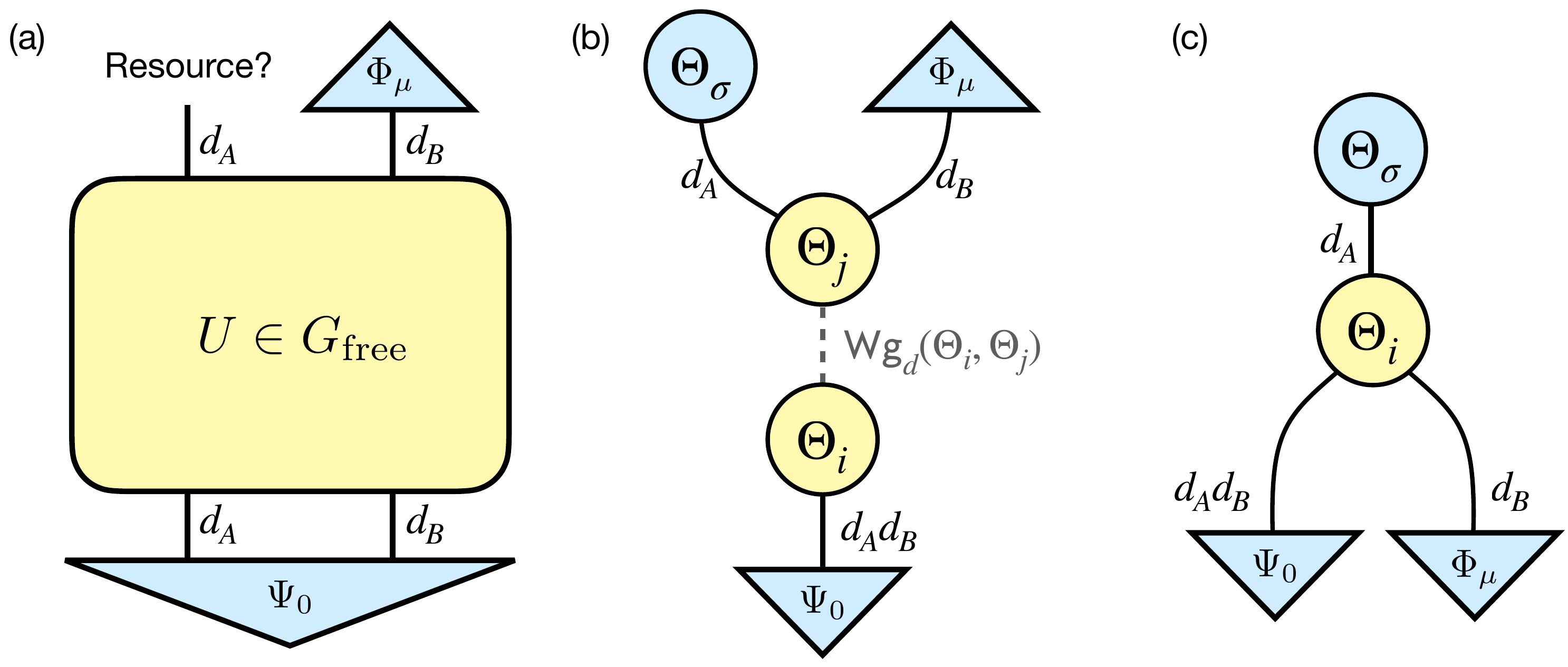}
    \caption{Schematic of the mapping to statistical mechanics. 
    (a) The physical setup: an input state $\ket{\Psi_0}$ on a bipartite system $AB$ (bottom) evolves under a unitary $U$ drawn randomly from the subgroup of free operations of a given QRT, $G_\text{free}$ (yellow box). Subsystem $B$ is then measured in an orthonormal basis $\{ \ket{\Phi_\mu}\}_\mu$, giving outcome $\mu$ with probability $p_U(\mu)$. Subsystem $A$ collapses into a pure state $\ket{\psi_U(\mu)}$ whose resource we aim to quantify, on average over outcomes $\mu$ and for typical realizations of $U$. 
    (b) Using a replica trick, the averaging of resource monotones over $U$ equals a generalized partition function of two effective spins $\Theta_i$, $\Theta_j$ (yellow circles) valued in a basis of the $n$-th commutant algebra $\mathrm{Com}(G_\text{free}^{\otimes n})$. The two spins experience a ferromagnetic interaction due to the Weingarten function (dashed line) and applied fields due to the input/measurement states and the resource monotone calculation on $A$ (solid lines). The latter is associated to a special set of effective spin states $\{ \Theta_\sigma\}$. Note the light-blue objects are quenched while the yellow ones are annealed. 
    (c) In the thermodynamic limit $d_B\to\infty$ (with $d_A$ constant), the Weingarten function can be approximated as diagonal: $\Theta_i = \Theta_j$. This simplifies the partition function to that of a single spin in an applied field, where the initial state $\ket{\Psi_0}$ and measurement basis state $\ket{\Phi_\mu}$ appear on the same footing.
    }
    \label{fig:schematic}
\end{figure}

The goal of this work is to characterize the resource content of a projected ensemble. To this end, one aims to compute
\begin{equation}
    R(\mathcal{E}_U) := \ev{\psi\sim \mathcal{E}_U} R(\ket\psi) 
    = \sum_{\mu} p_U(\mu) R(\ket{\psi_U(\mu)}),
    \label{eq:avg_resource_general}
\end{equation}
with $R$ a suitable resource monotone. This is sketched in Fig.~\ref{fig:schematic}(a).
To characterize this quantity for typical instances of the free dynamics, we will average $U\in G_\text{free}$ over the uniform measure (or Haar measure if the subgroup $G_\text{free}$ is continuous) and argue for concentration of the distribution around its mean. 
Since $R$ is a {\it nonlinear} function of its argument, the calculation is nontrivial; we address it by using a replica trick and mapping the problem to a set of statistical-mechanical partition functions, as we explain next.

\subsection{Mapping to statistical mechanics} \label{subsec:mapping}

Our approach for calculating PE-averaged resources as in Eq.~\eqref{eq:avg_resource_general} will be to express them as {\it replica limits} of polynomial functions: 
\begin{equation} 
\ev{\psi\sim \mathcal{E}_U} \left[ R\left(\ket{\psi}\right)\right] 
= \lim_{n\to 1} \frac{d}{dn} \left( 
\sum_{\mu=1}^{d_B}  \bra{\widetilde{\psi}_U(\mu)^{\otimes n}} O_R^{(n)} \ket{\widetilde{\psi}_U(\mu)^{\otimes n}}
\right),
\label{eq:general_resource_replica_limit}
\end{equation}
where the quantity in parentheses on the right hand side is to be evaluated at integer $n$, then analytically continued to real $n$, differentiated with respect to $n$, and evaluated in the replica limit $n\to 1^+$. 
In Eq.~\eqref{eq:general_resource_replica_limit}, $O_R^{(n)}$ is an appropriate operator on $n$ copies of subsystem $A$ that is associated to the resource monotone $R$. Note that this implies $R$ is invariant under local free unitaries on $A$; so $O_R^{(n)}$ belongs to the $n$-th commutant algebra of subsystem $A$, and can be expressed as a linear combination of the $\{ \Theta_i \}$ basis elements. In all cases of interest for this work, we have $O_R^{(n)} = c_+ \Theta_+ - c_- \Theta_-$ in terms of two specific self-adjoint basis elements $\Theta_\pm = \Theta^\dagger_\pm$, with $c_\pm$ positive coefficients. 

Noting that the unnormalized projected states $|\widetilde{\psi}(\mu)\rangle$ are linear functions of the random free unitary $U$, this expression can be explicitly averaged over choices of $U$ by recalling the twirling channel, Eq.~\eqref{eq:twirling_channel_def}:
\begin{align}
    \ev{U \in G_\text{free}} \ev{\psi\sim \mathcal{E}_U} \left[ R\left(\ketbra{\psi}\right)\right] 
    & = \lim_{n\to 1} \frac{d}{dn} \sum_{\mu = 1}^{d_B} (c_+ \mathcal{Z}_n(+, \mu) - c_- \mathcal{Z}_n(-,\mu)),
    \\ 
    \mathcal{Z}_n(\sigma, \mu) 
    & = \mathrm{Tr}\left[ \Phi^{(n)}_G \left(\ketbra{\Psi_0^{\otimes n}}\right)\  
     \Theta_{\sigma,A} \otimes \ketbra{\Phi_\mu^{\otimes n}}_B \right],
\end{align}
where in the second line, $\sigma = \pm$. 
Lastly, using the expression for the twirling channel Eq.~\eqref{eq:twirling_channel_def}, one obtains the following general expression for the partition function:
\begin{align}
    \mathcal{Z}_n(\sigma,\mu)
    & = \sum_{i,j}
    \mathsf{Wg}_d(\Theta_i,\Theta_j)
    \mathrm{Tr}(\Theta_{\sigma,A} \Theta_{i,A})
    \bra{\Phi_\mu^{\otimes n}} \Theta_{i,B} \ket{\Phi_\mu^{\otimes n}} 
    \bra{\Psi_0^{\otimes n}} \Theta_{j,AB}^\dagger \ket{\Psi_0^{\otimes n}} \label{eq:partitionfunction_general}
\end{align}
where the sum over $i,j$ is understood to run over basis elements of $\mathrm{Com}(G^{\otimes n})$ and
we used the tensor product structure of the commutant basis elements, $\Theta_{i,AB} = \Theta_{i,A} \otimes \Theta_{i,B}$, which holds for all groups considered in this work. 

The partition functions $\mathcal{Z}_n$ in Eq.~\eqref{eq:partitionfunction_general} describe a statistical-mechanical model with two degrees of freedom, $\Theta_i$ and $\Theta_j$, understood as effective spins valued in the basis of the $n$-th commutant algebra.
The Boltzmann weight of each configuration comprises effective applied fields (terms involving only $\Theta_i$ or only $\Theta_j$) induced by the overlaps with initial or final states, as well as an interaction represented by the the Weingarten function $\mathsf{Wg}_d(\Theta_i,\Theta_j)$, which tends to favor diagonal terms $i=j$. This is sketched in Fig.~\ref{fig:schematic}(b).

The model further simplifies under a diagonal approximation of the Weingarten function, $\mathsf{Wg}_d(\Theta_i, \Theta_j) \propto \delta_{ij}$. Such an approximation is accurate up to a relative error of at most $O(1/\sqrt{d})$ in all subgroups $G_\text{free}$ considered in this work.
We note that the proper order of limits would be the replica limit $n\to 1$ {\it before} the thermodynamic limit $d\to\infty$; the diagonal approximation of the Weingarten function effectively mixes the order of limits, dropping $O(1/\sqrt d)$ terms before the replica limit $n\to 1$. 
We will see that, despite the non-rigorous nature of the replica method and this mixed order of limits, the validity of our approach is supported by excellent agreement with numerical observations and expectations based on prior results with complementary methods~\cite{liu_coherence_2026,SierantTurkeshi2026,feng2026resource}.

This diagonal approximation gives a partition function for a single effective spin $\Theta_i$ valued in the $n$-th commutant basis, 
\begin{equation}
    \mathcal{Z}_n(\sigma,\mu) \propto \sum_i e^{-N_B[\varepsilon_n (\Theta_i;\mu) + i \varphi_n(\Theta_i;\mu)]} \mathrm{Tr}(\Theta_{\sigma,A}\Theta_{i,A}),
    \label{eq:partition_function_complex_energy}
\end{equation}
with the bulk energy density 
\begin{equation} 
\varepsilon_n (\Theta_i;\mu) + i\varphi_n(\Theta_i;\mu)
:= -\frac{1}{N_B} \log \left[ \bra{\Phi_\mu^{\otimes n}} \Theta_{i,B} \ket{\Phi_\mu^{\otimes n}} \bra{\Psi_0^{\otimes n}} \Theta_{i,AB} \ket{\Psi_0^{\otimes n}}^\ast \right],
\label{eq:bulk_energy_density}
\end{equation}
with $\varepsilon_n$ and $\varphi_n$ both real.
This partition function is sketched in Fig.~\ref{fig:schematic}(c). 
Note that the argument of the logarithm in Eq.~\eqref{eq:bulk_energy_density} (a product of many-body wavefunction overlaps) is expected to be exponentially small in system size, so the quantities $\varepsilon_n$ and $\varphi_n$ are intensive and and well-defined in the large-$N_B$ limit.

It is worth noting that the states $\ket{\Psi_0}$ and $\ket{\Phi_\mu}$, which physically have very different roles (appearing respectively at the start and the end of the dynamics), here contribute on exactly the same footing. In fact, Eq.~\eqref{eq:bulk_energy_density} can be rewritten as 
\begin{equation} 
\varepsilon_n (\Theta_i;\mu) + i\varphi_n(\Theta_i;\mu)
:= -\frac{1}{N_B} \log  \bra{(\Psi_0\otimes \Phi_\mu)^{\otimes n}} \Theta_{i,ABB} \ket{(\Psi_0\otimes \Phi_\mu)^{\otimes n}} 
\label{eq:bulk_energy_density_merged}
\end{equation}
in terms of a single state $\ket{\Psi_0\otimes \Phi_\mu}$ in a $D$-dimensional Hilbert space, with $D:=d_A d_B^2$. In other words, the diagonal approximation for the Weingarten function eliminates the distinction between the initial and the final states. This already leads to a sharp prediction that the physics should depend in a symmetrical way on the amounts of resource injected by the input and measurement states, which is in agreement with prior results~\cite{liu_coherence_2026,feng2026resource}. 

In the limit of $N_B\to\infty$, the system occupies the configuration (or degenerate configurations) $\Theta_i$ that minimize the real part of the bulk energy, $\varepsilon_n$, in Eq.~\eqref{eq:bulk_energy_density_merged}. 
Subsystem $A$, being finite-sized, cannot change the energetics; the overlap factors $c_\sigma \mathrm{Tr}(\Theta_{\sigma,A} \Theta_{i,A})$ act as local probe fields on $A$ and diagnose which bulk configuration was chosen.

Thus, at the level of $n$ replicas (integer $n>1$), the resource localizability transition maps onto a first-order transition dictated by the energetics of a generalized spin under applied fields, with an effective partition between a ``bulk'' region (the initial state and the measurement basis state) and a ``probe'' region (subsystem $A$ at the final time), see Fig.~\ref{fig:schematic}(c).

Extracting conclusions about the replica limit $n\to 1$ from these integer-$n$ statistical-mechanics models is nontrivial and can only be carried out analytically in some cases, as we will see below. However, even in cases where the replica limit cannot be taken analytically, an understanding of the finite-$n$ physics will allow us to formulate ans\"atze for the existence and location of a phase transition that can be verified numerically.

Finally, we comment on concentration. We compute averages over the free dynamics $U \in G_\text{free}$, but are interested in typical realizations. For each QRT, the monotone $R$ is nonnegative and has a maximum value $R_\text{max}$ on the relevant subsystem size. 
In a resource-free phase, $\overline R\to0$ and $R(\mathcal E_U) \geq 0$ imply $R(\mathcal E_U)\to0$ in probability, by Markov's inequality. 
In a Haar phase, we have $\overline R=R_{\max}-O(1)$ at large $N_A$ for the monotones considered here, so the density $R(\mathcal E_U) / R_{\rm max}$ converges to $1$ in probability in the limit of large subsystem, $1\ll N_A\ll N_B$. 
Concentration at fixed $N_A$ requires control of the variance, which we do not pursue in this work. Note that concentration of $R(\mathcal E_U)$ does not imply concentration of the ensemble $\mathcal E_U$ itself, see Appendix~\ref{appendix:magic_clifford_point} for an example.

The rest of this work is an application of this formalism to three QRTs (coherence, non-stabilizerness, and imaginarity) which provides an in-depth understanding of resource localization and resource-induced criticality in projected ensembles.


\section{Coherence \label{sec:coherence}}

We start with the QRT of coherence~\cite{Baumgratz2014Coherence, WinterYang2016Coherence, Streltsov2017CoherenceReview, Kelly_Coherence_2023}, which quantifies the amount of superposition in quantum states, relative to some ``classical'' basis which is usually taken to be the computational basis (we use this convention here). Resource-free states are diagonal density matrices: $\rho$ such that $\rho_{z,z'} = \delta_{z,z'} \rho_{z,z}$; these correspond to classical probability distributions on bitstring states. The presence of off-diagonal entries $\rho_{z,z'}$ indicates a coherent superposition between basis states $\ket z$ and $\ket{z'}$, which is resourceful. A way to quantify this is through the \textit{relative entropy of coherence}~\cite{Baumgratz2014Coherence}, 
\begin{equation}
    R_C(\rho) := S(\rho_\text{diag}) - S(\rho), 
\end{equation}
where $\rho_\text{diag} := \sum_z \rho_{z,z} \ketbra{z}$ is the diagonal part of $\rho$, or equivalently the fully-dephased state. 
For pure states $\rho = \ketbra{\psi}$, the relative entropy of coherence reduces to 
\begin{equation}
    R_C(\ket\psi) = S((\ketbra\psi)_\text{diag}) 
    = -\sum_z p_z \ln p_z,
    \qquad 
    p_z := |\braket{z}{\psi}|^2,
    \label{eq:def_relativeentropyofcoherence}
\end{equation} 
i.e., the Shannon entropy of the bitstring probability distribution $\{p_z:\,z\in\{0,1\}^N\}$.
The set of free pure states is the computational basis, $\{\ket{z}\}$. 

For the QRT of coherence, the subgroup of free unitary operations $G_\text{free}$ is the so-called monomial group~\cite{VanDenNest2011Monomial}, generated by 
\begin{itemize}
    \item[(i)] permutation unitaries: $\ket{z} \mapsto \ket{\pi(z)}$ for $\pi \in S_{\{0,1\}^N}$ (permutation of the bitstring set);
    \item[(ii)] diagonal unitaries: $\ket{z}\mapsto e^{i\varphi(z)}\ket{z}$ for an arbitrary phase function $\varphi:\{0,1\}^N\to [0,2\pi)$. 
\end{itemize}
Clearly neither type of operation can create (or destroy) a superposition between bitstring states. 
Permutation unitaries form a group isomorphic to $S_d$ ($d=2^N$ is the Hilbert space dimension) while diagonal unitaries form a group $U(1)^d$; together they give the resource-free subgroup as $G_\text{free} = S_d \ltimes U(1)^d$. 

Random permutation circuits (with or without diagonal phase gates) have emerged as a useful model for quantum dynamics~\cite{Aldana_2011,Gopalakrishnan_2018,Iaconis2021Automaton, 
feng_pseudoentanglement_2025,Bertini2025Permutation,SzaszSchagrin2026Entanglement,Bertini2026PermutationChaos}  exhibiting a combination of ``classical'' features with genuinely quantum behavior, from entanglement growth to chaos.
Prior work~\cite{liu_coherence_2026} has found a deep thermalization transition in random permutation dynamics controlled by the amount of coherence injected by the input state and measurement basis. The PE transitions from a completely incoherent phase (the ``classical bitstring ensemble'' $\mathcal{E}_\text{cl} = \{ (1/d_A, \ket{z})\}$) to a near-maximally coherent phase (Haar-random) as the total coherence of the input state and measurement basis crosses a threshold. The threshold was first numerically observed~\cite{liu_coherence_2026} and then analytically derived~\cite{feng2026resource} as
\begin{equation}
    R_C(\ket{\Psi_0}) + R_C(\ket{\Phi_\mu}) \simeq N \ln 2,
    \label{eq:coherence_threshold_prediction}
\end{equation}
in terms of the relative entropy of coherence $R_C$. 
Furthermore, numerical simulations in Ref.\cite{liu_coherence_2026} did not fully resolve the nature of the critical point, with different results for the scaling exponent $\nu$ (governing the finite-size broadening of the threshold) depending on the choice of input state $\ket{\Psi_0}$ and measurement basis $\{\ket{\Phi_\mu}\}$. 
Specifically, ``mixed basis states'', i.e. tensor products of $X/Y$-basis (coherent) and $Z$-basis (incoherent) qubit states, yielded $\nu = 1$, consistent with a first-order phase transition~\cite{fisher_scaling_1982}.
On the other hand, ``tilted basis states'' (spatially uniform local product bases tilted by some fixed angle relative to the $Z$ axis) yielded $\nu \approx 1.3 > 1$, seemingly inconsistent with the expected first-order behavior. 

Here we provide a statistical-mechanical picture of the coherence-induced transition which resolves this puzzle and demonstrates that 
(i) the transition is first-order as expected, 
(ii) the threshold indeed follows the universal prediction Eq.~\eqref{eq:coherence_threshold_prediction}, controlled by the relative entropy of coherence of the input and measurement states,  and
(iii) the critical exponent $\nu$ takes on different values for mixed-basis and tilted-basis states, respectively $\nu = 1$ and $\nu = 2$, with the latter arising from an effective ``disorder broadening'' of the clean ($\nu = 1$) transition, even in the absence of any actual real-space disorder.

\subsection{Commutant algebras of the coherence-free subgroup}\label{sec:perm_commutant}

As discussed above, the free subgroup decomposes as $G_\text{free} = S_d \ltimes U(1)^d$, in terms of permutation unitaries and diagonal unitaries. We first obtain the commutant algebras of the permutation unitaries, $S_d$, and then account for the diagonal unitaries. 

\subsubsection{Permutations}

\begin{figure}
    \centering
    \includegraphics[width=0.99\linewidth]{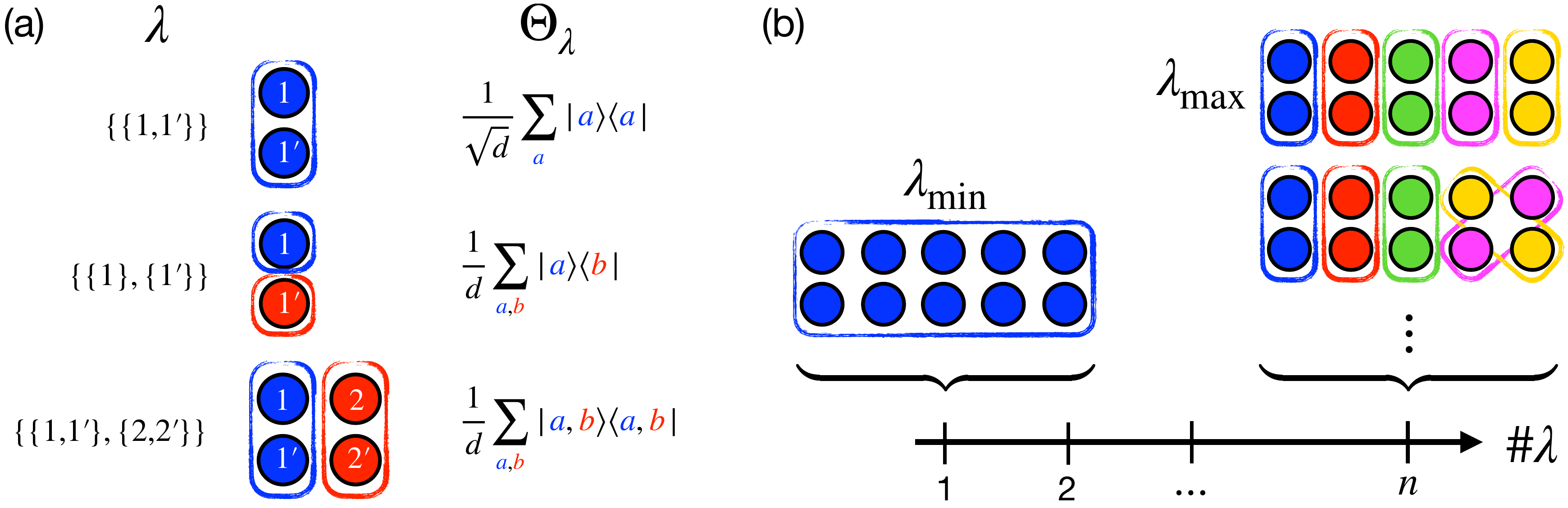}
    \caption{Illustration of the commutant algebras of the coherence-free subgroup. (a) Some illustrative examples of elements of the first and second commutant algebras of the permutation group $S_d$. Each set partition $\lambda \in \mathscr{P}_{2n}$ has a corresponding operator $\Theta_\lambda$ on $n$ Hilbert space copies. In the diagrams, circles represent the ket replicas (unprimed, top row) and bra replicas (primed, bottom row), color-coded and grouped together according to the partition $\lambda$. Note that the second example is {\it not} balanced: $\lambda\notin\mathscr{B}_{n,n}$ (blocks contain an unequal number of ket and bra replicas). This configuration does not belong to the commutant of the full coherence-free subgroup $S_d \ltimes U(1)^d$.
    (b) Commutant elements of the coherence-free subgroup, given by balanced set partitions $\lambda \in \mathcal{B}_{n,n}$, can be arranged by the number of blocks $\#\lambda$ from coarsest to finest. There is a unique coarsest partition $\lambda_{\rm min}$ with $\# \lambda = 1$, and $n!$ finest partitions with $\#\lambda=n$ corresponding to permutations of $n$ elements (two are shown as examples). We denote the element corresponding to the identity permutation as $\lambda_{\rm max}$.}
    \label{fig:coherence_configs}
\end{figure}

Before we introduce the $n$-th commutant algebra $\mathrm{Com}(S_d^{\otimes n})$ for general $n$, let us start from the illustrative case of $n=1$. It is easy to see that there are two linearly independent operators that are invariant under the action of $S_d$:
\begin{equation}
    \Theta_{\{\{1,1'\}\}} := d^{-1/2} \sum_{a=1}^d \ketbra{a},
    \qquad 
    \Theta_{\{\{1\},\{1'\}\}} := d^{-1} \sum_{a=1}^d \sum_{b=1}^d \ket{a}\bra{b},
\end{equation}
where the prefactors are chosen so as to normalize the operators with respect to the Hilbert-Schmidt inner product $\sbraket{\Theta}{\Theta'} = \mathrm{Tr}(\Theta^\dagger \Theta')$. 
These operators are labeled by a partition of the set of replicas, $\{1,1'\}$, with $1$ denoting the unique ket replica and $1'$ the unique bra replica. 
Replicas in the same subset are assigned the same computational basis state, which is summed over, whereas replicas in distinct subsets are assigned independent basis states. This is illustrated in Fig.~\ref{fig:coherence_configs}(a).

This structure of the commutant algebra generalizes to higher replica numbers $n>1$~\cite{collins2025weingarten}. We name the set of replica partitions $\mathscr{P}_{2n}$ (note that at this stage ket- and bra-replicas are treated on the same footing, giving $2n$ total objects to be partitioned).
A set partition $\lambda \in \mathscr{P}_{2n}$ is a collection $\lambda = \{\lambda_j \}_{j=1}^k$ of disjoint subsets $\lambda_j \subseteq \{1,1',\dots,n,n'\}$, called ``blocks'', such that the union of all blocks yields the entire set of replicas, $\bigcup_j \lambda_j = \{1,1',\dots n,n'\}$.
We denote the number of blocks in $\lambda$ by $\#\lambda$ and the cardinality of each block by $|\lambda_j|$, such that $\sum_{j=1}^{\#\lambda} |\lambda_j| = 2n$. 
Additionally, we define the block label function $j_\lambda: \{1,1',\dots n,n'\} \to \{1,\dots\#\lambda\}$ that assigns a block label to each replica. 
Note that the ordering of blocks is arbitrary. 

With this notation in hand, we can define the following basis for $\mathrm{Com}(S_d^{\otimes n})$:
\begin{align}
\Theta_\lambda = d^{-(\#\lambda)/2} \sum_{a_1 = 1}^d \cdots \sum_{a_{\#\lambda} = 1}^d \ket{a_{j_\lambda(1)}\dots a_{j_\lambda(n)}} \bra{a_{j_\lambda(1')}\dots a_{j_\lambda(n')}}
\end{align}
where $\lambda \in \mathscr{P}_{2n}$. Some examples are illustrated in Fig.~\ref{fig:coherence_configs}(a). 
The operators $\{\Theta_\lambda:\ \lambda\in \mathscr{P}_{2n}\}$ are not orthogonal. The overlap for two arbitrary partitions $\lambda,\zeta\in \mathscr{P}_{2n}$ reads
\begin{align}
\sbraket{\Theta_\lambda}{\Theta_\zeta} 
& = d^{-(\#\lambda + \#\zeta)/2} \sum_{a_1,\dots a_{\#\lambda}=1}^d \sum_{b_1,\dots b_{\#\zeta}=1}^d \prod_{i=1}^{2n} \delta_{a_{j_\lambda(i)}, b_{j_\zeta(i)}}
= d^{\#(\lambda\vee\zeta) - (\#\lambda + \#\zeta)/2},\label{eq:partition_gram_matrix}
\end{align}
where we introduced the ``join'' of two partitions, $\lambda\vee\zeta \in \mathscr{P}_{2n}$, defined as the finest\footnote{
Formally, one can place a (partial) ordering relation on set partitions as follows: a partition $\lambda$ is {\it finer} than another partition $\zeta$ ($\lambda \geq \zeta$) if $\zeta$ can be obtained by taking the union of some of the blocks in $\lambda$ (equivalently, if $\lambda$ can be obtained by splitting some of the blocks in $\zeta$).
} partition that is coarser than both $\lambda$ and $\zeta$. The value $\#(\lambda\vee\zeta)$ counts the number of independent summations that remain after constraints $a_{j_\lambda(i)} = b_{j_\zeta(i)}$ are taken into account in Eq.~\eqref{eq:partition_gram_matrix}. 
Note that, because $\#(\lambda\vee\zeta)\leq \frac12(\#\lambda+\#\zeta)$ with equality iff $\lambda=\zeta$, the Gram matrix $\sbraket{\Theta_\lambda}{\Theta_\zeta}$ becomes approximately diagonal at large $d$: 
one has $\sbraket{\Theta_\lambda}{\Theta_\lambda} = 1$ for all $\lambda$, and $|\sbraket{\Theta_\lambda}{\Theta_\zeta}| \leq 1/\sqrt{d}$ if $\lambda\neq \zeta$. 
It follows that the Weingarten function for permutations (the matrix inverse of the Gram matrix) is also approximately the identity, up to $O(d^{-1/2})$ corrections:
\begin{equation}
    \mathsf{Wg}_d(\Theta_\lambda,\Theta_\zeta) = \delta_{\lambda,\zeta} + O(d^{-1/2}). \label{eq:wg_diagonal_permutations}
\end{equation}

\subsubsection{Diagonal phases}

To obtain the commutant algebra of the full monomial (coherence-free) group $G_\text{free} = S_d \ltimes U(1)^d$, it remains to include the effect of diagonal phase gates, $V_{\boldsymbol \phi} \in U(1)^d$: $V_{\boldsymbol \phi} \ket{z} = e^{i\phi_z}\ket{z}$, where $\boldsymbol{\phi} = (\phi_1,\dots \phi_d)$ is a vector of $d$ indepdendent diagonal phases. 
These additional gates reduce the size of the commutant algebras.
Indeed some operators $\Theta_\lambda \in \mathrm{Com}(S_d^{\otimes n})$, indexed as we have seen by $\lambda\in\mathscr{P}_{2n}$, do not survive the averaging over diagonal phase gates.
Consider the action of $U(1)^d$ by conjugation on an element $\Theta_\lambda$, $\lambda \in \mathscr{P}_{2n}$:
\begin{align}
    V_{\boldsymbol\phi}^{\otimes n} \Theta_\lambda V_{\boldsymbol\phi}^{\dagger,\otimes n}
    & = d^{-(\#\lambda)/2} \sum_{a_1,\dots a_{\#\lambda}=1}^d e^{i \chi(\mathbf a, \boldsymbol{\phi})} \ket{a_{j_\lambda(1)}\dots a_{j_\lambda(n)}}\bra{a_{j_\lambda(1')}\dots a_{j_\lambda(n')}} , \\
    \chi(\mathbf a, \boldsymbol{\phi})
    & = \sum_{i=1}^{\#\lambda} \phi_{a_i} \left( |\lambda_i\cap \{1,\dots n\}| - |\lambda_i\cap \{1',\dots n'\}| \right). 
\end{align}
The phase factor $\chi$ adds a phase $\phi_{a_i}$ whenever a basis state $a_i$ appears in a ket replica $\{1,\dots, n\}$ and subtracts it whenever the same appears in a bra replica $\{1',\dots, n'\}$. 
We see therefore that the only operators that are invariant under the $U(1)^d$ action are those where each block $\lambda_i$ contains an equal number of ket and bra replicas. We call partitions with this property {\it balanced}~\cite{Orellana2022UniformBlocks} and denote them by the symbol $\mathscr{B}_{n,n}$. In fact the average over $U(1)^d$ acts as a projector on the subspace generated by balanced partitions. 

It follows that the $n$-th commutant algebra of the coherence-free subgroup is spanned by $\{\Theta_\lambda:\ \lambda\in\mathscr{B}_{n,n}\}$. As explained previously in Sec.~\ref{sec:setup}, this basis will form the state space for the replicated statistical-mechanics models of the coherence transition.


\subsection{Replica partition functions}

Following the general program outlined in Sec.~\ref{subsec:mapping}, we now calculate our chosen resource monotone---the relative entropy of coherence, Eq.~\eqref{eq:def_relativeentropyofcoherence}---on average over the states of the PE:
$R_C(\mathcal{E}_U) = \ev{\ket{\psi} \sim\mathcal{E}_U} R_C(\ket{\psi})$,
where $\mathcal{E}_U = \{p_U(\mu), \ket{\psi_U(\mu)}\}$ is the PE obtained from a generator state $U \ket{\Psi_0}$.
$\ket{\Psi_0}$ is taken to be some fixed initial state and $U\in G_\text{free}$ is a free monomial unitary (i.e., a product of a basis permutation and a diagonal unitary). 
The PE is obtained from the generator state by measuring the bath $B$ in the $\{ \ket{\Phi_\mu}\}_{\mu = 1}^{d_B} $ basis, as in Eq.~\eqref{eq:projected_state_def}. 

It is convenient to introduce the conditional bitstring probabilities 
\begin{equation}
    p_U(z|\mu)
    := \left| \braket{z}{\psi_U(\mu)}\right|^2 
    = \frac{\left| \braket{z_A \otimes\Phi_{\mu,B}}{\Psi_0} \right|^2}{p_U(\mu)},
\end{equation}
and the joint probabilities $p_U(z,\mu) = p_U(z|\mu) p_U(\mu)$, for $z\in \{1,\dots d_A\}$ a bitstring on $A$ and $\mu\in \{1,\dots d_B\}$ an outcome on $B$. The desired quantity is then simply 
\begin{align}
    R_C(\mathcal{E}_U) 
    & = \sum_{\mu=1}^{d_B} p_U(\mu) R_C(\ket{\psi_U(\mu)})\nonumber \\
    & = \sum_{\mu=1}^{d_B} \sum_{z=1}^{d_A} p_U(\mu) [-p_U(z|\mu)\ln p_U(z|\mu)]\nonumber \\
    & = - \sum_{\mu=1}^{d_B} \sum_{z=1}^{d_A} p_U(z,\mu) \ln \frac{p_U(z,\mu)}{p_U(\mu)}, \label{eq:coherence_as_entropy_diff}
\end{align}
i.e., the relative entropy between the joint distribution $p_U(z,\mu)$ and its marginal $p_U(\mu)$. The latter is just the classical distribution of measurement records on $B$. 

As discussed in Sec.~\ref{subsec:mapping}, we approach this problem by averaging over $U$ and then arguing for concentration of the result around the mean.
The average over $U\in G_\text{free}$ can be carried out by using the appropriate Weingarten calculus, provided the functions to be averaged are polynomials in $U$. To that end, we use the replica trick $x\log x = \partial_n x^n|_{n=1}$:
\begin{align}
R_C(\mathcal{E}_U)
& = \sum_{\mu=1}^{d_B} \partial_n \left\{  p_U (\mu)^n - \sum_{z=1}^{d_A} p_U(\mu,z)^n \right\}_{n=1} \\
& = \sum_{\mu=1}^{d_B} \partial_n \left\{  \left[ \sum_{z=1}^{d_A} |\bra{z_A\otimes \Phi_{\mu,B}} U \ket{\Psi_0}|^2 \right]^n - \sum_{z=1}^{d_A} |\bra{z_A\otimes\Phi_{\mu,B}} U \ket{\Psi_0}|^{2n} \right\}_{n=1}.
\end{align}
Having obtained a polynomial of degree $n$ in $U\otimes U^\ast$, we can now take the average over $U\in G_\text{free}$ using Weingarten calculus, i.e., in terms of balanced set partitions $\lambda,\zeta \in\mathscr{B}_{n,n}$:
\begin{align}
\overline{R_C}
& = \sum_{\mu=1}^{d_B} \partial_n 
\left\{ 
\sum_{\lambda,\zeta \in \mathscr{B}_{n,n}} 
\bra{\Phi_\mu^{\otimes n}} \Theta_{\lambda,B} \ket{\Phi_\mu^{\otimes n}}
\, \mathsf{Wg}_d(\Theta_\lambda,\Theta_\zeta) \,
\bra{\Psi_0^{\otimes n}} \Theta_{\zeta,AB} \ket{\Psi_0^{\otimes n}}
\right. \nonumber \\
& 
\qquad \qquad \qquad \left. \times \left[ \sum_{z_1\dots z_n=1}^{d_A} \bra{z_1, \dots z_n} \Theta_{\lambda,A} \ket{z_1,\dots z_n} - \sum_{z=1}^{d_A} \bra{z^{\otimes n}} \Theta_{\lambda,A} \ket{z^{\otimes n}} \right]
\right\}_{n=1}.
\label{eq:avg_coherence1}
\end{align}

Here we recognize a partition function with the general structure described in Sec.~\ref{subsec:mapping}, Eq.~\eqref{eq:partitionfunction_general}, characterized by a bulk Boltzmann weight and ``probe'' fields with special commutant elements on subsystem $A$. 
The latter are associated to special set partitions that we name as follows:
\begin{align}
    \sum_{z=1}^{d_A} \ket{z^{\otimes n}}\bra{z^{\otimes n}}
    & := d_A^{1/2} \Theta_{\lambda_\text{min}},
    \qquad \lambda_\text{min} = \{ \{1,1',\dots n,n'\}\} \in\mathscr{B}_{n,n}, \\
    \sum_{z_1,\dots z_n=1}^{d_A} \ket{ z_1, \dots z_n}\bra{z_1\dots z_n}
    & := d_A^{n/2} { \Theta_{\lambda_\text{max}} },
    \qquad \lambda_\text{max} = \{ \{1,1'\},\dots \{n,n'\}\}  \in\mathscr{B}_{n,n}.
\end{align}
The set partitions $\lambda_\text{min}$, $\lambda_\text{max}$ have the minimum and maximum possible number of blocks, $\#\lambda = 1$ and $n$, respectively; they are illustrated in Fig.~\ref{fig:coherence_configs}(b).
These two partitions correspond to the ``probe fields'' $\Theta_{\sigma,A}$ in Eq.~\eqref{eq:partitionfunction_general}, 
with $\lambda_\text{max} \mapsto +$ and $\lambda_\text{min} \mapsto -$ and coefficients $c_+ = d_A^{n/2}$, $c_- = d_A^{1/2}$. 

We have thus obtained the replicated partition functions, for $\sigma = \pm $:
\begin{equation}
    \mathcal{Z}_n(\sigma,\mu)
    = \sum_{\lambda, \zeta\in\mathscr{B}_{n,n}} \mathsf{Wg}_d(\Theta_\lambda,\Theta_\zeta) \mathrm{Tr}(\Theta_{\sigma,A}\Theta_{\lambda,A}) \bra{\Phi_\mu^{\otimes n}} \Theta_{\lambda,B} \ket{\Phi_\mu^{\otimes n}} \bra{\Psi_0^{\otimes n}} \Theta_{\zeta, AB}^\dagger \ket{\Psi_0^{\otimes n}}.
\end{equation}
A further simplification, as discussed in Sec.~\ref{subsec:mapping}, is to retain only diagonal terms in the Weingarten function---off-diagonal terms are suppressed by powers of $1/\sqrt{d}$, see Eq.~\eqref{eq:wg_diagonal_permutations}. 
Furthermore, matrix elements of the form $\bra{\psi^{\otimes n}} \Theta_\lambda \ket{\psi^{\otimes n}}$ are real and non-negative for all balanced set partitions $\lambda \in \mathscr{B}_{n,n}$ and all wavefunctions $\ket{\psi}$: indeed,
\begin{equation}
    \bra{\psi^{\otimes n}} \Theta_\lambda \ket{\psi^{\otimes n}}
    = d^{-\#\lambda/2} \sum_{a_1=1}^d\cdots \sum_{a_{\#\lambda}=1}^d \prod_{j=1}^{\#\lambda} |\braket{a_j}{\psi}|^{|\lambda_j|} \geq 0.
    \label{eq:coherence_matrixelement_positive}
\end{equation}
Here we used the fact that each block $\lambda_j$ contains an equal number of ket and bra replicas (the partition is balanced). As a consequence, we can drop the adjoint form $\Theta_{j,AB}^\dagger$ and rewrite, within the diagonal approximation, 
\begin{align}
\mathcal{Z}_n(\sigma,\mu) 
& = \sum_{\lambda \in\mathscr{B}_{n,n}} \mathrm{Tr}( \Theta_{\sigma,A} \Theta_{\lambda,A}) 
e^{-N_B\varepsilon_n(\Theta_\lambda;\mu)}, 
\\
\varepsilon_n(\Theta_\lambda;\mu)
& = - \frac{1}{N_B} \ln  \bra{(\Psi_0\otimes \Phi_\mu)^{\otimes n}} \Theta_{\lambda,ABB} \ket{(\Psi_0\otimes \Phi_\mu)^{\otimes n}},
\label{eq:coherence_energy_density}
\end{align}
where we grouped together the initial state $\ket{\Psi_0}$, on $AB$, and the final measurement state $\ket{\Phi_\mu}$, on $B$, to obtain a single state on a Hilbert space of dimension $D:= d_A d_B^2$. We have also used the tensor product property $\Theta_{\lambda,AB} \otimes \Theta_{\lambda,B} = \Theta_{\lambda, ABB}$ of the commutant basis to combine the operators into one. 
Note that the phase function $\varphi_n$ from Eq.~\eqref{eq:partition_function_complex_energy} vanishes identically in this case because the relevant matrix elements are real and non-negative. 

\subsection{Energy landscape and leading configurations} \label{subsec:coherence_leadingconfig}

We now analyze the energy landscape defined by the combined input-measurement state $\ket{\Psi_0\otimes \Phi_\mu}$ via Eq.~\eqref{eq:coherence_energy_density}. 
Let us introduce the bitstring probability distribution 
\begin{equation} 
p_z := |\braket{z}{\Psi_0\otimes \Phi_\mu}|^2, \qquad z\in \{0,1\}^{N_A+2N_B}.
\end{equation} 
Note that this is a different distribution from the $p_U(z)$ introduced earlier: this distribution is only a property of the input and measurement states, independent of the unitary $U$; and the bitstring $z$ in this case spans both the input state $\ket{\Psi_0}$ on $AB$ and the measurement basis $\ket{\Phi_\mu}$ on $B$, so there are $D = d_A d_B^2$ bitstrings in total. We omit the dependence on $\mu$ from $p_z$ for notational convenience. 
In terms of the distribution $\{p_z\}_{z=1}^D$, using the general structure of Eq.~\eqref{eq:coherence_matrixelement_positive} we have
\begin{equation}
    \bra{(\Psi_0\otimes \Phi_\mu)^{\otimes n}} \Theta_{\lambda,ABB} \ket{(\Psi_0\otimes \Phi_\mu)^{\otimes n}} 
    = D^{-\#\lambda/2}  \prod_{j=1}^{\#\lambda} \sum_{z=1}^D p_z^{|\lambda_j|/2},
\end{equation}
where $\lambda_j$ represents the $j$-th block of partition $\lambda$ and $|\lambda_j|$ is its cardinality; note that since $\lambda\in\mathscr{B}_{n,n}$ is a balanced partition, $\lambda_j$ must contain an equal number of kets and bras, so $|\lambda_j|$ is even for all $j$. 
Introducing the $k$-th R\'enyi entropy of coherence for the state $\ket{\Psi_0\otimes \Phi_\mu}$, 
\begin{equation} 
R_{C,k}(\Psi_0\otimes \Phi_\mu) = - \frac1{k-1} \ln \sum_{z=1}^D p_z^k,
\end{equation}
we have
\begin{align}
\varepsilon_n(\Theta_\lambda;\mu)
& = (\#\lambda)\ln2 + \sum_{j=1}^{\#\lambda} \left( \frac12 |\lambda_j|-1\right) \frac1{N_B} R_{C,|\lambda_j|/2}(\Psi_0\otimes\Phi_\mu)
\label{eq:energy_density_lambda}
\end{align}
up to $O(N_A/N_B)$ corrections. 
We may further simplify this formula by introducing the $k$-th R\'enyi entropy density $r_k := \frac1{2N_B}R_{C,k}(\Psi_0\otimes \Phi_\mu)$ and defining $m_k(\lambda) := | \{j:\ |\lambda_j|=2k\}|$, the number of blocks of size $2k$ in $\lambda$ (recall all the blocks have even size because partitions are balanced). This gives
\begin{equation}
\varepsilon_n(\Theta_\lambda;\mu) = \sum_{k=1}^n m_k(\lambda) [\ln 2 + 2(k-1) r_k]. \label{eq:energy_density_mk}
\end{equation}
The physics of the model is thus captured by the R\'enyi entropies of coherence, i.e., the R\'enyi entropies of the classical bitstring distribution $\{p_z\}_{z=1}^D$, with R\'enyi index $k$ determining the energy cost of partition blocks of cardinality $|\lambda_j| = 2k$.

To gain some intuition on the resulting physics, 
we start by examining a simple class of states: {\it subset-phase states}~\cite{aaronson_quantum_2023,giurgica-tiron_pseudorandomness_2023}, defined by the property
\begin{equation}
    p_z = \left\{ 
    \begin{aligned}
        & |\mathcal{S}|^{-1} & \text{ if } z\in\mathcal{S}, \\
        & 0 & \text{ otherwise},
    \end{aligned}
    \right.
\end{equation}
for some subset of the computational basis $\mathcal{S} \subseteq \{0,1\}^{N_A+2N_B}$. 
The {``mixed-basis'' states} of Ref.~\cite{liu_coherence_2026} are of this form. 
These states have a flat R\'enyi entropy spectrum, $R_{C,k} := \ln |\mathcal S|$ for all integer $k\geq 0$, which greatly simplifies the potential landscape.
We have $r_k = r_0 = \frac{1}{2N_B} \ln |\mathcal S|$ for all $k$, 
and thus
\begin{equation}
    \varepsilon_n(\Theta_\lambda;\mu) 
    = \sum_{k=1}^n m_k(\lambda) [\ln 2 - 2r_0 + 2kr_0]
    = (\ln 2 - 2r_0) \#\lambda + 2n r_0,
\end{equation}
where we used the sum rules $ \sum_k m_k(\lambda) = \#\lambda$ (counting of all blocks) and $\sum_k 2km_k(\lambda) = 2n$ (counting of all replicas). 
In this case the potential depends on $\lambda$ exclusively through its number of blocks $\#\lambda$, and the dependence is a simple linear tilt (up to the additive constant $2nr_0$). The sign of the tilt changes at $r_0 = \frac12 \ln 2$, signaling a phase transition: 
\begin{itemize}
    \item Below threshold ($r_0 < \frac12 \ln 2$), the tilt is positive and favors coarse partitions (minimizing the number of blocks $\#\lambda$), leading to the unique ground state $\lambda_\text{min} = \{\{1,1',\dots, n,n'\}\}$. It is straightforward to check that the overlap between $\Theta_{\lambda_\text{min}}$ and the probe configurations $c_\sigma \Theta_{\sigma,A}$ on $A$ is given by 
    \begin{equation}
        c_\sigma \mathrm{Tr}(\Theta_{\sigma}^\dagger  \Theta_{\lambda_\text{min}} ) 
        = d_A^{\#(\sigma\vee\lambda_\text{min})-\#\lambda_\text{min}/2}
        = d_A^{1/2}, \qquad \sigma = \pm 
    \end{equation}
    (recall $\lambda_\text{min}\vee\sigma = \lambda_\text{min}$ for all $\sigma$, and $\#\lambda_\text{min} = 1$). Since this is independent of $\sigma = \pm$, we have $c_+ \mathcal{Z}_n(+,\mu) - c_- \mathcal{Z}_n(-,\mu) = 0$ identically, for all replica indices $n$ and all measurement outcomes $\mu$. Analytic continuation then gives $\overline{R}_C = 0$, a resourceless phase.  
    \item Above threshold ($r_0 > \frac12 \ln 2$), the tilt favors fine partitions with $\#\lambda=n$. The ground state is $n!$-fold degenerate, comprising all the balanced set partitions of the form $\{\{1,\pi(1')\},\dots \{n,\pi(n')\}\}$ for some permutation $\pi \in S_n$ (the partition we labeled $\lambda_\text{max}$ is obtained when $\pi$ is the identity permutation). 
    Such partitions clearly correspond to the elements of the $n$-th Haar commutant:
    \begin{equation}
        \Theta_{\{\{1,\pi(1)\}, \dots \{n,\pi(n')\}\}}
        = D^{-n/2} \sum_{a_1,\dots a_n} \ket{a_1,\dots a_n} \bra{a_{\pi^{-1} (1)}, \dots a_{\pi^{-1} (n)}} \propto \hat{\pi},
    \end{equation}
    with $\hat\pi \in \mathrm{Com}(U(d)^{\otimes n})$ the replica permutation associated to $\pi\in S_n$. 
    Thus, restricting the $\lambda$ summation to these partitions amounts to replacing $\ev{U\in G_\mathrm{free}}$ with $\ev{U\in U(d)}$ (Haar average over all unitaries) in the calculation. The scrambled state $U\ket{\Psi_0}$ becomes a Haar-random state, and its PE is Haar-random~\cite{Cotler2023StateDesigns}. This gives the resourceful Haar-random phase, with $\overline{R}_C = \sum_{k=2}^{d_A} 1/k$~\cite{Singh2016AverageCoherence}. 
\end{itemize}
This result agrees perfectly with Ref.~\cite{liu_coherence_2026} where the same transition in mixed-basis states was predicted with another method and verified numerically.

Away from subset states, the energy landscape becomes more complex due to nontrivial dependence of $R_{C,k}$ on the R\'enyi-index $k$: the energy $\varepsilon_n(\Theta_\lambda;\mu)$, Eq.~\eqref{eq:energy_density_lambda}, depends not only on the number of blocks $\#\lambda$ but also on the block sizes $|\lambda_i|$. 
However, as we show next, the ground state energy is still achieved by the extremal partitions $\lambda \in \mathscr{B}_{n,n}$ with $\#\lambda = 1$ or $\#\lambda = n$, even with a non-flat R\'enyi entropy spectrum; comparing their energies allows us to determine the transition point at each replica number $n$ which we can then continue to $n\to 1^+$.  

To show this, we prove the following energy lower bound: 
\begin{align}
    \varepsilon_n(\Theta_\lambda; \mu) 
    & \geq \min\{ \varepsilon_n(\Theta_{\lambda_\text{min}};\mu), \varepsilon_n(\Theta_{\lambda_\text{max}};\mu) \}. \label{eq:coherence_energy_lowerbound}
\end{align}
This bound implies that the ground state is always attained either by
$\lambda_\text{min}$ or by the replica permutations (Haar commutant) including  
$\lambda_\text{max}$.

The proof of Eq.~\eqref{eq:coherence_energy_lowerbound} is as follows. 
First we note that the R\'enyi entropy densities $r_k := \frac{1}{2N_B}R_{C,k}(\Psi_0 \otimes\Phi_\mu)$ are monotonic in their index: $r_{k+1}\leq r_k$. 
Therefore, 
\begin{align}
    \varepsilon_n(\Theta_\lambda;\mu) 
    & = \sum_{k=1}^n m_k(\lambda)[\ln 2 +2(k-1) r_k] \nonumber \\
    & \geq  \sum_{k=1}^n m_k(\lambda)[\ln 2 +2(k-1) r_n]
    = (\ln 2 - 2r_n) (\#\lambda) + 2nr_n. \label{eq:partitions_energy_ineq}
\end{align}
The lower bound in Eq.~\eqref{eq:partitions_energy_ineq} is a linear function of $\#\lambda$ that takes on the following extreme values in the relevant range $1\leq \#\lambda\leq n$:
\begin{align}
(\ln 2 - 2r_n) (\#\lambda) + 2nr_n = 
\left\{ 
\begin{aligned}
    & \ln 2 + 2(n-1) r_n
    & (\#\lambda = 1) \\
    & n\ln 2 
    & (\#\lambda = n)    
\end{aligned}
\right.
\end{align}
It is straightforward to check that these extreme values are attained by the energy $\varepsilon_n$ at $\lambda_\text{min}$ and $\lambda_\text{max}$ respectively:
\begin{align}
\varepsilon_n(\Theta_{\lambda_\text{min}};\mu) 
& = \ln 2 + 2(n-1)r_n,  \\ 
\varepsilon_n(\Theta_{\lambda_\text{max}};\mu) 
& = n\ln 2.
\end{align}
Substituting these into Eq.~\eqref{eq:partitions_energy_ineq} yields Eq.~\eqref{eq:coherence_energy_lowerbound}.

\begin{figure}
    \centering
    \includegraphics[width=0.99\linewidth]{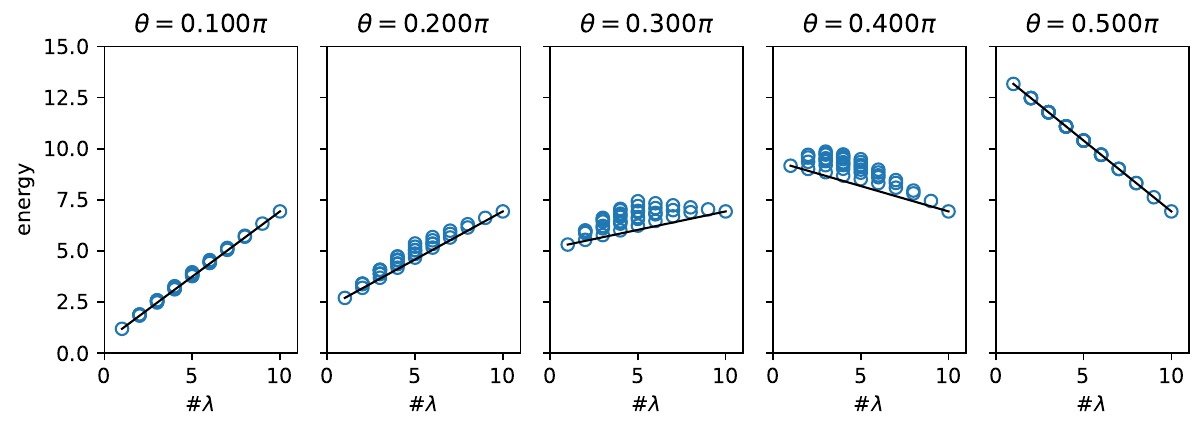}
    \caption{Energy landscape for the coherence transition, Eq.~\eqref{eq:energy_density_mk}.
    The energies of all partitions $\lambda \in \mathcal{B}_{n,n}$, at $n=10$ replicas, are shown as a function of the number of blocks $\#\lambda$ (open circles) for a local product tilted basis of angle $\theta$, the same for input state and measurement basis. The lower bound Eq.~\eqref{eq:coherence_energy_lowerbound} is represented by the solid line. It is always saturated by $\lambda_{\rm min}$ and $\lambda_{\rm max}$ (leftmost and rightmost point respectively). For $\theta = \pi/2$ ($X$ basis), the state $\ket{\Psi_0 \otimes \Phi_\mu}$ is a subset state, with flat R\'enyi-entropy spectrum, so the energy depends only on $\#\lambda$ (all datapoints collapse on the bound).  
    }
    \label{fig:coherence_landscape}
\end{figure}

The bound in Eq.~\eqref{eq:partitions_energy_ineq} also prevents any additional degenerate ground states if $r_n \neq \frac12 \ln 2$. 
At $r_n = \frac12\ln 2$ we have a level crossing between $\lambda_\text{min}$ and $\lambda_\text{max}$, and other partitions may also become degenerate (for example if $r_k = \frac12 \ln 2$ for all $k$, the case of subset states, then {\it all} partitions are degenerate). 
Fig.~\ref{fig:coherence_landscape} shows numerical data for tilted bases of variable tilt angle $\theta$ which illustrates the validity of this bound.

Taking the difference of the two candidate ground state energies and Taylor-expanding in small $n-1$ gives
\begin{align}
    \varepsilon_n (\Theta_{\lambda_\text{max}};\mu) - \varepsilon_n(\Theta_{\lambda_\text{min}};\mu) 
    & = (n-1)(\ln 2 - 2r_n)\nonumber \\
    & = (n-1)(\ln 2 - 2r_1) + O((n-1)^2).
\end{align}
As we take the replica limit $n\to 1^+$, this energy difference is positive if $\frac12 \ln 2 > r_1$ and negative otherwise. 
The result is a predicted threshold at $r_1 = \frac12 \ln 2$, with $r_1 = \frac{1}{2N_B}R_{C}(\Psi_0 \otimes \Phi_\mu)$, the (von Neumann) relative entropy of coherence of the combined input-measurement state. 
Recalling additivity of $R_C$, we thus arrive at the following prediction for the threshold, up to $o(N)$ corrections: 
\begin{equation}
    R_C(\ket{\Psi_0}) + R_C( \ket{\Phi_\mu}) = N \ln 2.
\end{equation}
This universal threshold at relative entropy of coherence density of $1/2$ bit per qubit is consistent with numerical observations and analytical predictions obtained through complementary methods in Refs.~\cite{liu_coherence_2026,feng2026resource}.

Note that for all single-qubit tensor product bases, the relative entropy of coherence is independent of the measurement outcome $\mu$, so the predicted threshold is common to the entire PE. For more general measurement bases, different states in the PE may cross the threshold at different parameter values, which corresponds to disorder in the statistical-mechanical problem and can broaden the transition (we return to this point in our discussion of criticality next).

\subsection{Replica limit and critical exponent} \label{subsec:coherence_critical}

The approach of Sec.~\ref{subsec:coherence_leadingconfig} has allowed us to establish the existence of the two phases, locate the phase transition at each replica number, and extrapolate it to the replica limit $n\to 1$. 
However, this approach does not resolve finer details of the criticality, in particular the scaling exponent $\nu$. 
Studying the phase transition in more detail would require taking the replica limit of the full partition function, without restricting the sum to a small set of tractable leading configurations first. This is currently beyond reach of our methods. 

Nevertheless, here we show that the replica limit can be taken for one part of the relative entropy of coherence, representing the Shannon entropy of the classical measurement record [see Eq.~\eqref{eq:coherence_as_entropy_diff}],
\begin{equation}
    \overline{S}_\text{cl.}
    = - \ev{U\in G_\text{free}} \sum_\mu p_U(\mu) \log p_U(\mu),
    \label{eq:shannon_entropy_meas_record}
\end{equation}
under an additional limit of large {\it subsystem} size, $d_A \gg 1$ (still within the usual thermodynamic limit $d_B \gg d_A$). This limit allows us to systematically restrict the partition function sum to a special, but still large, family of configurations whose contributions can be summed analytically and then continued to $n\to 1^+$. 
We expect the joint-entropy term in Eq.~\eqref{eq:coherence_as_entropy_diff} to exhibit the same scaling, but we do not have comparable control over it.

We present the details of our calculation in Appendix~\ref{app:coherence}; here we report the result:
\begin{align}
\overline{S}_\text{cl.} 
& \simeq \frac{1}{d_B}\sum_{\mu=1}^{d_B} \sum_{z=1}^D p_z(\mu) \min \left\{ -\ln  p_z (\mu), \ 
N_B \ln 2 \right\},
\label{eq:scl_sum_min}
\end{align}
where the approximation is up to $O(\log N_B)$ and $O(1/d_A)$. 
Our analysis assumes that the bitstring probabilities $\{ p_z(\mu) = |\braket{z}{\Psi_0\otimes \Phi_\mu}|^2\}_{z=1}^D$ take on a small number of distinct values (compared to $D = 2^{N_A+2N_B}$). 
This holds in many cases of physical interest:
for example, in subset states there are only two distinct values---$p_z = 1/|\mathcal S|$ and $p_z = 0$; in spatially uniform local product states $(\sqrt{a}\ket{0}+\sqrt{1-a}\ket{1})^{\otimes N}$, $p_z$ takes on $N+1$ distinct values ($a^{N-h}(1-a)^h$ with $0\leq h\leq N$); etc. 

The result in Eq.~\eqref{eq:scl_sum_min} differs from keeping only the leading configurations (Sec.~\ref{subsec:coherence_leadingconfig}) by having the minimum inside the $z$-sum, instead of outside. 
This  quantitatively explains both types of critical behaviors observed in the coherence transition. 
\begin{itemize}
\item For subset states, all the non-zero $p_z$'s are equal to $1/|\mathcal S|$, so the minimum can be taken outside the sums:
\begin{equation}
    \overline{S}_\text{cl.}
    =
    \min \{ \ln|\mathcal S|, N_B\ln 2\}. 
\end{equation}
For a subset state where a fraction $0\leq \kappa\leq 1$ of single-qubit bases are maximally resourceful (e.g., $X$ basis) while the rest are free ($Z$ basis), one has $\ln |\mathcal S| = (N_A+2N_B)\kappa \ln 2$. The transition happens at $\kappa_c = \frac12$, and the crossover is determined by the finite-size resolution on $\kappa$, $\delta \kappa\sim 1/N$, corresponding to critical exponent $\nu = 1$. 
\item For uniform local product states, we have 
\begin{equation} 
-\ln p_z = -\sum_{i=1}^{N_A+2N_B} \ln q_{z_i} \label{eq:info_density}
\end{equation} 
where $z_i$ is the $i$-th bit of bitstring $z$ and $q$ is the local binary probability distribution on each qubit (the same on all sites $i$). 
Note that $0\leq i<N_A+2N_B$ runs over both input and measurement qubits; one can allow for distinct local bases in the input and measurement qubits by a straightforward generalization of the argument. 
Assuming $\ln q$ has finite mean and variance (i.e., $q_0 \neq 0$, $1/2$, $1$), the sum in Eq.~\eqref{eq:info_density} exhibits central-limit behavior:
\begin{equation} 
-\frac{\ln p_z}{N_B} \simeq 2(-q_0\ln q_0 - q_1 \ln q_1) + O(N_B^{-1/2})
:= 2R_C(\ket{\psi_0}) + O(N_B^{-1/2})
\end{equation} 
with high probability over $z \sim p_z$. Here $\ket{\psi_0}$ is a single-qubit state making up the local product basis, with $q_0 = |\braket{0}{\psi_0}|^2$ and $q_1= |\braket{1}{\psi_0}|^2$, and $R_C(\ket{\psi_0}) = -q_0 \ln q_0 - q_1 \ln q_1$ is its relative entropy of coherence. 
While the location of the threshold stays the same, the finite-size broadening is now dominated by the central-limit fluctuations $O(N_B^{-1/2})$, giving scaling exponent $\nu = 2$. 
\end{itemize} 

\begin{figure}
    \centering
    \includegraphics[width=0.99\linewidth]{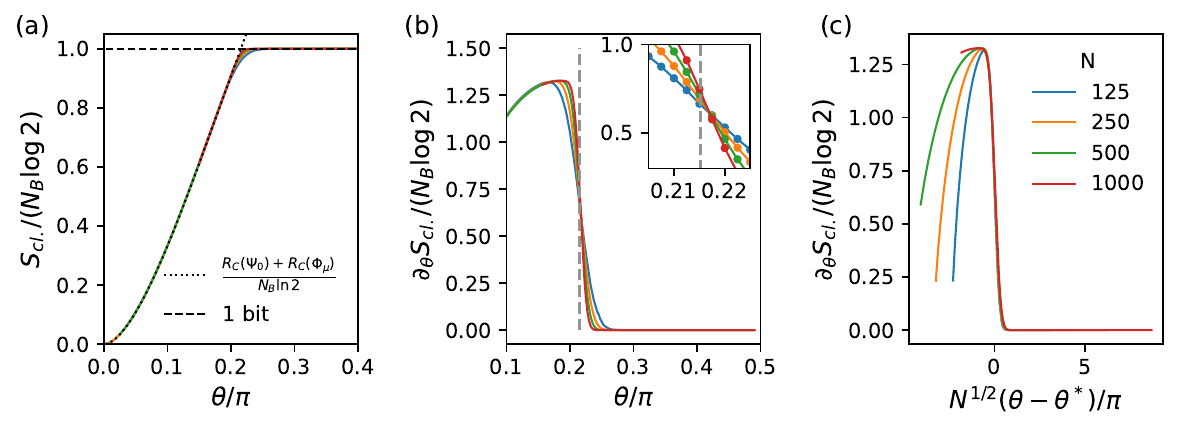}
    \caption{Numerical evaluation of Eq.~\eqref{eq:scl_sum_min}, the replica-limit result for the Shannon entropy of the classical measurement record, for tilted local product bases of angle $\theta$ (the same for the input state $\ket{\Psi_0}$ and the measurement basis state $\ket{\Phi_\mu}$). 
    (a) The Shannon entropy $S_{\rm cl}$ closely tracks the injected coherence (dotted line) until saturation to its maximum ($N_B$ bits). Increasing system size yields a progressively sharper rounding.
    (b) The derivative $\partial_\theta S_{\rm cl}$ has a finite-size crossing near the predicted transition angle, $\theta^\ast \simeq 0.215\pi$ (solution to $H_2(\cos^2(\theta/2)) = \frac12 \ln2$, with $H_2$ the binary entropy), vertical dashed line. 
    (c) The predicted scaling exponent $\nu = 2$ gives an excellent collapse in the critical region. 
    }
    \label{fig:shannon_formula_test}
\end{figure}

The scaling exponent $\nu=1$ for subset state is in agreement with the numerical results of Ref.~\cite{liu_coherence_2026} for mixed-basis states. 
For tilted-basis states, a numerical evaluation of $\overline{S}_{\rm cl}$ (more precisely of the formula from Eq.~\eqref{eq:app_scl_sampled_formula} in Appendix~\ref{app:coherence}, which is upstream of Eq.~\eqref{eq:scl_sum_min}), shown in Fig.~\ref{fig:shannon_formula_test},  confirms the prediction of the threshold location and of the scaling exponent $\nu = 2$. We note that the numerical calculation can be carried out up to extremely large system sizes, limited only by machine precision. 

It is worth remarking that $\nu = 2$ in the case of local product states does not arise from physical disorder. The input and measurement bases are spatially uniform, any disorder in the dynamics is averaged over, and Born-rule randomness in the measurement outcomes is irrelevant, since different outcomes $\mu$ can be reabsorbed into a relabeling of the basis states\footnote{If the single-qubit basis state for outcome $\mu_i = 0$ has probability distribution $(q_0, q_1)$, then the orthogonal state obtained for $\mu_i = 1$ has probabilities $(q_1,q_0)$.} $\{ \ket{z}\}$.
Rather, $\nu = 2$ arises from fluctuations in the ``probability-of-probabilities'' (PoP)~\cite{Shaw2025HilbertErgodicity}, the distribution of $\{p_z\}$. In the case of subset states, where the PoP is perfectly peaked at $1/|\mathcal S|$ with no fluctuations, one recovers the ``clean'' scaling $\nu = 1$. 

Nevertheless, Born-rule randomness can impact the critical scaling when going beyond single-qubit product bases for the measurements. 
In the general case, including entangled bases, one must reinstate the $\mu$-dependence explicitly. This yields another disorder mechanism that can independently broaden the transition. Specifically, since each outcome $\mu$ has its own threshold $R_C(\Psi_0 \otimes \Phi_\mu) = N \ln 2$, different outcomes $\mu$ may cross the threshold at different values of the control parameters, giving an outcome-dependent critical point $\alpha_c(\mu)$. This also acts as a source of disorder broadening (the standard Chayes-Chayes-Fisher-Spencer mechanism~\cite{CCFS1986}); for short-range entangled bases, central limit behavior again gives $\nu = 2$. 

These two mechanisms for $\nu = 2$ (intrinsic variance of the PoP vs Born-rule randomness across measurement outcomes) are conceptually distinct and may appear independently. 
For example, as already discussed, a generic single-qubit product basis gives rise to the first mechanism but not the second (since all possible measurement outcome states $\ket{\Phi_\mu}$ have exactly the same coherence);
on the contrary, a subset state measured in a tensor product of two-qubit entangled bases $\left \{\ket{00}, \frac{\ket{01}+\ket{10}}{\sqrt 2}, \frac{\ket{01}-\ket{10}}{\sqrt 2},\ket{11} \right\}$ experiences the second mechanism but not the first (since each measurement outcome $\mu$ makes $\ket{\Psi_0}\otimes\ket{\Phi_\mu}$ a subset state, giving a perfectly peaked PoP, but different outcomes can give different subset cardinalities with central-limit fluctuations in coherence). The presence of any one mechanism is sufficient to give $\nu = 2$. 

Finally, it is interesting to note that the scaling exponent $\nu$ can be modified by engineering states with different PoP fluctuations. 
In particular, if 
\begin{equation} 
\sum_z p_z \left(-\ln p_z + \overline{\ln p_z}\right)^2 \sim N_B^{2\eta}
\qquad 
(0\leq \eta\leq 1),
\end{equation} 
one would obtain a crossover of width $\sim N_B^{\eta - 1}$, corresponding to $\nu = \frac1{1-\eta}$. Here $\eta = 0$ (no fluctuations) recovers $\nu = 1$ as in subset states, whereas $\eta = 1/2$ (central limit fluctuations) recovers $\nu = 2$. Suitably engineered long-range-entangled states in principle allow any exponent $\nu \geq 1$. 


\section{Non-stabilizerness (magic) \label{sec:magic}}

We next apply our framework to the QRT of non-stabilizerness, or magic.  
Understanding how magic is created, spread and destroyed in many-body systems is central to magic-state preparation and fault-tolerant quantum computation~\cite{BravyiKitaev2005,Veitch_2014,Howard_campbell_2017}. 
In the context of deep thermalization, magic is known to enhance the randomness of projected ensembles~\cite{vairogs_magic_2025,Loio_Quantumstatedesign_2025}, where the distance to a $k$-design is controlled by the stabilizer entropy of the parent state; 
Ref.~\cite{feng2026resource} found instead a sharp transition when the dynamics is Clifford.
A distinctive feature of the QRT of magic, as compared to coherence, is that the relevant block structure giving rise to ``block sharpening''~\cite{feng2026resource} occurs in operator space, rather than in the Hilbert space of states. Namely, Pauli operators play a similar role as the bitstrings do for the QRT of coherence, Sec.~\ref{sec:coherence}. 
For this reason, we work in a doubled Hilbert space which lets us represent operators $O$ as states $\sket{O}$, using the vectorization introduced in Sec.~\ref{sec:setup}.
Specifically, we introduce left and right copies of the $N$-qubit Hilbert space $\mathcal H_L\otimes\mathcal H_R$.
We envision each copy of $\mathcal H$ as a qubit chain and refer to each left-right pair of qubits as a ``rung''. We take the initial state to be a product of single-rung Choi states, $\sket{\Psi_0} = \sket{u_0}^{\otimes N}$,
where $u_0$ is an arbitrary one-qubit unitary. 
Note that $\sket{u_0} = (u_0 \otimes \mathbb{I})\sket{\mathbb{I}}$ where $\sket{\mathbb I} = \frac{1}{\sqrt 2} (\ket{00} + \ket{11})$ is the standard EPR state, including normalization. 
The doubled state evolves as
\begin{equation}
    \sket{\Psi_0}
    \longmapsto
    \left(U\otimes U^\ast\right)\sket{\Psi_0},
    \qquad
    U\sim \mathrm{Unif}(\mathcal C_N),
\end{equation}
where $\mathcal C_N$ denotes the $N$-qubit Clifford group. 
Since $(U\otimes U^\ast)\sket{O}=\sket{UOU^\dagger}$, this is the Choi state of the Heisenberg-evolved operator $Uu_0^{\otimes N}U^\dagger$.
We partition the $N=N_A+N_B$ rungs into subsystems $A$ and $B$, where $A$ hosts the PE and $B$ is measured in
the local orthonormal basis
\begin{equation}
    \left\{
    \sket{u_mP_\mu}:\, \mu=0,x,y,z
    \right\},
\end{equation}
where $u_m$ is an arbitrary one-qubit unitary, $P_0 = \mathbb{I}_2$ (one-qubit identity) and $P_x$, $P_y$, $P_z$ are the single-qubit Pauli matrices. 
It is straightforward to verify orthonormality of these states for any unitary $u_m$. 
A measurement record
$\mu=(\mu_j)_{j\in B}$ corresponds to the product state
\begin{equation}
    \sket{\Phi_\mu}_B
    =
    \bigotimes_{j\in B}
    \sket{u_mP_{\mu_j}}.
\end{equation}
The resulting projected ensemble on $A$ is denoted by $\mathcal E_U = \left\{ \bigl(p_U(\mu),\sket{\psi_U(\mu)}_A\bigr) \right\}_{\mu}$.
It is convenient to introduce the unnormalized projected states
\begin{equation}
    \sket{\widetilde\psi_U(\mu)}_A
    =
    {}_B\sbra{\Phi_\mu}
    (U_L\otimes U_R^\ast)
    \sket{\Psi_0}.
\end{equation}
The probability $p_U(\mu)$ and normalized projected state
$\sket{\psi_U(\mu)}_A$ are then given by
\begin{equation}
    p_U(\mu)
    =
    \sbraket{\widetilde\psi_U(\mu)}
              {\widetilde\psi_U(\mu)},
    \qquad
    \sket{\psi_U(\mu)}_A
    =
    \frac{\sket{\widetilde\psi_U(\mu)}_A}
         {\sqrt{p_U(\mu)}}.
\end{equation}

We quantify the magic of a pure projected state using the second
stabilizer R\'enyi entropy (SSRE) \cite{Leone_Stabilizer_2022,Haug2023stabilizerentropies,Leone_Stabilizer_2024},
\begin{equation}
    R_M(\sket{\psi}_A)
    :=
    -\ln\left[
    \frac{1}{4^{N_A}}
    \sum_{P_A,Q_A\in\mathcal P_{N_A}}
    \left|
    {}_A\sbra{\psi}
    (P_A\otimes Q_A)
    \sket{\psi}_A
    \right|^4
    \right],
    \label{eq:magic_ssre}
\end{equation}
where $\mathcal{P}_{N_A}$ denotes the set of $N_A$-qubit Pauli strings. Note that the independent sums over $P_A$ and $Q_A$ simply give an arbitrary element of $\mathcal{P}_{2N_A}$. The physical projected-ensemble average of the SSRE is
\begin{equation}
    \overline R_M
    =
    \mathbb E_{U\in\mathcal C_N}
    \left[
    \sum_\mu p_U(\mu)
    R_M\!\left(\sket{\psi_U(\mu)}_A\right)
    \right].
    \label{eq:magic_average}
\end{equation}

\begin{figure}
    \centering
    \includegraphics[width=1.0\linewidth]{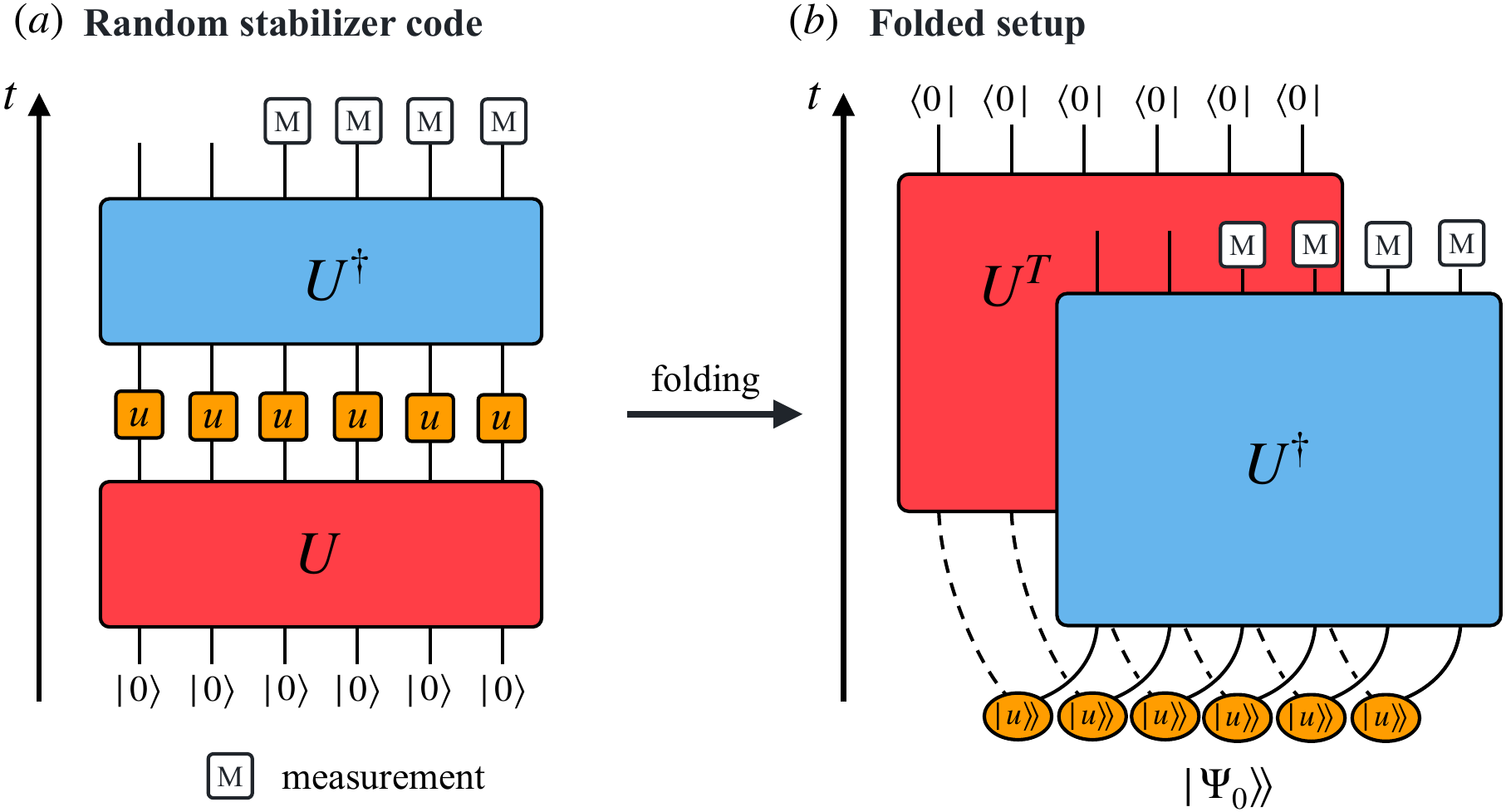}
    \caption{Illustration of the mapping from $(a)$ a random stabilizer code to $(b)$ our doubled Hilbert space setup. The coherent noise $u^{\otimes N}$ is illustrated as our initial state $\sket{\Psi_0}$, while the original input state $\ket{0}^{\otimes N}$ is understood as forced measurement on the right side.}
    \label{fig:magic_mapping}
\end{figure}

Before turning to the theoretical details of the magic transition, we note that our setup also applies to random stabilizer codes under coherent noise. Previous work suggest that such codes can exhibit a phase transition in the average magic of the output states~\cite{Niroula_PT_2024,Turkeshi_Error_2024,SierantTurkeshi2026}. As shown in Fig.~\ref{fig:magic_mapping}, this setup starts with an $N$-qubit system initialized in $|0\rangle^{\otimes N}$, followed by a random Clifford encoding gate $U$ and coherent noise $u^{\otimes N}$. The system is then decoded by $U^\dagger$, and subsystem $B$ is measured, leaving an output state on $A$ whose magic is of interest. This setup can be mapped to our doubled Hilbert space construction, as illustrated in Fig.~\ref{fig:magic_mapping}. The only difference is that the right subsystem is forced onto $|0\rangle^{\otimes N}$, corresponding to a different boundary condition that does not affect the bulk physics. The magic transition studied in previous work can therefore be understood within our framework.


\subsection{Commutant algebra of the Clifford group}
\label{subsec:magic_commutant}

Following the general approach outlined in Sec.~\ref{sec:setup}, we will express the magic monotone Eq.~\eqref{eq:magic_average} as a polynomial function of $U\otimes U^\ast$ through a replica trick, then perform exact averages over random unitaries using the corresponding twirling channel, which is expressed in terms of the commutant algebra of the subgroup $G_\text{free}$, in this case the Clifford group $\mathcal{C}_N$.
We use the Pauli-monomial
parametrization of the Clifford commutant introduced in Ref.~\cite{Bittel2026completetheoryof,Bittel2026operational,gross_schurweyl_2021}.
In this parameterization, a Pauli monomial acting on $k$ replicas is labelled by a pair of binary matrices $(V,M)$, where $V$ is $k\times l$ with columns $(v_1,\dots v_l)$ of even Hamming weight and $M$ is $l\times l$ and antisymmetric (i.e., symmetric with vanishing diagonal). The Pauli monomial is then given by
\begin{align}
\Theta(V,M)
&:=
\frac{1}{2^{Nl}}
\sum_{P_1,\ldots,P_l\in\mathcal P_N}
\left[
\prod_{a=1}^{l}P_a^{\otimes v_a}
\right]
\left[
\prod_{1\leq a<b\leq l}
\chi(P_a,P_b)^{M_{ab}}
\right],
\label{eq:pauli_monomial}
\\
P^{\otimes v_a}
&:=
\bigotimes_{r=1}^{k}P^{V_{ra}},
\qquad
P^0=\mathbb I,
\quad
P^1=P.
\end{align}
Here the phase $\chi(P_a,P_b)$ is $+1$ if $P_a$ and $P_b$ commute, $-1$ otherwise.
A Pauli monomial is called ``reduced'' when
$\operatorname{rank}_{\mathbb F_2}V=l$.
For the order of limits considered here, where we take $N$ large at fixed replica number, the reduced Pauli monomials form a basis of $\mathrm{Com}(\mathcal C_N^{\otimes k})$ (this holds if
$k\leq N+1$). 
The integer $l$ is known as the ``order'' of the Pauli monomial; it describes the number of independent Pauli summations required to specify the monomial. 

A key simplification, as for the permutation basis of $\mathrm{Com}(U(d)^{\otimes k})$ and the balanced partition basis of $\mathrm{Com}((S_d\ltimes U(1)^d)^{\otimes k})$ encountered before, is that this basis of $\mathrm{Com}(\mathcal{C}_N^{\otimes k})$ factorizes across subsystems:
\begin{equation}
    \Theta_{AB} (V,M) = \Theta_A(V,M) \otimes \Theta_B(V,M). 
\end{equation}
A second simplification comes from the Clifford Weingarten matrix. At fixed replica number,
it becomes asymptotically diagonal as $N\to\infty$, so that off-diagonal elements are suppressed by powers of the inverse Hilbert-space
dimension~\cite{LiVasseurFisherLudwig2024,Bittel2026completetheoryof}:
\begin{equation}
    \mathsf{Wg}(\Theta_i,\Theta_j) = d^{-k} \left( \delta_{ij} + O(1/d) \right) 
    \label{eq:clifford_twirl_almost_diagonal}
\end{equation}

\subsection{Replica partition functions}

To express the SSRE, Eq.~\eqref{eq:magic_ssre}, in a form suitable for the replica calculation, we introduce the unnormalized projected density matrix
\begin{equation}
    \widetilde\rho_U(\mu)
    :=
    \sket{\widetilde\psi_U(\mu)}
    \sbra{\widetilde\psi_U(\mu)}.
\end{equation}
Using $p_U(\mu)=\mathrm{Tr}\,\widetilde\rho_U(\mu)$, the SSRE of the
normalized projected state can be written as
\begin{equation}
    R_M\!\left(\sket{\psi_U(\mu)}_A\right)
    =
    -\ln  \frac{1}{4^{N_A}}\sum_{P_A,Q_A\in\mathcal P_{N_A}}
    \frac{
    \displaystyle
    \mathrm{Tr}\!\left[
    (P_A\otimes Q_A)^{\otimes4}
    \widetilde\rho_U(\mu)^{\otimes4}
    \right]
    }{
    p_U(\mu)^4
    }.
    \label{eq:magic_ssre_unnormalized}
\end{equation}
The numerator and denominator can be written in terms of two special elements of the Clifford commutant algebra,
\begin{align}
    \Theta_{+,A}
    &:=
    \Omega_{4,A} = \frac{1}{4^{N_A}}
    \sum_{P_A,Q_A\in\mathcal P_{N_A}}
    (P_A\otimes Q_A)^{\otimes4},
    \\
    \Theta_{-,A}
    &:=
    (\mathbb I_A\otimes\mathbb{I}_A)^{\otimes4}.
\end{align}
In terms of these elements,
Eq.~\eqref{eq:magic_ssre_unnormalized} can be rewritten as
\begin{align}
    R_M\!\left(\sket{\psi_U(\mu)}_A\right)
    & =
    -\ln
    \frac{\mathrm{Tr}(\Theta_{+,A} \tilde{\rho}_U(\mu)^{\otimes 4})}
    {\mathrm{Tr}( \Theta_{-,A} \tilde{\rho}_U(\mu)^{\otimes 4})} \nonumber \\
    & = -\ln
    \mathrm{Tr}(\Theta_{+,A} \tilde{\rho}_U(\mu)^{\otimes 4}) 
    + \ln 
    \mathrm{Tr}( \Theta_{-,A} \tilde{\rho}_U(\mu)^{\otimes 4}) 
    \label{eq:magic_log_difference}
\end{align}

\begin{figure}[!htb]
    \centering
    \includegraphics[width=1.0\linewidth]{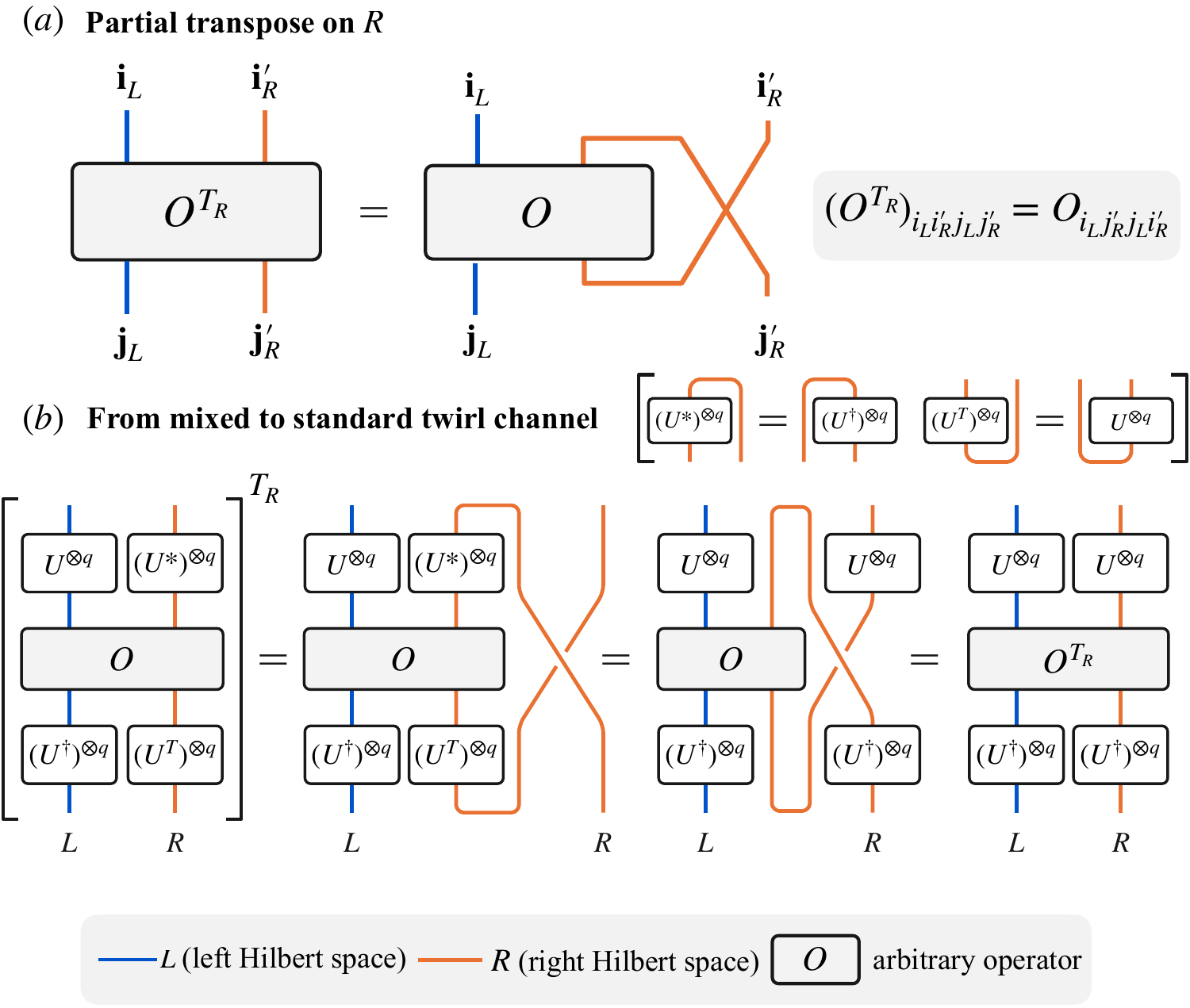}
    \caption{Illustration of partial transpose on the right subsystem. (a) Action of \(T_R\) on the indices of \(O\). (b) Action of \(T_R\) on the operator network \((U\otimes U^{\ast})^{\otimes q}O(U^{\dagger}\otimes U^T)^{\otimes q}\).}
    \label{fig:partial_trasnpose}
\end{figure}

At this stage, the nonlinearity of the logarithm prevents us from directly taking the average over random Clifford unitaries. 
We address this with a replica trick, adapting the general approach from Sec.~\ref{subsec:mapping}. 
Three features distinguish this calculation from that general approach.
(i) The SSRE is not of the form $x\ln x$, but rather it is the logarithm of a ratio; we therefore replicate the argument of each logarithm $n$ times and take $n\to0$, with the Born weight $p_U(\mu)$ supplying one additional replica.
(ii) The sum over outcomes $\mu$ is carried inside the Boltzmann weight.
(iii) Each replica of the doubled Hilbert space contains one $U$ and one $U^\ast$, so $q$ replicas involve the $2q$-th Clifford commutant, after a partial transpose introduced below. We address all these issues in the following. 

For each integer $n\geq 0$, we define 
\begin{equation}
\mathcal Z_n(\sigma)
:= \sum_\mu 
\mathbb E_{U\in\mathcal C_N}
\left[
p_U(\mu)\,
\mathrm{Tr}(\Theta_{\sigma,A} \tilde{\rho}_U(\mu)^{\otimes 4})^n
\right].
\label{eq:magic_unified_replica_partition}
\end{equation}
Each factor $\mathrm{Tr}(\Theta_{\sigma,A} \tilde{\rho}_U(\mu)^{\otimes 4})$ contains four copies of the projected density matrix $\tilde{\rho}_U(\mu)$, while the Born weight contributes one additional copy.
The total number of replicas of $U\otimes U^\ast$ is therefore
\begin{equation}
    q=4n+1.
\end{equation}
The quenched free energies follow from the replica limit $n\to0$, hence $q\to 1$.

To combine the $4n$ SSRE replicas with the additional Born-weight replica,
we define
\begin{equation}
    \Theta_{0\sigma,A}^{(n)}
    :=
    \mathbb I_A \otimes \Theta_{\sigma,A}^{\otimes n}
\end{equation}
With this notation, a typical term in
Eq.~\eqref{eq:magic_unified_replica_partition} takes the form
\begin{align}
&\mathbb E_{U\in\mathcal C_N}
\mathrm{Tr}\!\left[
\Theta_{0\sigma,A}^{(n)}
\widetilde\rho_U(\mu)^{\otimes q}
\right]
\notag\\
&\quad=
\mathbb E_{U\in\mathcal C_N}
\mathrm{Tr}\!\left[
\Theta_{0\sigma,A}^{(n)}
{}_B\sbra{\Phi_\mu^{\otimes q}}
(U\otimes U^\ast)^{\otimes q}
\sket{\Psi_0^{\otimes q}}
\sbra{\Psi_0^{\otimes q}}
(U^\dagger\otimes U^T)^{\otimes q}
\sket{\Phi_\mu^{\otimes q}}_B
\right].
\label{eq:magic_doubled_twirl}
\end{align}
The twirl in Eq.~\eqref{eq:magic_doubled_twirl} is non-standard, since it involves both $U$ and $U^\ast$ on the same side. We bring the twirl into standard
form by taking a partial transpose $T_R$ on all replicas of the $R$ (right) Hilbert space. This operation is defined by, see Fig.~\ref{fig:partial_trasnpose},
\begin{equation}
    (O^{T_R})_{\mathbf{i}_L\mathbf{i}'_R,\mathbf{j}_L\mathbf{j}'_R}
    :=
    O_{\mathbf{i}_L\mathbf{j}'_R,\mathbf{j}_L\mathbf{i}'_R}.
\end{equation}
Using the partial-transpose definition together with $(U^T)^T=U$ and
$(U^\ast)^T=U^\dagger$, as shown in Fig.~\ref{fig:partial_trasnpose}, we obtain
\begin{align}
&\mathbb E_{U\in\mathcal C_N}
(U\otimes U^\ast)^{\otimes q}
O
(U^\dagger\otimes U^T)^{\otimes q}
\notag\\
&\qquad=
\left[
\mathbb E_{U\in\mathcal C_N}
U^{\otimes2q}
O^{T_R}
(U^\dagger)^{\otimes2q}
\right]^{T_R}.
\label{eq:magic_partial_transpose_identity}
\end{align}
The $q$ replicas of $L$ and $q$ replicas of $R$ can now be identified with $2q$
replicas of the same $N$-qubit Hilbert space, so the average on the
right-hand side of Eq.~\eqref{eq:magic_partial_transpose_identity} is the
standard $2q$-replica Clifford twirl. 
Applying the commutant expansion reviewed in Sec.~\ref{sec:setup} gives
\begin{align}
&\mathbb E_{U\in\mathcal C_N}
(U\otimes U^\ast)^{\otimes q}
O
(U^\dagger\otimes U^T)^{\otimes q}
\notag\\
&\qquad=
\sum_{\Theta_1,\Theta_2
\in\mathrm{Com}(\mathcal C_N^{\otimes 2q})}
\Theta_1^{T_R}\,
\mathsf{Wg}_d(\Theta_1,\Theta_2)\,
\mathrm{Tr}\!\left(
    \Theta^{\dagger}_2 O^{T_R}
\right).
\label{eq:magic_partial_transpose_twirl}
\end{align}
Here the trace is over the full $2q$-replica Hilbert space. Using the asymptotic diagonal structure of the Weingarten matrix, Eq.~\eqref{eq:clifford_twirl_almost_diagonal}, we retain the leading diagonal terms and obtain
\begin{align}
\mathcal Z_n(\sigma)
\simeq &  
d^{-2q} \sum_\mu \sum_{\Theta_i \in
\mathrm{Com}(\mathcal C_N^{\otimes 2q})}
\mathrm{Tr}_{AB}\!\left[
    \left(
        \Theta_{0\sigma,A}^{(n)}
        \otimes
        \sket{\Phi_\mu^{\otimes q}}
        \sbra{\Phi_\mu^{\otimes q}}_B
    \right)
    \Theta_{i,AB}^{T_R}
\right]
\notag\\
&\times
\mathrm{Tr}_{AB}\!\left[
    \Theta_{i,AB}^{\dagger}
    \left(
        \sket{\Psi_0^{\otimes q}}
        \sbra{\Psi_0^{\otimes q}}
    \right)^{T_R}
\right].
\label{eq:magic_diagonal_partition_full}
\end{align}
Now, employing the factorization of commutant basis elements across subsystems, 
\begin{equation}
    \Theta_{i,AB}
    =
    \Theta_{i,A} \otimes\Theta_{i,B},
\qquad \qquad 
    \Theta_{i,AB}^{T_R}
    =
    \Theta_{i,A}^{T_R}\otimes\Theta_{i,B}^{T_R},
\end{equation}
we may rewrite the partition function as 
\begin{align}
\mathcal Z_n(\sigma)
\simeq{}&
d^{-2q} \sum_\mu 
\sum_{\Theta_i\in
\mathrm{Com}(\mathcal C_N^{\otimes 2q})}
\mathrm{Tr}_A\!\left[
    \Theta_{0\sigma,A}^{(n)}
    \Theta_{i,A}^{T_R}
\right]
\sbra{\Phi_\mu^{\otimes q}}
\Theta_{i,B}^{T_R}
\sket{\Phi_\mu^{\otimes q}}
\;
\sbra{\Psi_0^{\otimes q}}
\Theta_{i,AB}^{\dagger\,T_R}
\sket{\Psi_0^{\otimes q}}.
\label{eq:magic_diagonal_partition}
\end{align}
Unlike for coherence (Sec.~\ref{sec:coherence}), here the bulk overlaps need not be real. Nevertheless, we can still define a real bulk energy density $\varepsilon_{2q}(\Theta_i)$ via 
\begin{equation}
 e^{-N_B[\varepsilon_{2q}(\Theta_i)+i\varphi_{2q}(\Theta_i)]} :=
    d^{-2q}
    \sbra{\Psi_0^{\otimes q}} \Theta_{i,AB}^{T_R} \sket{\Psi_0^{\otimes q}}^\ast 
    \sum_\mu 
    \sbra{\Phi_\mu^{\otimes q}} \Theta_{i,B}^{T_R} \sket{\Phi_\mu^{\otimes q}},
\end{equation}
where both $\varepsilon_{2q}$ and $\varphi_{2q}$ are real.  
The partition function then takes the simple form 
\begin{equation}
\mathcal{Z}_n(\sigma)
= \sum_{\Theta_i\in
\mathrm{Com}(\mathcal C_N^{\otimes 2q})} 
e^{-N_B[\varepsilon_{2q}(\Theta_i) + i\varphi_{2q}(\Theta_i)]} \mathrm{Tr}\left[ \Theta_{0\sigma,A}^{(n)} \Theta_{i,A}^{T_R} \right], 
\end{equation}
where as $N_B\to\infty$ the dominant configurations are completely determined by the bulk energy $\varepsilon_{2q}$, with the overlap on $A$ serving as a diagnostic. 

Up to this point, the derivation is completely general. From this point forward, we specialize to single-rung product input states and measurement basis: $\sket{\Psi_0} = \sket{u_0}^{\otimes N}$, $\sket{\Phi_\mu} = \bigotimes_i \sket{u_m P_{\mu_i}}$. In this case, the bulk energy density simplifies, up to $O(1/N_B)$ corrections, to 
\begin{equation}
    \varepsilon_{2q}(\Theta_i)
    =
    2q\ln 2
    - \ln
    \left| \sbra{u_0^{\otimes q}}
    \Theta_i^{T_R}
    \sket{u_0^{\otimes q}} \right| 
    - \ln \left| 
    \sum_{\zeta=0,x,y,z} \sbra{(u_m P_{\zeta})^{\otimes q}}
    \Theta_i^{T_R}
    \sket{(u_m P_{\zeta})^{\otimes q}} \right| \label{eq:magic_general_q_energy}.
\end{equation}

\subsection{Leading configurations}
\label{subsec:magic_quenched}

Equation~\eqref{eq:magic_log_difference} expresses the SSRE as the
difference of two logarithms. Using the replicated partition function
$\mathcal{Z}_n(\sigma)$ defined in
Eq.~\eqref{eq:magic_unified_replica_partition}, we introduce the
corresponding quenched free energies as
\begin{equation}
    F_\sigma
    :=
    -\left.
    \partial_n \mathcal{Z}_n(\sigma)
    \right|_{n=0},
    \qquad
    \sigma=\pm ,
    \label{eq:magic_quenched_free_energy}
\end{equation}
so that
\begin{equation}
    \overline{R}_M = F_+ - F_-
    \label{eq:magic_free_energy_difference}
\end{equation}
(note that $\mathcal Z_0(\sigma)=1$, so $\partial_n\mathcal Z_n=\partial_n\ln\mathcal Z_n$ at $n=0$).
For positive integer $n$, $\mathcal{Z}_n(\sigma)$ involves
$q=4n+1$ copies of the doubled Hilbert space. Within the diagonal
approximation discussed above, its large-$N_B$ behavior at fixed $q$
is controlled by the commutant configurations that minimize
$\varepsilon_{2q}(\Theta)$. We assume that these leading
configurations can first be identified at fixed integer $q$ and then
continued to the replica limit $n\to0$, or equivalently $q\to1$.
The remaining problem is therefore to determine the minimum bulk
energy for general integer $q$.

For later convenience, we package the dependence on a one-qubit
boundary unitary $u$ into its Pauli--Choi probabilities
\begin{equation}
    p_\zeta(u)
    :=
    \frac{1}{4}
    \left|\text{Tr}(P_\zeta^\dagger u)\right|^2,
    \qquad
    \zeta=0,x,y,z ,
    \label{eq:magic_pauli_probability}
\end{equation}
and the corresponding R\'enyi entropy of Pauli coherence
\begin{equation}
    R_{PC,q} (u)
    :=
    \frac{1}{1-q}
    \ln\!\left[
        \sum_{\zeta=0,x,y,z}p_\zeta(u)^q
    \right],
    \label{eq:magic_pauli_renyi}
\end{equation}
which in the limit $q\to 1$ gives the relative entropy of Pauli coherence, 
\begin{equation}
    R_{PC}(u) := -\sum_{\zeta=0,x,y,z} p_\zeta(u) \ln p_\zeta(u). 
    \label{eq:magic_pauli_vN}
\end{equation}
Appendix~\ref{appendix:magic_general_q_bound} shows that, for every integer
$q\geq2$,
\begin{equation}
    \min_{\Theta_i}
   \varepsilon_{2q}(\Theta_i)
    =
    (q-1)
    \min\left\{
        R_{PC,q} (u_0) + R_{PC,q} (u_m),\,2\ln2
    \right\}.
    \label{eq:magic_general_q_diagonal_max}
\end{equation}
The first value is attained by the random-Pauli configuration $\Omega_{2q}$ and the second by every element of $\mathcal O_{2q}$; both have $\varphi_{2q}=0$.

This result fixes the minimum bulk energy, but not necessarily the
full set of configurations that attain it. Additional commutant
configurations may therefore become degenerate with the two families
above. We check this possibility independently at $q=5$ using the
exhaustive enumeration described in
Appendix~\ref{appendix:k10_enumeration}. For each sampled pair of boundary
unitaries $(u_0,u_m)$, the optimization over the commutant labels is exhaustive.
Within the sampled parameter set, additional degeneracies occur only at the crossing of the two branches and at Clifford points (where $u_0$ and $u_m$ are both Clifford gates), which we discuss in Appendix~\ref{appendix:magic_clifford_point}.

The first branch of the minimum in Eq.~\eqref{eq:magic_general_q_diagonal_max} is attained by the ``random-Pauli'' configuration\footnote{
We suppress the
rung index and use the same symbols $\Omega$ and $\Theta$ for the
corresponding single-rung factors of the global commutant
configurations.}, 
\begin{equation}
    \Omega_{2q}
    := \frac{1}{2}  \tau_{LR}^{\otimes q} \sum_{P\in\mathcal P_1} P^{\otimes 2q}.
    \label{eq:magic_Omega_general}
\end{equation}
Here $\tau_{LR}$ swaps the left and right Hilbert spaces of a single doubled replica, $\tau_{LR}\ket{a}_L\ket{b}_R =\ket{b}_L\ket{a}_R$. After the right partial transpose,
\begin{equation}
    \Omega_{2q}^{T_R}
    =
    2^{q-1}
    \sum_{P\in\mathcal P_1}
    \left(\sket{P}\sbra{P}\right)^{\otimes q}, 
    \label{eq:magic_Omega_choi}
\end{equation}
which (up to normalization) is the $q$th moment of the random Pauli ensemble  $\mathcal{E}_{RP} = \{ (1/4, \sket{P}):\ P\in\mathcal{P}_{1}\}$. 
Noting that 
\begin{equation}
    \sbra{u^{\otimes q}} \Omega_{2q}^{T_R} \sket{u^{\otimes q}}
    = 2^{q-1} \sum_{P\in \mathcal{P}_1} \left| \sbraket{P}{u} \right|^{2q}
    = 2^{q-1} \sum_{\zeta=0,x,y,z} p_\zeta(u)^q
    = e^{(q-1)[\ln2 - R_{PC,q}(u)]}, 
\end{equation}
a direct calculation of the energy [Eq.~\eqref{eq:magic_general_q_energy}] yields
\begin{align}
    \varepsilon_{2q}(\Omega_{2q})
    & = (q-1)[R_{PC,q}(u_0) + R_{PC,q}(u_m)],  \label{eq:magic_Omega_free_energy}
\end{align}
which saturates the first branch of the minimum in Eq.~\eqref{eq:magic_general_q_diagonal_max} as claimed. 
Furthermore, direct calculation of the overlaps between $\Omega_{2q}$ and the two probe configurations $\Theta_{0\sigma}^{(n)}$ shows that the overlaps are independent of $\sigma = \pm $, and thus $\mathcal{Z}_n(+) = \mathcal{Z}_n(-)$. This gives $\overline{R}_M = \partial_n[\mathcal{Z}_n(-)-\mathcal{Z}_n(+)]_{n=0} = 0$, confirming the absence of magic.

The second branch of the minimum in Eq.~\eqref{eq:magic_general_q_diagonal_max} is
attained by the permutation configurations 
\begin{equation}
    \mathcal O_{2q}
    :=
    \left\{
        \hat{\pi}_{L}\otimes \hat{\pi}_{R}^{-1}
        :
        \pi\in S_q
    \right\},
    \label{eq:magic_O_general}
\end{equation}
where $\hat\pi_{L}$ and $\hat\pi_{R}$ are replica permutation operators acting on the $q$ left and right replicas, respectively, according to permutation $\pi \in S_q$. 
A partial transpose on the right replicas\footnote{
Note that permutation operators are real orthogonal, so $\hat{\pi}^T = \hat{\pi}^{-1}$.} 
maps these configurations to $\hat \pi_{L}\otimes\hat \pi_{R}$, i.e., permutations acting identically on the $q$ left and $q$ right replicas.
Pairing up each left replica with its corresponding right replica, $\hat \pi_{L}\otimes\hat \pi_{R}$ acts simply as the permutation $\pi$ on $q$ {\it pairs of replicas}; 
summing over $\pi\in S_q$ yields, up to normalization, the $q$th moment operator of a Haar-random pure state on the doubled Hilbert space. Thus, with the subsystem-$A$ legs left open, this branch gives the Haar projected ensemble in the replica limit.
For any configuration in $\mathcal{O}_{2q}$, the energy is independent of the boundary unitaries: this follows simply by noting that
\begin{equation}
    \sbra{u^{\otimes q}} \hat{\pi}_L\otimes \hat{\pi}_R \sket{u^{\otimes q}}
    = \sbraket{u^{\otimes q}}{\hat\pi u^{\otimes q} \hat{\pi}^{-1}}
    = \sbraket{u^{\otimes q}}{u^{\otimes q}} = 1
\end{equation}
for any unitary $u$ and permutation $\pi\in S_q$, which plugged into Eq.~\eqref{eq:magic_general_q_energy} gives
\begin{equation}
\varepsilon_{2q}(\Theta_i) = (q-1)2\ln 2\quad \forall \ \Theta_i\in\mathcal{O}_{2q}.
\label{eq:magic_O_free_energy_density}
\end{equation}
Since these configurations reproduce the Haar moment operator on subsystem $A$, one obtains
\begin{equation}
    F_+ - F_- = \overline{R}_{M,\mathrm{Haar}} .
    \label{eq:magic_O_Haar_magic}
\end{equation}

The transition between the two phases, in the limit $N_B\to\infty$ with $N_A$ fixed, is determined by the competition between their energies,  Eqs.~\eqref{eq:magic_Omega_free_energy} and \eqref{eq:magic_O_free_energy_density}. At replica number $q$, these cross when $R_{PC,q}(u_0) + R_{PC,q} (u_m) = 2\ln2$, which in the replica limit $q\to 1$ yields a threshold in terms of the relative entropy of Pauli-coherence:
\begin{equation}
R_{PC}(u_0) + R_{PC} (u_m) = 2\ln2
\label{eq:magic_quenched_transition}
\end{equation}
The average magic of PE states jumps at the transition, giving
\begin{equation}
    \overline{R}_M
    =
    \begin{cases}
        0,
        &
        R_{PC}(u_0)+R_{PC}(u_m)<2\ln2,
        \\[2mm]
        \overline{R}_{M,\mathrm{Haar}},
        &
        R_{PC}(u_0)+R_{PC}(u_m)>2\ln2 .
    \end{cases}
    \label{eq:magic_quenched_result}
\end{equation}
This result holds away from Clifford points, see Appendix~\ref{appendix:magic_clifford_point}.


Concentration of $R_M(\mathcal{E}_U)$ around its average $\overline{R}_M$ follows from the general argument of Sec.~\ref{subsec:mapping}. In particular, in the zero-magic phase we have concentration in probability at $R_M(\mathcal{E}_U) = 0$, 
whereas in the Haar phase we have concentration at the level of the density $R_M(\mathcal{E}_U)/R_{M,\max}$ for $1\ll N_A\ll N_B$.
At fixed $N_A$ in the Haar phase one would need to show that the variance of $R_M(\mathcal{E}_U)$ vanishes as $N_B\to\infty$. The bound of Appendix~\ref{appendix:magic_general_q_bound} extends to the relevant replicated quantity, but one must additionally exclude leading configurations beyond our two
families, by examining the equality conditions of each inequality in the proof. We leave this to future work.

\subsection{Criticality} 

Unlike the case of coherence, Sec.~\ref{subsec:coherence_critical}, the increased complexity of the Clifford commutant algebras prevents us from taking the replica limit without restricting to the leading configurations identified above. Therefore, to verify our predictions and investigate the nature of the criticality more quantitatively, we make use of numerics.

We take the measurement basis $\{\sket{u_m P_\mu}:\ \mu = 0,x,y,z\}$ with 
\begin{equation}
    u_m = S \propto \frac{\mathbb{I}-iZ}{\sqrt 2},
\end{equation}
the phase gate, which has Pauli distribution and Pauli coherence
\begin{equation}
    p_\zeta(u_m)
    =
    \left(
        \frac12,0,0,\frac12
    \right),
    \qquad
    R_{PC}(u_m)=\ln2.
    \label{eq:magic_S_probability}
\end{equation}
The transition condition in
Eq.~\eqref{eq:magic_quenched_transition} therefore reduces to $R_{PC}(u_0)=\ln2$.
We parametrize the input unitary as
\begin{equation}
    u_0(\alpha)
    =
    \exp\!\left[
        -\frac{i\alpha}{2}\frac{X+Y+Z}{\sqrt{3}}
    \right].
    \label{eq:magic_u0_parameterization}
\end{equation}
Its Pauli distribution is
\begin{equation}
    p_\zeta(u_0)
    =
    \left(
        c,\frac{1-c}{3},
        \frac{1-c}{3},
        \frac{1-c}{3}
    \right),
    \qquad
    c=\cos^2\frac{\alpha}{2}.
    \label{eq:magic_symmetric_probability}
\end{equation}
The threshold condition, Eq.~\eqref{eq:magic_quenched_transition}, then becomes
\begin{equation}
    -c\ln c
    -(1-c)\ln\frac{1-c}{3}
    =
    \ln2,
    \label{eq:magic_alpha_transition}
\end{equation}
which gives critical rotation angle $\alpha_c\simeq0.90024$.

\begin{figure}
    \centering
    \includegraphics[width=1.0\linewidth]{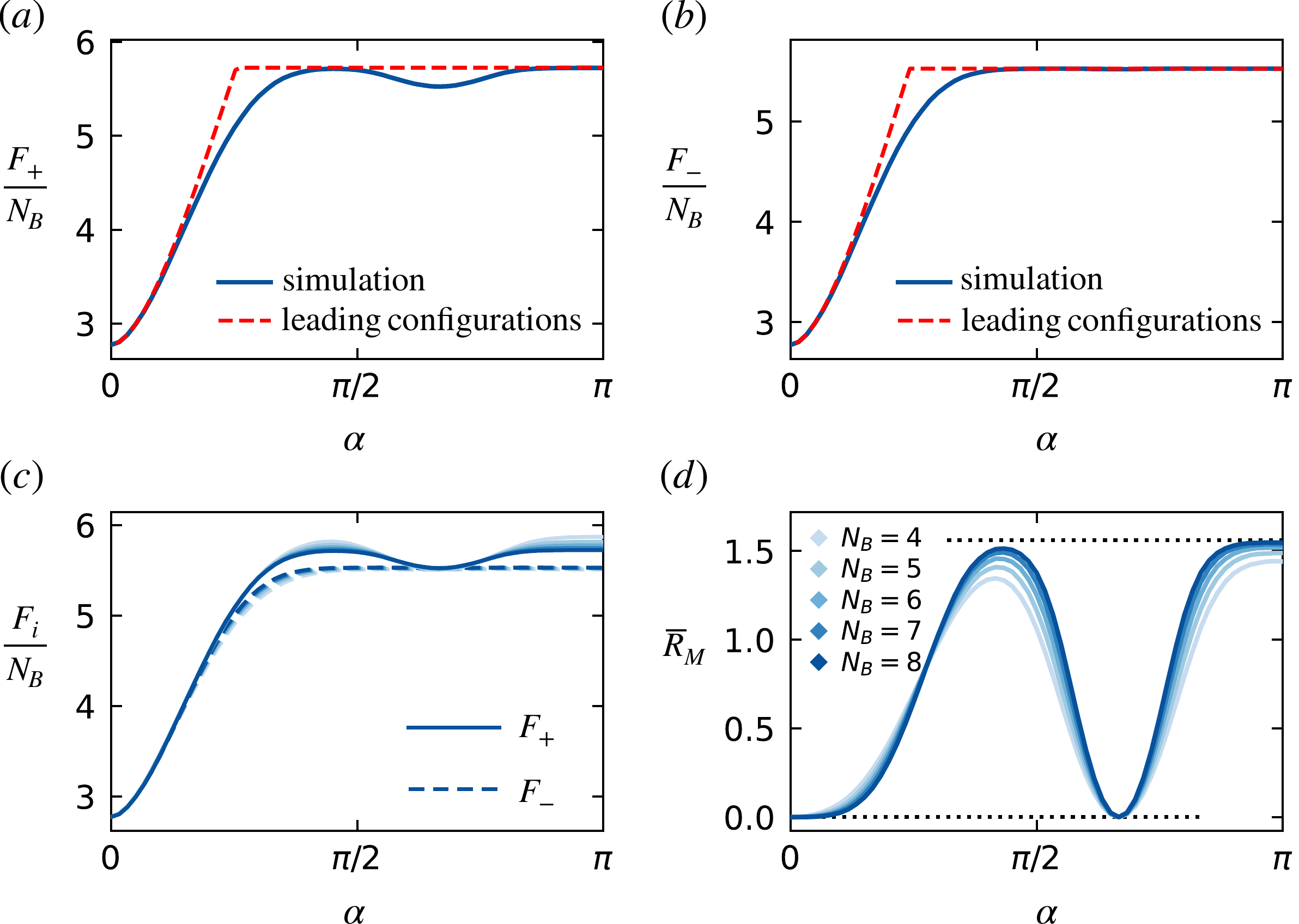}
    \caption{
    Quenched free-energy diagnostics of the magic transition at fixed
    $N_A=2$, $u_m=S$, and $u_0(\alpha) = \exp(-i \frac{\alpha}{2}\frac{X+Y+Z}{\sqrt 3})$. 
    (a,b) Quenched free-energy densities $F_+/N_B$ and $F_-/N_B$ as functions of the rotation angle $\alpha$. The solid curves show results of direct numerical simulation for $N_B=8$. The dashed curves show the contributions from the predicted leading configurations (random Pauli and Haar) at large $N_B$, including $O(1/N_B)$ corrections evaluated at $N_B = 8$.
    (c) Finite-size dependence of $F_\sigma/N_B$ for $N_B=4,\ldots,8$; darker shades denote larger $N_B$.
    (d) Average magic $\overline R_M=F_+-F_-$ for $N_B=4,\ldots,8$. 
    The crossover between zero magic and the Haar-random value
    $\overline R_{M,\mathrm{Haar}}$ sharpens with increasing $N_B$, indicating a transition at $\alpha_c\simeq 0.90$. A finite-size scaling collapse (reported in Ref.~\cite{feng2026resource}, not shown here) yields $\nu\approx 2.3$, close to the predicted $\nu = 2$. 
    The low-magic region around the Clifford point $\alpha=2\pi/3$ narrows with increasing $N_B$, consistent with an isolated magic-free point in the Haar phase as $N_B\to\infty$. 
    }
    \label{fig:magic_quench}
\end{figure}

The numerical results in Fig.~\ref{fig:magic_quench} are consistent with this prediction. Along the $u_0(\alpha)$ family, the crossover in the average PE magic sharpens with increasing $N_B$ around $\alpha_c$. Above the transition, the PE approaches the Haar value, except near the Clifford point $\alpha=2\pi/3$, where the magic vanishes exactly. At this point, the average of PE over Clifford gates reduces to an ensemble of random stabilizer states, as shown in Appendix~\ref{appendix:magic_clifford_point}. The low-magic region around this point shrinks as $N_B$ increases, consistent with an isolated Clifford point in the thermodynamic limit.

The finite-size broadening of the transition, characterized by scaling exponent $\nu \simeq 2.3$ (consistent with $\nu = 2$), can be understood similarly to the case of coherence, Sec.~\ref{subsec:coherence_critical}. 
For the uniformly tilted product boundary, $\sket{u_0}^{\otimes N}$, a Pauli string $\boldsymbol{\zeta}=(\zeta_1,\ldots,\zeta_{N})$ appears with the product probability $P(\boldsymbol{\zeta}) = \prod_{j=1}^{N} p_{\zeta_j}$. If $n_\zeta$ denotes the number of occurrences of the local Pauli label $\zeta$, then $P(\boldsymbol{\zeta}) = p_0^{n_0} p_x^{n_x} p_y^{n_y} p_z^{n_z}$. The typical composition is $n_\zeta\simeq Np_\zeta$, and so the typical probability is $\prod_\zeta p_\zeta^{Np_\zeta} = e^{-NR_{PC}(u_0)}$, which reproduces the Pauli coherence criterion for the transition. 
At finite $N$, however, the occupations $n_\zeta$ fluctuate by $O(\sqrt{N})$ under the product distribution. As a result, the logarithm of the Pauli-string probability fluctuates by the same order,
\begin{equation}
    \delta \ln P(\boldsymbol{\zeta})
    =
    O(\sqrt{N_B}).
\end{equation}
On the other hand, shifting the control parameter by $\delta\alpha$
away from the transition changes the extensive competition between the
two phases by $O(N_B\delta\alpha)$. Equating the two scales gives
\begin{equation}
    N_B\delta\alpha
    \sim
    \sqrt{N_B},
    \qquad
    \delta\alpha\sim N_B^{-1/2},
\end{equation}
corresponding to $\nu=2$. 
This argument parallels the PoP-fluctuation mechanism of Sec.~\ref{subsec:coherence_critical}; however, unlike that case, the increased complexity of the commutant algebra prevents us from carrying out the replica limit, so that the argument remains heuristic at this stage. A more rigorous derivation remains a goal for future work. 

As a nontrivial test of our picture for the criticality, we consider a mixed-basis construction \cite{liu_coherence_2026,feng2026resource}, in which a tunable fraction of the rungs carries maximal resource while the others are free. In this case the Pauli composition is fixed rather than sampled from a product distribution, so the $O(\sqrt{N_B})$ composition fluctuations are absent. The transition is then controlled directly by the extensive competition between the two configurations, giving the usual
\begin{equation}
    \delta\alpha\sim N_B^{-1},
    \qquad
    \nu=1.
\end{equation}
We support this by studying the average SSRE of the PE with
\begin{equation}
    \sket{\Psi_0}
    =
    \sket{u_0}^{\otimes \kappa N}
    \sket{\mathbb I}^{\otimes(N-\kappa N)},
    \qquad
    u_0
    =
    \frac{\mathbb I+iX+iY}{\sqrt3}. \label{eq:magic_mixed_basis}
\end{equation}
Note that $\kappa N$ is an integer, which limits our resolution on $\kappa$ to steps of size $1/N$. The subsystem $B$ is still measured with $u_m=S$. Numerical results for $N=6$--$12$ are shown in Fig.~\ref{fig:magic_mixed}. We calculate the critical point and exponent with standard methods, described in Appendix~\ref{app:scalingcollapse}. 
Our fit gives $\kappa_c=0.60(1)$ and $\nu\simeq0.8(1)$, reasonably close to the expected values $\kappa_c=\log(2)/\log(3)\approx 0.63$ and $\nu=1$ (the quoted uncertainties only reflect the fit and do not account for finite-size drift beyond the accessible sizes).

This distinct critical behavior supports our heuristic picture for the finite-size broadening of the transition, controlled again by the width of the PoP (probability-of-probabilities)---except in this case, the probabilities are over Pauli strings rather than over bitstrings. It also illustrates that $\nu = 2$ is not an inevitable consequence of Born-rule randomness: in both models, all possible measurement outcomes share the same Pauli coherence, so the only mechanism determining the crossover scale is the width of the PoP. With a perfectly peaked PoP, as in the case of Eq.~\eqref{eq:magic_mixed_basis}, the ``clean'' criticality ($\nu = 1$) can still emerge. 

\begin{figure}
    \centering
    \includegraphics[width=1.0\linewidth]{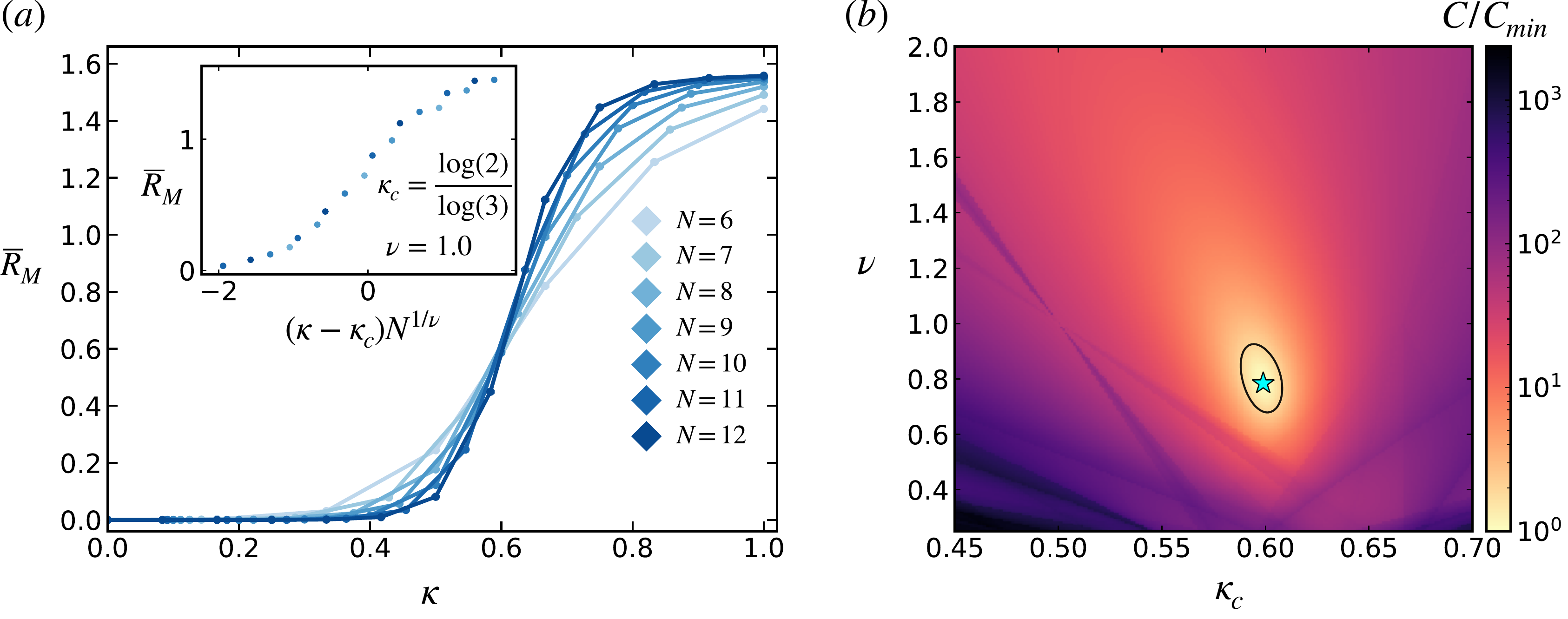}
    \caption{Finite-size simulations of magic in the mixed-basis model. (a) Averaged magic $\overline{R}_M$ versus $\kappa$ for $N=6,\ldots,12$ with $N_A=2$; darker blue indicates larger $N$. The error bars are smaller than the size of markers. The inset shows the collapse for $N=8,\ldots,12$, using the theoretical parameters $\kappa_c=\log(2)/\log(3)$ and $\nu= 1$. (b) Normalized collapse cost $C/C_{\min}$ in the $(\kappa_c,\nu)$ plane. The star marks the optimum, and the black contour indicates $C/C_{\min}=2$.}
    \label{fig:magic_mixed}
\end{figure}


\section{Imaginarity \label{sec:imag}}

Finally, we turn to the QRT of imaginarity. The previous two sections identified a deep thermalization transition in the QRTs of coherence and magic, underpinned by resource localization.
Not all quantum resources, however, exhibit this localizability behavior; as reviewed in Sec.~\ref{subsec:background}, 
our previous work~\cite{feng2026resource} showed that resource localizability falls into two qualitatively distinct classes, threshold-localizable (TL) and smoothly-localizable (SL). For TL resources, such as coherence and magic, continuously tuning the global resource density across a finite threshold induces a sharp transition in the resource content of the projected ensemble. For SL resources, by contrast, the  resource content varies continuously with the injected resource, and no sharp transition occurs. A representative example of SL behavior is imaginarity. In this section, we apply the same statistical-mechanics framework to this QRT, and provide a complementary microscopic explanation for the absence of a sharp resource-localizability transition.

Imaginarity quantifies the degree to which a quantum state exhibits complex amplitudes~\cite{hickey2018quantifying,wu_imaginarityPRL_2021}. In this QRT, resource-free states are real in a fixed basis (up to a global phase). A generic resourceful state $\ket{\psi}$ can be decomposed into real and imaginary components as $\ket{\psi} = a_R \ket{\psi_R} + i a_I \ket{\psi_I}$, where $a_R$ and $a_I$ are real coefficients, and $\ket{\psi_R}$ and $\ket{\psi_I}$ are real states. 
(There is a gauge freedom associated to the overall phase, which can be fixed by demanding $\braket{\psi_R}{\psi_I} = 0$ and $|a_I|\leq |a_R|$~\cite{wu2021resource}.)
From this perspective, imaginarity can be viewed as coherence between two sectors of Hilbert space corresponding to the real and imaginary components. 
In this section, we quantify the amount of imaginarity by relative entropy~\cite{xue2021quantification}
\begin{equation}
R_\mathcal{I}(\rho) = S\left(\Re \rho \right)-S(\rho).
    \label{eq:relative-entropy-imaginarity}
\end{equation}
where $S$ is the von Neumann entropy and $\Re \rho = (\rho+\rho^T)/2$ denotes the real part of $\rho$, which is also a state.

For a pure state $\rho=\ket{\psi}\!\bra{\psi}$, the second term in
Eq.~\eqref{eq:relative-entropy-imaginarity} vanishes. Moreover,
$\Re(\rho)$ has rank at most two, with nonzero
eigenvalues
\begin{equation}
    \pi_{\pm}(\psi)=
    \frac{1\pm|\braket{\psi}{\psi^*}|}{2}. 
\end{equation}
Consequently,
\begin{equation}
    R_\mathcal{I}(\ket{\psi})
    =h_2\left(\frac{1+|\braket{\psi}{\psi^*}|}{2}\right),
\end{equation}
where $h_2(x)=-x\ln x-(1-x)\ln(1-x)$
is the binary entropy. 

\subsection{Commutant algebra of the orthogonal group}
\label{sec:orthogonal_commutant}

A real orthogonal matrix maps every real quantum state to another real state and therefore cannot generate imaginarity. Conversely, up to a global phase, any unitary transformation that preserves the set of real states can be represented by a real orthogonal matrix. The group of imaginarity-free unitaries is therefore the orthogonal group $\mathrm{O}(d)$.

We now introduce the commutant algebra associated with the replicated action of the orthogonal group~\cite{collins2006integration, collins2009some}. Since an orthogonal matrix is real, $O^*=O$, the ket and bra replicas transform according to the same representation ($O\otimes O^* = O^{\otimes 2}$). Consequently, the invariant operators of the $n$-th commutant are labeled by pair partitions of the replica set $ \mathcal{R}_n
:= \{1,\ldots,n,1',\ldots,n'\},$
where $1,\ldots,n$ label the ket replicas and
$1',\ldots,n'$ label the bra replicas.

We denote by $\mathcal{M}_{2n}\subset\mathscr{P}_{2n}$ the set of pair
partitions of $\mathcal{R}_n$. An element $\pi=\{\pi_j\}_{j=1}^{n}\in\mathcal{M}_{2n}$
divides the $2n$ replica labels into $n$ disjoint unordered pairs. Thus,
every $\pi\in\mathcal{M}_{2n}$ has
\begin{equation}
    \#\pi=n,
    \qquad
    |\pi_j|=2
\end{equation}
for every block $\pi_j$. As in Sec.~\ref{sec:perm_commutant}, we also introduce the function $j_\pi:\mathcal{R}_n\longrightarrow\{1,\ldots,n\}$ that associates each replica index to the pair containing it.

The $n$-th commutant algebra of the orthogonal group is spanned by the operators
\begin{equation}
    \Theta_\pi
    =
    d^{-n/2}
    \sum_{a_1=1}^{d}\cdots
    \sum_{a_{n}=1}^{d}
    \ket{
        a_{j_\pi(1)}\cdots a_{j_\pi(n)}
    }
    \bra{
        a_{j_\pi(1')}\cdots a_{j_\pi(n')}
    },
    \qquad
    \pi\in\mathcal{M}_{2n}.
    \label{eq:orthogonal_pairing_operator}
\end{equation}
Note the normalization factor in
Eq.~\eqref{eq:orthogonal_pairing_operator} is $d^{-\#\pi/2} = d^{-n/2}$ because all pair partitions have $\#\pi = n$.
Accordingly,
\begin{equation}
    \operatorname{Com}\!\left(\mathrm{O}(d)^{\otimes n}\right)
    =
    \operatorname{span}
    \left\{
        \Theta_\pi:
        \pi\in\mathcal{M}_{2n}
    \right\}.
    \label{eq:orthogonal_commutant_pairings}
\end{equation}
For $d\geq n$, these operators are linearly independent and form a basis of the commutant.

The Gram matrix of the pair-partition basis is simply the restriction of the Gram matrix of general partitions, Sec.~\ref{sec:perm_commutant}: 
\begin{equation}
    G_{\pi\sigma}
    :=
    \sbraket{\Theta_\pi}{\Theta_\sigma}
    =
    \operatorname{Tr}\!\left(
        \Theta_\pi^\dagger\Theta_\sigma
    \right)
    =
    d^{\#(\pi\vee\sigma) - \#\pi/2 -\#\sigma/2}
    = 
    d^{\ell(\pi,\sigma)-n}
    \label{eq:orthogonal_gram}
\end{equation}
where $\ell(\pi,\sigma) = \#(\pi\vee\sigma)$ is the number of cycles obtained by overlaying pair partitions $\pi$ and $\sigma$. 
For $\pi=\sigma$, one has $\ell(\pi,\pi)=n$ and hence $ G_{\pi\pi}=1.$
For two distinct pairings, $\ell(\pi,\sigma)\leq n-1$, so that $ \left|G_{\pi\sigma}\right|\leq1/d,$ if $\pi\neq\sigma.$ The Weingarten matrix, defined as the inverse of the Gram matrix,
becomes diagonal in the
large-$d$ limit at constant $n$:
\begin{equation}
    \operatorname{Wg}_d
    \left(\Theta_\pi,\Theta_\sigma\right)
    =
    \delta_{\pi,\sigma}
    +O\!\left(1/d\right).
    \label{eq:orthogonal_weingarten_diagonal}
\end{equation}

\subsection{Replica partition functions} 

As in Sec.~\ref{sec:setup}, we consider the projected ensemble generated by random free dynamics. For imaginarity, the group of free dynamics is the orthogonal group, so we set $G_\text{free} = \mathrm{O}(d)$ and draw $U$ from the Haar measure on $G$. For each measurement outcome $\mu$, we adopt the notation introduced in Sec.~\ref{sec:setup} for the probability $p_U(\mu)$, the
normalized projected state $\ket{\psi_U(\mu)}$, and its unnormalized density operator $\widetilde{\rho}_U(\mu)$.

We aim to characterize the average imaginarity of the projected ensemble,
\begin{align}
    \overline{R}_\mathcal{I} 
    = \ev{U\in G_\text{free}} \ev{\ket{\psi} \sim\mathcal{E}_U} R_\mathcal{I}(\ket{\psi})
    = \ev{U\in G_\text{free}} \left[ \sum_{\mu=1}^{d_B} p_{U}(\mu)
    R_\mathcal{I}
    \!\left(\ket{\psi_{U}(\mu)}\right)\right].
\end{align}
We next introduce the the unnormalized real-projected state
\begin{equation}
    \widetilde{\tau}_{U}(\mu)=
    \Re
    \!\left(\widetilde{\rho}_{U}(\mu)\right)
    =\frac{
        \widetilde{\rho}_{U}(\mu)+\widetilde{\rho}_{U}(\mu)^T}{2}
\end{equation}
and rewrite the average relative entropy of imaginarity of the PE as
\begin{align}
    \overline{R}_\mathcal{I} =\ev{U\in G_\text{free}}\sum_{\mu=1}^{d_B} \left[
    p_{U}(\mu)\log p_{U}(\mu)
    -
    \operatorname{Tr}
    \left(
        \widetilde{\tau}_{U}(\mu)
        \log\widetilde{\tau}_{U}(\mu)
    \right)\right].
\end{align}

Using the replica trick $x\log x=\partial_n x^n|_{n=1}$, we obtain
\begin{equation}
    \overline{R}_\mathcal{I}
    =
    \left.
    \partial_n
    \sum_{\mu=1}^{d_B}
    \left[
        \mathcal{Z}_n(+, \mu) -\mathcal{Z}_n(-, \mu) 
    \right]
    \right|_{n=1},
    \label{eq:relative-imaginarity-replica-limit}
\end{equation}
where
\begin{align}
    \mathcal{Z}_n(+, \mu) 
    =\ev{U\in G}
    \left[p_{U}(\mu)^n\right],\qquad
    \mathcal{Z}_n(-, \mu) 
    =
    \ev{U\in G}
    \operatorname{Tr}
    \left[
        \widetilde{\tau}_{U}(\mu)^n
    \right].
\end{align}
For positive integer $n$, expanding
$\widetilde{\tau}^n$ gives
\begin{equation}
    \operatorname{Tr}\widetilde{\tau}_U^n(\mu)
    =
    2^{-n}
    \sum_{\boldsymbol{s}\in\{0,1\}^n}
    \operatorname{Tr}
    \left[
        \prod_{a=1}^{n}
        \widetilde{\rho}_U(\mu)^{\,T^{s_a}}
    \right].
    \label{eq:transpose-string-expansion}
\end{equation}
Here we use the notation $\widetilde{\rho}^{T^0} = \widetilde{\rho}$, and $\widetilde{\rho}^{T^1} = \widetilde{\rho}^T$, so each bit of $\mathbf s$ denotes presence or absence of a transposition on the given replica. 
For a cyclic binary string $\boldsymbol{s}$, let
\begin{equation}
    w(\boldsymbol{s})
    =
    \sum_{a=1}^{n}
    |s_a-s_{a+1}|,
    \qquad s_{n+1}:= s_1,
\end{equation}
denote its number of domain walls. This number is necessarily even.
Since $\widetilde{\rho}_U(\mu) = \ketbra{\psi_U(\mu)}$ is pure, we have
\begin{equation}
    \operatorname{Tr}
    \left[
        \prod_{a=1}^{n}
        \widetilde{\rho}_U(\mu)^{\,T^{s_a}}
    \right]
    =
    p_U(\mu)^{\,n-w(\boldsymbol{s})}
    \chi(\tilde\psi_U(\mu))^{\,w(\boldsymbol{s})},
\end{equation}
where $\chi(\psi) := | \braket{\psi}{\psi^*} |$. 
There are $2\binom{n}{2t}$ cyclic binary strings with $2t$ domain walls. Therefore,
\begin{equation}
    \mathcal{Z}_n(-, \mu) 
    =
    2^{1-n}
    \sum_{t=0}^{\lfloor n/2\rfloor}
    \binom{n}{2t}
    M_{n,t}(\mu),
\end{equation}
where
\begin{equation}
    M_{n,t}(\mu)=\ev{U\in G}
    \left[
        p_{U}(\mu)^{\,n-2t}
        \chi(\tilde\psi_U(\mu))^{2t}
    \right].
\end{equation}
We also have 
\begin{equation}
   \mathcal{Z}_n(+, \mu) =M_{n,0}(\mu).
\end{equation}

We next average over $U\in G_\text{free} = O(d)$. Each $M_{n,t}$ is a polynomial moment of total degree $2n$ in the matrix elements of $U$, and therefore all terms are governed by the same $2n$-fold orthogonal twirl.  As introduced in Sec.~\ref{sec:orthogonal_commutant}, we label the replica slots by $ \mathcal{R}_n = \{1,\ldots,n,1',\ldots,n'\},$ where the unprimed and primed labels denote the ket and bra replicas, respectively, and
$\mathcal{M}_{2n}$ denotes the set of pair partitions of
$\mathcal{R}_n$. The probe contraction associated with $M_{n,t}$ is specified by a pair
partition $ \alpha_{n,t}\in\mathcal{M}_{2n}$, containing $t$ unprimed--unprimed pairs, $t$ primed--primed pairs, and $n-2t$ unprimed--primed pairs. With this notation,
\begin{align}
M_{n,t}(\mu)
& = d_A^{n/2} \sum_{\pi,\sigma\in\mathcal M_{2n}}
    \operatorname{Wg}_{d}(\Theta_\pi,\Theta_\sigma)
    \mathrm{Tr} (\Theta_{\alpha_{n,t},A}^\dagger \Theta_{\pi,A}) 
    \bra{\Phi_\mu^{\otimes n}} \Theta_{\pi,B} \ket{\Phi_\mu^{\otimes n}} 
    \bra{\Psi_0^{\otimes n}} \Theta_{\sigma,AB} \ket{\Psi_0^{\otimes n}} \nonumber \\
& \simeq d_A^{n/2} \sum_{\pi\in\mathcal M_{2n}}
    \mathrm{Tr} (\Theta_{\alpha_{n,t},A}^\dagger \Theta_{\pi,A}) 
    \bra{\Phi_\mu^{\otimes n}} \Theta_{\pi,B} \ket{\Phi_\mu^{\otimes n}} 
    \bra{\Psi_0^{\otimes n}} \Theta_{\pi,AB} \ket{\Psi_0^{\otimes n}} 
\end{align}
where we took the diagonal Weingarten approximation in the second line. 
Let $\ell(\alpha_{n,t},\pi)$ denote the number of closed loops obtained by
overlaying two pairings. Their contraction on subsystem $A$ is
\begin{equation}
    \sbraket{\Theta_{\alpha_{n,t}}}{\Theta_\pi}_A
    =d_A^{\ell(\alpha_{n,t},\pi)-n}.
\end{equation}
For a pairing $\pi$, let $a(\pi)$ denote the number of unprimed–unprimed (i.e., ket-ket) pairs; this equals the number of primed–primed (i.e., bra-bra) pairs.
The boundary contractions are then
\begin{align}
\bra{\Phi_\mu^{\otimes n}} \Theta_{\pi,B} \ket{\Phi_\mu^{\otimes n}}
    &=
    d_B^{-n/2}\chi(\Phi_\mu)^{2a(\pi)},
    \\
   \bra{\Psi_0^{\otimes n}} \Theta_{\pi,AB} \ket{\Psi_0^{\otimes n}} 
    &=
     d_A^{-n/2}d_B^{-n/2}\chi(\Psi_0)^{2a(\pi)}.
\end{align}
Consequently, for integer $n$, we have
\begin{equation}
    M_{n,t}(\mu)
    =
    \sum_{\pi\in\mathcal M_{2n}}
    d_A^{\ell(\alpha_{n,t},\pi)-n}d_B^{-n}
    \chi(\Phi_\mu)^{2a(\pi)}
     \chi(\Psi_0)^{2a(\pi)}.
\end{equation}
and thus the ensemble-averaged imaginarity
\begin{align}
\overline{R}_\mathcal{I}
    &=
    \partial_n
    \sum_{\mu=1}^{d_B}\sum_{\pi\in\mathcal M_{2n}}\Bigg[
    d_B^{-n}
    \chi(\Psi_0)^{2a(\pi)}
     \chi(\Phi_\mu)^{2a(\pi)}\nonumber\\
     &
     -2^{1-n}
    \sum_{t=0}^{\lfloor n/2\rfloor}
    \binom{n}{2t}
    d_A^{\ell(\alpha_{n,t},\pi)-n}d_B^{-n}
    \chi(\Psi_0)^{2a(\pi)}
     \chi(\Phi_\mu)^{2a(\pi)}\Bigg]_{n=1}.
\end{align}

\subsection{Energy landscape and crossover}

We now use the replica partition functions derived above to characterize the energy landscape associated with imaginarity. The real-projected
partition function $\mathcal{Z}_n(-,\mu)$ can be expressed as a binomially weighted sum of the mixed moments $M_{n,t}(\mu)$. In the large-$d$ limit, the orthogonal Weingarten matrix becomes diagonal, and each mixed moment reduces to a sum of Boltzmann weights over the pair
partitions $\pi\in\mathcal{M}_{2n}$:
\begin{equation}
    M_{n,t}(\mu)
    =
    \sum_{\pi\in\mathcal{M}_{2n}} d_A^{\ell(\alpha_{n,t},\pi)-n} 
    e^{-N_B\varepsilon_n(\pi;\mu)}.
\end{equation}
The corresponding Boltzmann weight is defined by
\begin{align}
    e^{-N_B\varepsilon_n(\pi;\mu)}
    &:=
    d_A^{n/2} \bra{(\Psi_0 \otimes \Phi_\mu)^{\otimes n}} 
    \Theta_{\pi,ABB} \ket{(\Psi_0\otimes \Phi_\mu)^{\otimes n}} 
    \nonumber\\
    & =
    d_B^{-n}
    \chi(\Psi_0)^{2a(\pi)}\chi(\Phi_\mu)^{2a(\pi)}.
    \label{eq:imaginarity-boltzmann-weight}
\end{align}
The corresponding energy density is therefore
\begin{equation}
    \varepsilon_n(\pi;\mu)
    =
    n\ln 2
    -
    a(\pi) \frac{
        \ln\chi(\Psi_0)^2\chi(\Phi_\mu)^2
    }{N_B},
\end{equation}
The coefficient of $a(\pi)$ has a fixed sign, $-\ln[\chi(\Psi_0)^2\chi(\Phi_\mu)^2]\geq 0$: ket-ket pairings are always penalized relative to ket-bra pairings, and no choice of input or measurement state makes two classes of pairings exchange roles. 
This is the reason for the absence of a level crossing, in contrast to coherence and magic, where the injected resource can tilt the landscape in either direction. 
Three regimes are worth distinguishing:
\begin{itemize}
    \item {\it Extensive injection.} For a product state $\ket{\Psi_0}=\ket{\psi_0}^{\otimes N}$ we have $\chi(\Psi_0)=\chi(\psi_0)^N$, and similarly $\chi(\Phi_\mu)=\chi(\phi_0)^{N_B}$ for a product basis (note $\chi(\phi_0)=\chi(\phi_1)$ for any single-qubit orthonormal basis, hence we can drop the measurement outcome $\mu$). The penalty is then extensive,
    \begin{equation}
      \lim_{N_B\to\infty}\varepsilon_n(\pi;\mu)
      = n\ln 2 - a(\pi)\ln[\chi(\psi_0)^2\chi(\phi_0)^2],
    \end{equation}
    and only pairings with $a(\pi)=0$ survive: these are the replica permutations, i.e.
    the complex Haar commutant. The PE is Haar-random and its imaginarity saturates at $\ln 2 - O(1/d_A)$.
    \item{\it Intensive injection.} Since $R_{\mathcal I}\leq\ln 2$, the nontrivial regime is $\chi(\Psi_0\otimes\Phi_\mu)=O(1)$, e.g., when imaginarity is injected only at a finite number of sites. The penalty is then $O(1/N_B)$, all pairings are degenerate in the bulk, and the selection is made by the probe factor $d_A^{\ell(\alpha_{n,t},\pi)-n}$, as we analyze next. 
    \item {\it No injection.} For $\chi=1$, i.e.\ real input state and real measurement basis, the degeneracy is exact and one recovers the real Haar ensemble, i.e., the resource-free ensemble for the QRT of imaginarity. 
\end{itemize}

In all three regimes, the weights are smooth functions of $\chi$ and the number of pairings, $|\mathcal M_{2n}|=(2n-1)!!$, is independent of $N_B$, so no nonanalyticity can arise, in agreement with the classification of imaginarity as smoothly localizable~\cite{feng2026resource}.


\subsection{Leading configurations and replica limit}

Finally, to evaluate the replica limit, we first consider a fixed positive integer $n$. For a given probe pairing $\alpha_{n,t}$, the loop number obeys
\begin{equation}
    \ell(\alpha_{n,t},\pi)\leq n,
\end{equation}
with equality if and only if $\pi=\alpha_{n,t}$. Moreover, by
construction,
\begin{equation}
    a(\alpha_{n,t})=t.
\end{equation}
We then take the subsequent large-$d_A$ limit. Since $\pi=\alpha_{n,t}$ uniquely maximizes the loop number, it provides the leading contribution to $M_{n,t}(\mu)$. Thus, at leading order,
\begin{equation}
    M_{n,t}(\mu)
    =
    d_B^{-n}
    \left[
        \chi(\Psi_0)^{2t}
        \chi(\Phi_\mu)^{2t}
    \right].
    \label{eq:large-dA-M}
\end{equation}
In particular, the probability partition function is
\begin{equation}
    \mathcal{Z}_n(+,\mu)
    =
    M_{n,0}(\mu)
    =
    d_B^{-n}.
\end{equation}

Substituting Eq.~\eqref{eq:large-dA-M} into the real-projected partition function gives
\begin{align}
    \mathcal{Z}_n(-,\mu)
    &=
    2^{1-n}d_B^{-n}
    \sum_{t=0}^{\lfloor n/2\rfloor}
    \binom{n}{2t}
    \left[
        \chi(\Psi_0)\chi(\Phi_\mu)
    \right]^{2t}  \nonumber\\
    &=
    d_B^{-n}
    \left[
        \left(
            \frac{
                1+\chi(\Psi_0)\chi(\Phi_\mu)
            }{2}
        \right)^n
        +
        \left(
            \frac{
                1-\chi(\Psi_0)\chi(\Phi_\mu)
            }{2}
        \right)^n
    \right],
\end{align}
where the second equality follows from the even-binomial identity.

Finally, applying the replica derivative,
\begin{equation}
    \overline{R}_{\mathcal I}
    =
    \left.
    \partial_n
    \sum_{\mu=1}^{d_B}
    \left[
        \mathcal{Z}_n(+,\mu)
        -
        \mathcal{Z}_n(-,\mu)
    \right]
    \right|_{n=1},
\end{equation}
we obtain
\begin{equation}
    \overline{R}_{\mathcal I}
    =
    \frac{1}{d_B}
    \sum_{\mu=1}^{d_B}
    h_2\!\left(
        \frac{
            1+\chi(\Psi_0\otimes \Phi_\mu)
        }{2}
    \right),
\end{equation}
where we used the fact that $\chi(\Psi_0) \chi(\Phi_\mu) = \chi(\Psi_0 \otimes \Phi_\mu)$. 

This result has a remarkably simple interpretation: the relative entropy of imaginarity of PE states is equal to the relative entropy of imaginarity of the combined input-measurement state $\ket{\Psi_0} \otimes \ket{\Phi_\mu}$, averaged uniformly over outcomes $\mu$:
\begin{equation}
    \overline{R}_{\mathcal I}
    =
    \ev{\mu \sim \mathrm{unif}}
    R_{\mathcal{I}} (\ket{\Psi_0} \otimes \ket{\Phi_\mu} ).
\end{equation}
This is not only a smooth dependence, as predicted in Ref.~\cite{feng2026resource}; it is an identity, to leading order in $1/d_A$. The imaginarity injected in the system (jointly by the input and measurement basis states) is recovered in the PE states. This is possible because imaginarity is an intensive resource, so the thermodynamic size mismatch between $A$ and $B$ does not require a saturation (as in the case of extensive resources like coherence and magic). 


\section{Discussion and Conclusion \label{sec:conclusion}}

In this work, we have developed an analytical theory of resource-induced deep thermalization transitions based on replica statistical mechanics. 
Our approach reduced the problem to the statistical mechanics of a single effective spin valued in the $n$-th commutant algebra of the resource-free unitary subgroup, with system size playing the role of inverse temperature, so that the physics in the thermodynamic limit is determined by the ground states of this statistical-mechanical model. 
For the QRTs of coherence and magic, distinct candidate ground states emerge, with a level crossing giving rise to a first-order phase transition; on one side the resulting PE is resource-free, on the other it is Haar-random. The thresholds are controlled by the combined coherence or Pauli coherence of the input state and measurement basis, respectively. 
The same method also shows that the resource of imaginarity instead localizes smoothly, without a threshold. 

In addition to locating the resource threshold, this method also sheds light on the nature of the transition, specifically the finite-size scaling exponent. 
We found that the critical crossover can deviate from the usual first-order behavior of $\nu = 1$ (i.e., crossover width $\sim 1/N$) due to two independent mechanisms. 
One is disorder in the resource content of measurement basis states;
the other, more interestingly, arises from quantum fluctuations {\it within} the input (or measurement) states themselves.
Either mechanism suffices to produce $\nu = 2$ (i.e., crossover width broadened to $\sim 1/\sqrt{N}$) for short-range entangled input and measurement states. 
Additionally, our results show that the exponent $\nu$ can in principle be tuned to any value $\nu \geq 1$ by using suitable long-range correlated states. 
Finally, in addition to explaining the observation of $\nu = 2$ in the magic phase transition~\cite{SierantTurkeshi2026}, these insights allowed us to find a simple model of the magic transition with $\nu = 1$, whose numerical verification (see Fig.~\ref{fig:magic_mixed}) is a nontrivial test of the theory. 

A notable aspect of our theory for the magic transition, in particular, is a comprehensive understanding of the leading configurations in the statistical-mechanics theory. 
Using recent results on the Clifford commutant~\cite{Bittel2026completetheoryof,Bittel2026operational}, we rigorously determined the minimum bulk energy at every integer replica number (App.~\ref{appendix:magic_general_q_bound}). The identification of these configurations was also supported by numerical enumeration at accessible replica numbers (App.~\ref{appendix:k10_enumeration}). Assuming smooth continuation to the replica limit, this shows that the PE is a uniformly random ensemble of vectorized Pauli operators (the ``random Pauli ensemble'') below the Pauli-coherence threshold and a Haar-random ensemble above it, away from exceptional Clifford points. 
The fact that the configuration which competes against the Haar commutant is a {\it random Pauli} configuration (as opposed to, e.g., random Clifford or another magic-free configuration) is the source of two central results:
(i) the threshold is set by Pauli coherence, not by magic; 
(ii) the sub-threshold resource-free ensemble is the random Pauli ensemble (as opposed to more general magic-free ensembles). 
Both results were predicted already in Ref.~\cite{feng2026resource}, but here they follow automatically from the commutant calculation. 
The same statistical-mechanical description also applies to the magic transition in random stabilizer codes under coherent noise, whose encoding and decoding setup maps to our doubled Hilbert space construction with different boundary conditions.
In the language of error correction, the sub-threshold phase being random-Pauli means that the phase is correctable by a logical Pauli, which is a product of local physical Pauli. 

The Pauli-coherent phase is generically Haar-random, but features interesting isolated Clifford points. At these points, additional degenerate configurations give rise to a different PE. 
For the particular Clifford point we studied in App.~\ref{appendix:magic_clifford_point}, we find that the {\it average} PE is made of uniformly distributed stabilizer states; however, individual PEs do not concentrate around this average. 
A full characterization of all possible Clifford points is an interesting direction for future work. 

Another direction for future research concerns local dynamics at finite times. The global random unitaries considered in this work simplify the problem by removing the spacetime structure of the evolution, which gives a single commutant spin. 
This may be thought of as the infinite-time limit of local dynamics. 
A corresponding calculation for local random circuits would give an extended statistical-mechanical model with interacting commutant degrees of freedom in spacetime~\cite{ZhouNahum2019,VasseurPotterYouLudwig2019,JianYouVasseurLudwig2020,BaoChoiAltman2020,LiVasseurFisherLudwig2024}. While this appears intractable, the possibility of intermediate models such as those of Refs.~\cite{ippoliti2022solvable,DeLucaEtAl2025,BulchandaniSondhiChalker2024} (retaining the tractability of random matrix theory while inserting temporal locality in a minimal way) might offer insights on how the asymptotic transition is approached over time. 
A key feature of the results in this work is the symmetric dependence on input and measurement states; it would be interesting to see if this continues to hold with a nontrivial temporal structure. It would also be interesting to see whether a similar analysis can be developed for monitored systems with non-Abelian symmetries such as spin-sharpening transitions~\cite{MajidyEtAl2023,Feng2025chargespin,MaVasseur2026}. 

Finally, all QRTs studied here have the simplifying property that the size of the relevant $n$-th commutant algebra is {\it independent of physical system size} $N$ (at least for large enough $N$). 
This fact guarantees that $N$ appears only as an inverse-temperature parameter, leading to the minimization of an energy functional on a {\it constant-sized} space of states. 
Other physically interesting QRTs do not have this property: for example, fermionic non-Gaussianity and $U(1)$-asymmetry, which Ref.~\cite{feng2026resource} classified alongside imaginarity as smoothly localizable resources. Unlike imaginarity, which is intensive, fermionic non-Gaussianity and $U(1)$-asymmetry are subextensively divergent; both have invariant blocks (whether in state or operator space) whose dimensions depend nontrivially on system size. 
Their commutant algebras thus grow in an unbounded way with physical system size $N$, which considerably complicates the route we pursued in this work. 
$U(1)$-asymmetry was also found to have ``hidden'' threshold behavior when using suitable long-range-correlated input states with carefully tuned resource~\cite{feng2026resource}; a comprehensive statistical-mechanical theory would have to explain this phenomenon as well.

\section*{Author contribution statement}
All authors contributed to conceiving the project and to writing the manuscript. 
MI led the work on coherence (Sec.~\ref{sec:coherence} and Appendix~\ref{app:coherence}), XF on magic (Sec.~\ref{sec:magic} and Appendices~\ref{appendix:magic_general_q_bound}, \ref{appendix:k10_enumeration}, \ref{appendix:magic_clifford_point}), and CL on imaginarity (Sec.~\ref{sec:imag}). Some of the results in the Appendices were obtained with the assistance of large language models (OpenAI GPT-5.1 and later versions); all such results were thoroughly verified by the authors.

\begin{acknowledgments}
We thank Sam Garratt, Michael Gullans, Andreas Ludwig and Tianci Zhou for useful discussions. X.~F.~was supported in part by a TQI Postdoctoral Fellowship from the Texas Quantum Institute at UT Austin.
W.~W.~H.~is supported by the Singapore National Research Foundation (NRF) Fellowship NRF-NRFF15-2023-0008 and through the National Quantum Office, hosted in A*STAR, under its Centre for Quantum Technologies Funding Initiative (S24Q2d0009) and Advanced Quantum Algorithms and Solutions Funding initiative (S25Q9DA001 and S25Q9DA002). 
M.~I.~is supported by the U.S. Department of Energy, Office of Science, Office of Advanced Scientific Computing Research under Award Number DE-SC0025615. R.V. was supported by the Swiss National Science Foundation (grant 10008234) and by the Foundation for the University of Geneva. This research was initiated at the program {\it ``Learning the fine structure of quantum dynamics in programmable quantum matter''} at the Kavli Institute for Theoretical Physics (KITP), supported by grant NSF PHY-2309135. 
\end{acknowledgments}

\appendix

\section{Entropy of the measurement record in the coherence transition \label{app:coherence}}

In this appendix we carry out the replica limit for the Shannon entropy of the classical measurement record for coherence-preserving dynamics, discussed in Sec.~\ref{subsec:coherence_critical}.  

\subsection{Reduction to integer partitions}

We start from Eq.~\eqref{eq:shannon_entropy_meas_record} and write 
\begin{align}
    \overline{S}_\text{cl}
    & = - \sum_{\mu=1}^{d_B} \partial_n \left\{ 
    \sum_{\lambda\in\mathscr{B}_{n,n}} d^{-\#\lambda} d_A^{\#(\lambda_\text{max}\vee\lambda)} \prod_{j=1}^{\#\lambda} e^{(1-\frac12 |\lambda_j|)R_{C,|\lambda_j|/2}}  
    \right\}_{n=1} \label{eq:scl_app_formula}
\end{align}
Now we invoke the limit of large subsystem, $d_A\gg 1$, 
and note that for any fixed set of block sizes $\{|\lambda_j|\}$ (and hence also fixed number of blocks $\#\lambda$), the specific choice of partition $\lambda$ enters only through the size of the join $\#(\lambda_\text{max}\vee\lambda)$ in the exponent of $d_A$. Since we take $d_A$ large, we will retain only the partitions that maximize this join (within each block distribution $\{|\lambda_j|\}$)---any other partitions will give contributions suppressed by powers of $1/d_A\ll 1$.
Since the join obeys $\#(\lambda_\text{max}\vee\lambda) \leq \#\lambda$, the maximal value is attained by partitions such that $\lambda \vee \lambda_\text{max} = \lambda$: these are partitions where, if ket replica $i$ belongs to block $\lambda_j$, then the corresponding bra replica $i'$ also belongs to the same block $\lambda_j$. 
Partitions of this type are fully specified by the ket replicas, and therefore can be associated to an element $\tau\in\mathscr{P}_n$. 
For example, $\lambda = \{\{1,1'\}, \{2,2'\}\} \in \mathscr{B}_{2,2}$ obeys $\lambda_\text{max}\vee\lambda = \lambda$ and is fully specified by $\tau = \{\{1\}, \{2\}\} \in \mathscr{P}_2$. On the contrary, a partition like $\zeta = \{\{1,2'\}, \{2,1'\}\} \in \mathscr{P}_{2,2}$ has $\lambda_\text{max}\vee\zeta = \{\{1,2,1',2'\}\}$, so its contribution to $\overline{S}_\text{cl}$ is suppressed by $1/d_A$ relative to $\lambda$'s contribution. We will drop such subleading partitions from the sum. 

Within this approximation, we have
\begin{align}
    \overline{S}_\text{cl}
    & \simeq - \sum_{\mu=1}^{d_B} \partial_n \left\{ 
    \sum_{\lambda\in\mathscr{P}_{n}} d_B^{-\#\lambda} \prod_{j=1}^{\#\lambda} e^{(1-|\lambda_j|)R_{C,|\lambda_j|}}  
    \right\}_{n=1}
    \label{eq:app_scl_step1}
\end{align}
where $\lambda$ is now a partition in $\mathscr{P}_n$ (representing the $n$ ket replicas only) with the convention explained above. Note that this halves the size $|\lambda_j|$ of each block relative to the prior convention, since we now count only kets rather than kets and bras separately.

At this point, we note that the summand in Eq.~\eqref{eq:app_scl_step1} depends on the set partition $\lambda\in\mathscr{P}_n$ {\it only through the block sizes} $\{|\lambda_j|\}$; it does not depend on the contents of the blocks\footnote{
This would not be true for partitions $\lambda \in \mathscr{B}_{n,n}\setminus\mathscr{P}_n$, due to the factor $d_A^{\#(\lambda_{\rm max}\vee\lambda)}$ in Eq.~\eqref{eq:scl_app_formula}. This is the reason for taking the limit $d_A\gg 1$, which allows us to drop such partitions. 
}. 
The collection of sizes $l:=\{|\lambda_j|\}_{j=1}^{\#\lambda}$ is an {\it integer partition} of $n$, denoted as $l\vdash n$. The mapping from set partitions $\lambda \in \mathscr{P}_n$ to integer partitions $l\vdash n$ is many-to-one; 
specifically, the number of set partitions $\lambda$ with $\{|\lambda_j|\} = l$ is
\begin{equation}
M(l) = \frac{n!}{\prod_{j=1}^{\#l} l_j!} \frac{1}{ \prod_{k=1}^n m_k(l)!},
\qquad 
m_k(l) := |\{j:\ l_j = k\}|.
\end{equation}
The first factor is the multinomial coefficient $\binom{n}{\{l_j\}}$, while the second factor corrects the overcounting of blocks of the same dimension. 

Using this correspondence, we can reduce the summation over $\lambda\in\mathscr{P}_n$ in Eq.~\eqref{eq:app_scl_step1} to a summation over integer partitions $l\vdash n$, with the multiplicity $M(l)$ appropriately included:
\begin{align}
    \overline{S}_\text{cl}
    & \simeq - \sum_{\mu=1}^{d_B} \partial_n \left\{ 
    \sum_{l \, \vdash n} \frac{n!}{\prod_{k=1}^n m_k(l)! } \prod_{j=1}^{\#l} \frac{e^{(1-l_j)R_{C,l_j}(\mu)}}{d_B l_j!}
    \right\}_{n=1} .
\end{align}
We now simplify this sum by introducing a generating function. 
For any analytic function $f:\mathbb{C}\to\mathbb{C}$, let us denote by $[z^n]f(z)$ the coefficient of $z^n$ in the power series expansion of $f$. 
We have the following identity for any sequence $\{a(k)\}_{k\in\mathbb{N}}$:
\begin{align}
\sum_{l\, \vdash n} \frac{1}{\prod_{k=1}^n m_k(l)!} \prod_{j=1}^{\#l} a(l_j) = [u^n] \exp \left(\sum_{k=1}^\infty a(k) u^k \right).
\end{align}
This can be verified by Taylor-expanding the exponential. 
Substituting $a(k) = \frac{1}{d_B k!} e^{(1-k)R_{C,k}}$, we obtain 
\begin{align}
    \overline{S}_\text{cl}
    & \simeq - \sum_{\mu=1}^{d_B} \partial_n \left\{ 
    n![u^n] f(u)
    \right\}_{n=1},
    \qquad
    f(u) = \exp \left( \sum_{k=1}^\infty \frac{e^{(1-k)R_{C,k}} u^k}{d_B k!} \right).
\end{align}

\subsection{Replica limit}

We will now resum the generating function $f(u)$. Recall that $e^{(1-k)R_{C,k}} = \sum_{z=1}^{D} p_z^k$, where $\{p_z\}_{z=1}^{D}$ is the set of bitstring probabilities for the state $\ket{\Psi_0 \otimes \Phi_\mu}$, comprising input and measurement basis, of total dimension $D = d_A d_B^2$. 

Substituting into the definition of $f(u)$ gives 
\begin{equation}
\ln f(u) = \sum_{k=1}^\infty \frac{e^{(1-k)R_{C,k}} u^k}{d_B k!} 
= \sum_{z=1}^{D} \sum_{k=1}^\infty \frac{(p_z u)^k}{d_B k!} = \sum_{z=1}^{D} \frac{e^{p_z u} - 1}{d_B} = -d + \frac{1}{d_B} \sum_{z=1}^{D} e^{p_z u}.
\end{equation}
The coefficient $[u^n] f(u)$ is then obtained as
\begin{align}
[u^n] f(u)    
    & = [u^n] \exp \left( -d + \frac{1}{d_B} \sum_{z=1}^{D} e^{p_z u} \right) \nonumber  \\
    & =  e^{-d} [u^n] \sum_{k=0}^\infty \frac{1}{k!} d_B^{-k} \left( \sum_{z=1}^D e^{p_z u} \right)^k \nonumber  \\
    & = e^{-d} \sum_{k=0}^\infty \frac{1}{k!} d_B^{-k} \sum_{z_1,\dots, z_k=1}^D  [u^n]  e^{(p_{z_1} + \dots + p_{z_k}) u}  \nonumber  \\
    & = e^{-d} \sum_{k=0}^\infty \frac{1}{k!} d_B^{-k} \sum_{z_1,\dots, z_k=1}^D \frac{(p_{z_1} + \dots + p_{z_k})^n}{n!}.
\end{align}

This is now an analytic function of $n$ that can be straightforwardly differentiated and continued to $n = 1$:
\begin{align}
\overline{S}_\text{cl.}
    & = - \sum_{\mu=1}^{d_B} \partial_n \{ n![u^n]f(u)\}_{n=1} \nonumber \\
    & = - \sum_{\mu=1}^{d_B} e^{-d} \sum_{k=1}^\infty \frac{1}{k!} d_B^{-k} \sum_{z_1,\dots, z_k=1}^D (p_{z_1} + \dots + p_{z_k}) \log (p_{z_1} + \dots + p_{z_k}) \nonumber \\
    & = - \sum_{\mu=1}^{d_B}  e^{-d} \sum_{k=1}^\infty \frac{1}{(k-1)!} d_B^{-k} \sum_{z_1,\dots, z_k=1}^D p_{z_1} \log (p_{z_1} + \dots + p_{z_k}),
\end{align}
and lastly, redefining $k \mapsto k+1$, 
\begin{align}
\overline{S}_\text{cl.}
    & = - \frac{1}{d_B} \sum_{\mu=1}^{d_B} \sum_{k=0}^\infty e^{-d} \frac{d^k} {k!}\sum_{z_0=1}^D p_{z_0} D^{-k} \sum_{z_1,\dots, z_k=1}^D \log \left(p_{z_0} + \sum_{j=1}^k p_{z_j} \right).
\end{align}

This formula can be interpreted as follows. 
First, we have a uniform average over measurement outcomes $\mu \in \{1,\dots d_B\}$.
Secondly, we recognize the Poisson distribution $\mathbb{P}_d(k) = e^{-d} \frac{d^k}{k!}$ of parameter $d = 2^N$. In the limit of large $d$, this strongly concentrates in the range $d \pm O(d^{1/2})$. 
We then have an average over bitstring $z_0$ according to the distribution $p_{z_0}$. 
Finally, the multiple summation over bitstrings $z_1,\dots z_k$ accompanied by the normalizing factor $D^{-k}$ is an average over the uniform distribution on $D$ elements, $z_j \sim \mathbb{U}_D$.
We can thus rewrite the whole result as an average, 
\begin{align}
\overline{S}_\text{cl.}
    & = - \ev{\mu \sim \mathbb{U}_{d_B}}  \ev{k\sim \mathbb{P}_d} \ev{\{z_j\} \sim \mathbb{U}_D^k} \sum_{z_0=1}^D p_{z_0} \log \left(p_{z_0} + \sum_{j=1}^k p_{z_j} \right).
    \label{eq:scl_implicit_avg}
\end{align}

The argument of the logarithm contains the probability of a bitstring $z_0$ drawn according to the distribution $p_{z_0}$, and the total probability of $k\approx d$ bitstrings $\{z_j\}$ drawn uniformly at random. 
If the distribution $p_z$ is sufficiently strongly peaked, then $p_{z_0}$ is likely to be large, while the $\{p_{z_j}\}$ are likely to be small; in this case, approximating the argument of the logarithm by just $p_{z_0}$, one schematically finds $\overline{S}_\text{cl.} \approx -\sum_{z_0} p_{z_0} \log p_{z_0} = R_C(\Psi_0 \otimes \Phi_\mu)$.
Otherwise, if the distribution is sufficiently broad, the argument of the logarithm is dominated by $\sum_j p_{z_j} \approx d/D = 1/d_B$ (recall $k\approx d$ and the average value of $p_z$ is $1/D$), giving $\overline{S}_\text{cl.} \approx -\sum_{z_0} p_{z_0} \log (1/d_B) = N_B \log 2$ (the maximum possible value, since $\overline{S}_\text{cl.}$ is the entropy of a distribution over $2^{N_B}$ measurement outcomes). 
This recovers the expected transition at $R_C(\Psi_0) + R_C(\Phi_\mu) = N_B \log 2$. 
In the following we make this argument more precise.

\subsection{Simplification based on bitstring equivalence classes}

To make analytical progress, we assume the probabilities 
$\{ p_z\}_{z=1}^D$ take on a small number (compared to $D$) of distinct values. 
We introduce an equivalence relation among bitstrings such that $z_1\sim z_2 \iff  p_{z_1} = p_{z_2}$. Let the equivalence classes induced by this relation be $C = \{ c_i \}$, and assume $|C| = \mathrm{poly}(N)$. 
We denote by $m(c)$ the multiplicity of a class (number of bitstrings it contains) and accordingly define a probability distribution over classes
\begin{equation}
    \pi(c) := \sum_{z\in c} p_z = m(c) p_c
\end{equation}
where $p_c$ is the value of $p_z$ for any representative $z\in c$. 
Using these notations, we may rewrite Eq.~\eqref{eq:scl_implicit_avg} as
\begin{equation}
    \overline{S}_\text{cl.} = - \ev{\mu \sim \mathbb{U}_{d_B}} \ev{k\sim\mathbb{P}_d}  \ev{\mathbf t \sim \mathbb{M}_{k,\mathbf m/D}} \sum_{z_0=1}^D p_{z_0}  \log \left( p_{z_0} + \sum_{c\in C} p_c t_c\right),
    \label{eq:scl_intermediate_step}
\end{equation}
where the vector $\mathbf t = \{t_c\}_{c\in C}$ represents the number of elements drawn from each class in the uniform draw $\{z_j\}\sim \mathbb{U}_D^k$; it obeys $\sum_c t_c = k$. 
$\mathbb{M}_{k,\mathbf m/D}$ is the multinomial distribution describing $k$ independent draws from the distribution $m(c)/D$:
\begin{equation}
    \mathbb{M}_{k,\mathbf m/D}(\mathbf t) 
    = \binom{k}{\{t_c\}} \prod_{c\in C} \left( \frac{m(c)}{D}\right)^{t_c}
    = \frac{k!}{D^k} \prod_{c\in C} \frac{m(c)^{t_c}}{t_c!}.
\end{equation}
Now we can make use of the so-called {\it filtering property} of the Poisson distribution: a multinomial distribution whose parameter $k$ is itself drawn from a Poisson distribution is equivalent to a product of independent Poisson distributions\footnote{
The intuition is as follows: consider an observer on a road recording the number and color of cars driving by; the passage of a car is a Poisson random variable with some rate $\lambda$, and each passing car has a fixed probability distribution across colors, $\{p_c\}$; the filtering property simply says that the number of observed cars of each color is an independent Poisson variable of rate $\lambda p_c$. 
}. Specifically, for any function $f(\mathbf t)$ we have
\begin{align}
    \ev{k\sim\mathbb{P}_d } \ev{\mathbf t\sim \mathbb{M}_{k,\mathbf m/D}} f(\mathbf t) 
    & = \sum_{k=0}^\infty e^{-d} \frac{d^k}{k!} \sum_{\mathbf t} f(\mathbf t) \delta\left( \sum_c t_c = k\right) \frac{k!}{D^k} \prod_c \frac{m(c)^{t_c}}{t_c!} \nonumber \\
    & = \sum_{\mathbf t} f(\mathbf t) \prod_{c\in C} e^{-m(c)/d_B} \frac{(m(c)/d_B)^{t_c}}{t_c!}\nonumber \\
    & = \ev{\{ t_c \sim \mathbb{P}_{m(c)/d_B}\}} f(\mathbf t),
\end{align}
where the summation over $\mathbf t$ stands for independent sums $\sum_{t_c=0}^\infty$ for each class $c$. Here we used the fact that $\sum_c m(c) = D$ and in the last step we recognized independent Poisson distributions for each $t_c$.
Applying this identity to Eq.~\eqref{eq:scl_intermediate_step} gives
\begin{equation}
    \overline{S}_\text{cl.} = - \frac{1}{d_B}\sum_{\mu=1}^{d_B} \sum_{z_0=1}^D p_{z_0} \ev{ \{ t_c \sim \mathbb{P}_{m(c)/d_B} \} } \log \left( p_{z_0} + \sum_{c\in C} p_c t_c\right).
    \label{eq:app_scl_sampled_formula}
\end{equation}

At this point, we split the equivalence classes $c\in C$ into ``large'' and ``small'' based on whether $m(c) \gg d_B$ or $m(c) \ll d_B$. Note that $\sum_c m(c) = D = dd_B$ and we assumed the number of classes is only polynomial in $N$, so there must be at least one large class.
Marginal classes with $m(c) \approx d_B$ are responsible for the crossover and can be treated separately. 
\begin{itemize}
\item For small classes, the Poisson average over $t_c\sim \mathbb{P}_{m(c)/d_B}$ concentrates exponentially at $t_c = 0$, so we replace $t_c\mapsto 0$ up to exponentially small error on $\overline{S}_\mathrm{cl.}$. 
\item For large classes, where $m(c)/d_B \gg 1$, the average concentrates around $t_c = m(c)/d_B \pm O((m(c)/d_B)^{1/2})$, so we substitute $t_c\mapsto m(c)/d_B$ again up to exponentially small error. 
\end{itemize}
Since the error incurred at each step is exponentially small and there are only polynomially many classes, iterating this step over all classes still gives an exponentially small error (this is the reason for assuming $|C| = \mathrm{poly}(N)$).

Within these approximations, we have 
\begin{equation}
\overline{S}_\text{cl.} 
\simeq -\frac{1}{d_B}\sum_{\mu=1}^{d_B} \sum_{z=1}^D p_z \log \left( p_z + \frac{1}{d_B} \pi(C_\text{large}) \right),   
\end{equation}
where $\pi(C_\text{large}) = \sum_{c\in C_\text{large}} \pi(c)$ is the total probability weight of bitstrings in large equivalence classes. 
Lastly we bound, for any $a,b>0$, 
\begin{equation} 
\log(a+b) =  \max\{\log a, \log b\} + \delta, 
\qquad \delta = \log \left( 1 + \min\{a/b, b/a\} \right) \in (0,\log 2].
\end{equation}
and therefore, up to $O(1/N_B)$ corrections,
\begin{equation}
\overline{S}_\text{cl.} 
\simeq \frac{1}{d_B}\sum_{\mu=1}^{d_B} \sum_{z=1}^D p_z \min \left\{ -\ln p_z, N_B\ln 2 - \ln \pi(C_\text{large}) \right\}.
\end{equation}

Lastly, we show that the term depending on $\pi(C_{\rm large})$ can be dropped at the cost of an $O(\log N)$ error. 
Since $\ln[1/\pi(C_{\rm large})]\geq 0$, removing it from the second argument of the minimum can only decrease each term in the sum. The term for bitstring $z$ is unchanged if $p_z\geq 1/d_B$; otherwise it decreases by 
$-\ln p_z-N_B\ln 2=\ln[1/(d_Bp_z)]$, or by $\ln[1/\pi(C_{\rm large})]$, whichever is smaller. 
Grouping bitstrings into classes, the total error is
\begin{equation}
  \delta S=\sum_{c\,:\,d_Bp_c<1}\pi(c)\,
  \min\left\{\ln\frac{1}{\pi(C_{\rm large})},\;\ln\frac{1}{d_Bp_c}\right\}\;\geq 0 .
\end{equation}
We bound the contributions of large and small classes separately.
\begin{itemize}
\item[(i)] {\it Large classes.} We bound the minimum by its first argument. Since the weights of the large classes add up to $\pi(C_{\rm large})$, their contribution is at most
\begin{equation}
  \sum_{c\in C_{\rm large}}\pi(c)\,\ln\frac{1}{\pi(C_{\rm large})}
  =\pi(C_{\rm large})\ln\frac{1}{\pi(C_{\rm large})}\leq\frac{1}{e},
\end{equation}
using $x\ln(1/x)\leq 1/e$ for $x\in[0,1]$.
\item[(ii)] {\it Small classes.} 
We bound the minimum by its second argument, so that class $c$ contributes at most $\pi(c)\ln[1/(d_Bp_c)]$. We split the small classes according to whether $d_Bp_c$ is above or below $1/|C|$, with $|C|={\rm poly}(N)$ the total number of classes. 
If $d_Bp_c\geq 1/|C|$, then $\ln[1/(d_Bp_c)]\leq\ln|C|$, and since $\sum_c\pi(c)\leq 1$ these classes contribute at most $\ln|C|$ in total. 
If $d_Bp_c<1/|C|$, we use the fact that a small class has $m(c)\leq d_B$, hence $\pi(c)=m(c)\,p_c\leq d_Bp_c$, so that
\begin{equation}
  \pi(c)\,\ln\frac{1}{d_Bp_c}\leq d_Bp_c\,\ln\frac{1}{d_Bp_c}<\frac{\ln|C|}{|C|},
\end{equation}
where the last step uses that $x\ln(1/x)$ is increasing for $x<1/e$ (we assume $|C|\geq 3$). There are at most $|C|$ such classes, so they also contribute at most $\ln|C|$ in total.
\end{itemize}
Adding the two contributions, $0\leq\delta S\leq 1/e+2\ln|C|=O(\log N)$, and therefore
\begin{equation}
  \overline S_{\rm cl}\simeq\frac{1}{d_B}\sum_{\mu=1}^{d_B}\sum_{z=1}^{D}
  p_z\min\{-\ln p_z,\;N_B\ln 2\}+O(\log N).
\end{equation}
A crossover with exponent $\nu$ takes place over a window of width $\sim N^{-1/\nu}$ in the control parameter, across which $\overline S_{\rm cl}$ varies by
$\sim N^{1-1/\nu}$. The $O(\log N)$ correction is negligible on this scale for any $\nu>1$, including the $\nu=2$ crossover of product states. It is not negligible for the $\nu=1$ crossover of subset states, where $\overline S_{\rm cl}$ varies by $O(1)$ across the window; that case is governed by a single marginal class and is described
directly by Eq.~\eqref{eq:app_scl_sampled_formula}.

\section{General-$q$ bound on Clifford-commutant energy density}
\label{appendix:magic_general_q_bound}

\subsection{Statement and proof strategy}

Here we prove Eq.~\eqref{eq:magic_general_q_diagonal_max}, by establishing a lower bound on the bulk energies of Clifford commutant elements, for general replica number $q\geq 2$ (not restricted to the physical sequence $q = 4n+1$). 
We recall the bulk energy density of a Clifford commutant element $\Theta_i \in \mathrm{Com}(\mathcal{C}_N^{\otimes 2q})$ is defined as
\begin{equation}
    \varepsilon_{2q}(\Theta_i) 
    = 2q\ln 2 
    - \ln \left| \sbra{u_0^{\otimes q}} \Theta_i^{T_R}\sket{u_0^{\otimes q}} \sum_{\mu = 0,x,y,z} \sbra{(u_m P_\mu)^{\otimes q}} \Theta_i^{T_R}\sket{(u_m P_\mu)^{\otimes q}} \right|.
    \label{eq:app_energy_density}
\end{equation}
$u_0$ and $u_m$ are the single-qubit unitaries that define the input state and measurement basis, respectively. 
To identify the configurations $\Theta_i$ that dominate the partition function, we look for the minimum of the energy density.

Specifically, the statement of our theorem is as follows:

\begin{theorem}
\label{thm:magic_general_q_bound}
For every integer $q\geq2$ with $2q\leq N+1$, every reduced Pauli monomial
$\Theta_i \in
\mathrm{Com}(\mathcal C_N^{\otimes 2q})$, and arbitrary one-qubit
unitaries $u_0$, $u_m$, the energy density satisfies
\begin{equation}
    \varepsilon_{2q}(\Theta_i)
    \geq
    (q-1) \min \{ R_{PC,q}(u_0) + R_{PC,q}(u_m), \ln 4\}
    \label{eq:app_general_q_main_bound}
\end{equation}
where $R_{PC,q}(u):= \frac{1}{1-q} \ln \sum_{\zeta=0,x,y,z} p_\zeta(u)^q$ is the $q$-th R\'enyi entropy of Pauli coherence for single-qubit gate $u$. 
The lower bound is saturated piecewise:
\begin{align}
    \varepsilon_{2q}(\Omega_{2q})
    & =
    (q-1)[R_{PC,q}(u_0) + R_{PC,q}(u_m)],
    \label{eq:app_general_q_omega_endpoint}
    \\
    \varepsilon_{2q}(\Theta_\pi)
    & = (q-1)\ln 4 \qquad \forall\  \Theta_\pi \in \mathcal{O}_{2q},
    \label{eq:app_general_q_haar_endpoint}
\end{align}
where $\Omega_{2q}$ is the ``random Pauli'' element $\Omega_{2q} = \frac12 \tau_{LR}^{\otimes q} \sum_{\zeta=0,x,y,z} P_{\zeta}^{\otimes 2q}$ and $\mathcal{O}_{2q} = \{ \hat{\pi}_L\otimes \hat{\pi}^{-1}_R:\, \pi\in S_q\}$ is the $q!$-element family corresponding to replacing the random Clifford scrambler by a Haar-random scrambler. 
\end{theorem} 

Our proof strategy involves several steps that we outline here:
\begin{itemize}
    \item First, in Sec.~\ref{subsec:app_general_q_generalized_monomials}, we review the definition and properties of {\it generalized Pauli monomials} from Ref.~\cite{Bittel2026operational}; these are necessary to deal with the partial transpose $T_R$ present in our energy density Eq.~\eqref{eq:app_energy_density}.
    \item Generalized Pauli monomials can be split into three classes: ``pure unitary'', ``pure projective'', and ``mixed''. We lower bound the energy density for the pure unitary case explicitly and reduce the mixed case to the pure projective case.
    \item In Sec.~\ref{subsec:app_general_q_descent}, we address the pure projective case by reasoning inductively on the order $l$ of the monomial, and reduce to a specific subset of Pauli monomials that correspond to code space projectors for certain stabilizer codes in replica space. 
    \item Using classical coding ideas, in Sec.~\ref{subsec:app_general_q_classical_code} we lower-bound the energy density of this class of Pauli monomials, which concludes the proof of the bound. 
    \item Lastly, in Sec.~\ref{subsec:app_general_q_closing} we show by a straightforward calculation that the ``random Pauli'' configuration $\Omega_{2q}$ saturates one branch of the bound, while the Haar configurations $\mathcal{O}_{2q}$ saturate the other. 
\end{itemize}

\subsection{Generalized Pauli monomials}
\label{subsec:app_general_q_generalized_monomials}

To prove Theorem~\ref{thm:magic_general_q_bound}, we first need to enlarge the Pauli-monomial class so that it is closed under partial transpose. 
A partial transpose of an ordinary Pauli monomial need not itself be an ordinary Pauli monomial \cite{Bittel2026completetheoryof,Bittel2026operational}. 
We therefore use the generalized Pauli monomials of Ref.~\cite{Bittel2026operational} (Appendix~A.2, Definition~7), which include an additional binary vector $\Gamma$ that keeps track of transpose signs and are closed under partial transpose.

Let $V=(v_1|\cdots|v_l)\in\mathbb F_2^{2q\times l}$ have full column rank,
with every column $v_a$ of even Hamming weight, and let
$M\in\mathbb F_2^{l\times l}$ be symmetric with vanishing diagonal.
For one-qubit Pauli operators, define $P^T=\xi(P)P$, so that $\xi(I)=\xi(X)=\xi(Z)=1$ and $\xi(Y)=-1$. 
For $\Gamma\in\mathbb F_2^l$, define the generalized Pauli monomial
\begin{align}
    X(V,M,\Gamma)
    :={}&
    2^{-l}
    \sum_{P_1,\ldots,P_l\in\mathcal P_1}
    \left(\prod_{a=1}^{l}P_a^{\otimes v_a}\right)
    \left(\prod_{a<b}\chi(P_a,P_b)^{M_{ab}}\right)
    \left(\prod_{a=1}^{l}\xi(P_a)^{\Gamma_a}\right),
    \label{eq:app_generalized_monomial}
\end{align}
where the product over $a$ is ordered as written. The ordinary reduced
Pauli monomials used in the main text correspond to $\Gamma=0$.

A useful normal form for generalized Pauli monomials was established in Ref.~\cite{Bittel2026operational}
(Appendix~A.2, Lemmas~12--13 and Corollary~3). To state this result, we
first define the binary matrix (all sums are modulo 2)
\begin{equation}
    \Lambda_{ab}
    :=
    M_{ab}
    +
    \left(\frac{|v_a|}{2}+\Gamma_a\right)\delta_{ab}
    +
    (V^T V)_{ab} \delta_{a<b}
    \label{eq:app_general_q_lambda}
\end{equation}
where $|v_a|$ is the Hamming weight of $v_a$ (recall it is even, so $|v_a|/2$ is integer) and $\delta_{a<b}=1$ if $a<b$, 0 otherwise. 
A generalized Pauli monomial $X$ can be written as the product of two other generalized Pauli monomials, $X = X_P X_U$, such that $X_U$ is unitary while $X_P$ is proportional to a projector: $X_P^2 = 2^{l_P} X_P$. The integer $l_P$ is the order of $X_P$ as a generalized Pauli monomial and is given in terms of the binary matrix $\Lambda$ as
\begin{equation}
    l_P=\dim\ker\Lambda
    =l-\operatorname{rank}\Lambda.
    \label{eq:app_general_q_normal_form}
\end{equation}
Based on the value of $l_P$, we call a generalized Pauli monomial $X$ pure unitary ($l_P = 0$), mixed ($0<l_P<l$), or pure projective ($l_P=l$).
We note that the representation in terms of the $l$ independent Pauli summation
variables $(P_1,\ldots,P_l)$ is not unique; there is a gauge freedom represented by invertible basis changes
$A\in GL(l,\mathbb F_2)$, under which
$\Lambda\mapsto A^{\mathsf T}\Lambda A$.
Since the rank of $\Lambda$ doesn't change, $l_P$ is gauge invariant.

In the following, rather than bounding the energy density $\varepsilon_{2q}(\Theta)$ over Pauli monomials $\Theta$, we relax $\Theta$ to a generalized Pauli monomial, and study 
\begin{align}
    \varepsilon_{2q}(X^{T_R})
    & = - \ln W(X), \\
    W(X) 
    & = 2^{-2q} \left| \sbra{u_0^{\otimes q}} X \sket{u_0^{\otimes q}}\right| 
    \left| \sum_{\mu=0,x,y,z} \sbra{(u_m P_\mu)^{\otimes q}} X \sket{(u_m P_\mu)^{\otimes q}} \right|.\label{eq:magic_W_factor}
\end{align}
Here we have defined $X:= \Theta^{T_R}$, which is a valid generalized Pauli monomial. Minimizing the real part of the energy density is equivalent to maximizing the (real, positive) Boltzmann weight $W(X)$.

\subsection{Unitary and mixed monomials}
\label{subsec:app_unitary_mixed}

Here we address the cases of pure unitary ($l_P=0$) and mixed ($0<l_P<l$) generalized Pauli monomials. 

If $X$ is unitary ($l_P=0$), then trivially 
$\left| \sbra{u^{\otimes q}} X \sket{u^{\otimes q}} \right| \leq 1$ for all unitaries $u$. It follows that
$W(X) \leq 2^{-2q}\times 4=4^{1-q}$, where the factor of 4 comes from summing over $\mu = 0,x,y,z$; thus $-\ln W(X) \geq (q-1)\ln 4$ which satisfies the desired bound. 

Next we address arbitrary mixed monomials, $X=X_P X_U$ with $0<l_P<l$.
Let us denote 
\begin{equation} 
\rho_q 
= \frac{1}{4} \sum_{\mu = 0,x,y,z} \sket{(u_0\otimes u_m P_\mu)^{\otimes q}}\sbra{{(u_0\otimes u_m P_\mu)^{\otimes q}}}
\end{equation}
for convenience; then the Boltzmann weight is expressed as $W(X) = 2^{-2(q-1)} |\mathrm{Tr}(\rho_q X^{\otimes 2})|$. 
Cauchy-Schwarz applied to $\rho_q^{1/2} (X_P^{\otimes 2})^{1/2}$ and ${(X_P^{\otimes 2})}^{1/2} X_U^{\otimes 2}\rho_q^{1/2}$ then gives
\begin{equation}
    W(X) \leq 2^{-2(q-1)} 
    |\mathrm{Tr}(\rho_q X_P^{\otimes 2}) \mathrm{Tr}[\rho_q (X_U^\dagger X_P X_U)^{\otimes 2}]|^{1/2}
    = \sqrt{W(X_P) W(X_U^\dagger X_P X_U)}. 
\end{equation}
In Sec.~\ref{app:conjugation_lemma} we prove the following:
\begin{lemma}
\label{lem:app_projective_conjugation}
    Given a generalized Pauli monomial $X = X_PX_U$, with $X_P$ projective of order $l_P$ and $X_U$ unitary, the operator $X'_P = X_U^\dagger X_P X_U$ is also a projective generalized Pauli monomial of order $l_P$. 
\end{lemma}
It follows that that 
\begin{equation}
    \varepsilon_{2q}(X^{T_R}) \geq \frac{ \varepsilon_{2q}(X_P^{T_R}) +  \varepsilon_{2q}(X_P^{'T_R})}{2}, 
\end{equation}
where $X_P$ and $X_P'$ are both pure projective monomials. 
Therefore, if pure projective monomials obey the desired energy density lower bound, the result immediately extends to mixed monomials.

\subsection{Pure projective monomials}
\label{subsec:app_general_q_descent}

We prove the bound on pure projective monomials by induction on their order $l_P = l$.
The induction statement is that, for every pure projective generalized Pauli monomial $X$ of order $l$, it holds that
\begin{equation}
    \varepsilon_{2q}(X^{T_R}) \geq (q-1) \min \{ R_{PC,q}(u_0) + R_{PC,q}(u_m),  \ln 4\}.     \label{eq:app_general_q_induction_statement}
\end{equation}
More precisely, the induction statement is that Eq.~\eqref{eq:app_general_q_induction_statement} holds for every boundary state obtained from $\sket{u_0^{\otimes q}}$, $\sket{(u_mP_\mu)^{\otimes q}}$ by replacing $u\mapsto u^\ast$ on an arbitrary subset of rungs. 
The enlarged family of boundary states is needed because the inductive step transposes individual rungs; since every bound below depends on the states only through $p_\zeta$ and since $p_\zeta(u^\ast)=p_\zeta(u)$, this modification does not affect the argument, and we will keep our focus on the standard form of Eq.~\eqref{eq:app_general_q_induction_statement}.

The base case $l = 0$ is trivial: the only monomial with $l=0$ is $X=\mathbb I$, and 
\begin{equation} 
\varepsilon_{2q}(\mathbb{I}) = - \ln W(\mathbb{I}) = - \ln 4^{1-q} = (q-1)\ln 4,
\end{equation}  
which satisfies the inequality. 

We next show the inductive step: if Eq.~\eqref{eq:app_general_q_induction_statement} holds for every $l' < l$, then it also holds for $l$. 

Recall that the generalized Pauli monomial $X$ is defined based on binary matrices $M$ and $V$ and binary vector $\Gamma$, which in turn define a matrix $\Lambda$ in Eq.~\eqref{eq:app_general_q_lambda}. 
In the pure projective case, $l_P = l$ implies that $\mathrm{rank}(\Lambda) = 0$, hence $\Lambda = 0$. 
Let us split $V \in \mathbb{F}_2^{2q\times l}$ into the left and right replica blocks,
\begin{equation}
    V=
    \begin{pmatrix}
        V_L\\
        V_R
    \end{pmatrix},
    \qquad
    V_L,V_R\in\mathbb F_2^{q\times l},
\end{equation}
and denote the two rows associated with rung $i$ by
$v_{L,i}$ and $v_{R,i}$. 
If we take the transpose of any one replica, whose corresponding row vector in $V$ is $x$, 
$\Lambda$ transforms as~\cite{Bittel2026operational}
\begin{equation}
    \Lambda\mapsto\Lambda + x x^T.
\end{equation}
Taking the transpose of a rung $i$ (i.e., both the left and right Hilbert spaces) therefore gives
\begin{equation}
    \Lambda=0
    \longmapsto
    v_{L,i} v_{L,i}^T
    +
    v_{R,i} v_{R,i}^T
    \label{eq:app_general_q_Ki}
\end{equation}
If the resulting $\Lambda$ is non-zero for any choice of rung $i$, then the transformed monomial $X^{T_i}$ is {\it not} pure projective: it has projective order $l_P' = l-\mathrm{rank}(v_{L,i} v_{L,i}^T + v_{R,i} v_{R,i}^T) < l$. 
It is therefore either pure unitary (if $l_P'=0$) or mixed (if $0<l_P'<l$). If it is unitary, it explicitly satisfies the bound; if it is mixed, we can bound its energy from below by a pure projective monomial (using the results of Sec.~\ref{subsec:app_unitary_mixed}) of order $l' < l$, which falls under the inductive hypothesis. 
Note that, having taken the partial transpose of a rung $i$, we must transform the boundary state accordingly: $\mathrm{Tr}(X\rho_q)=\mathrm{Tr}(X^{T_i}\rho_q^{T_i})$. This replaces $u$ by $u^\ast$ on the affected rung. Since $p_\zeta(u^\ast)=p_\zeta(u)$, the Pauli probability distribution on every rung is unchanged, and the same lower bound applies in the pure-unitary case and throughout the subsequent pure-projective reduction.

We are therefore left with the case in which $v_{L,i} v_{L,i}^T = v_{R,i} v_{R,i}^T$ for all rungs $i$. 
Taking the diagonal entry of this matrix equation, and recalling that over $\mathbb{F}_2$ we have $(xx^T)_{a,a} = x_a$, gives $v_{L,i}=v_{R,i}$.
Hence
\begin{equation}
    V=
    \begin{pmatrix}
        A\\
        A
    \end{pmatrix},
    \qquad
    A\in\mathbb F_2^{q\times l},
    \qquad
    \operatorname{rank}(A)=l.
    \label{eq:app_general_q_VAA}
\end{equation}
Given this form of $V$, one has $V^T V = A^TA + A^TA = 0$; thus, setting $\Lambda=0$ in
Eq.~\eqref{eq:app_general_q_lambda} (again, the pure projective monomial having $l_p = l$ implies $\Lambda$ has rank zero) gives
\begin{equation}
    M=0,
    \qquad
    \Gamma_a=|A_{\cdot,a}|\pmod2,
    \label{eq:app_general_q_terminal_phase}
\end{equation}
where $A_{\cdot,a}$ is the $a$-th column of $A$. 
The explicit form of these remaining monomials is thus
\begin{equation}
    X_P
    =
    2^{-l}
    \prod_{a=1}^{l}
    \sum_{P_a \in \mathcal{P}_1 }
    \left[
        \bigotimes_{i=1}^q \xi(P_a)^{A_{i,a}}
        P^{A_{i,a}}_a\otimes P_a^{A_{i,a}}
    \right],
\label{eq:app_general_q_remaining_projector}
\end{equation}
expressed completely in terms of the binary matrix $A \in \mathbb{F}_2^{q\times l}$. 
These monomials have a special structure related to classical codes, which we study next. 

\subsection{Code-projector monomials}
\label{subsec:app_general_q_classical_code}

The remaining monomials $X_P$, Eq.~\eqref{eq:app_general_q_remaining_projector}, admit an intuitive interpretation. Focusing on a fixed $a\in \{1,\dots l\}$ factor, we have 
\begin{equation}
    \frac12 \sum_{P_a \in \mathcal{P}_1 }
    \left[
        \bigotimes_{i=1}^q \xi(P_a)^{A_{i,a}}
        (P_a\otimes P_a)^{A_{i,a}}
    \right]
    = 2 \frac{\mathbb{I} + \bigotimes_i  (X\otimes X)^{A_{i,a}}}{2} \frac{\mathbb{I} + \bigotimes_i  (Z\otimes Z)^{A_{i,a}}}{2}.
\end{equation}
This is, up to a prefactor of 2, a projector onto the $+1$ eigenspace of two commuting stabilizers
\begin{equation}
    g^X_a := \bigotimes_{i=1}^q  (X\otimes X)^{A_{i,a}},
    \qquad
    g^Z_a := \bigotimes_{i=1}^q  (Z\otimes Z)^{A_{i,a}}.
\end{equation}
The operators $\{g_a^X, g_a^Z\}_{a=1}^l$ (all of which commute, since any overlaps involve a whole rung, i.e. two qubits) generate the stabilizer group for a quantum error correcting code on $2q$ physical qubits; all generators are independent (recall the rank of $A$ is $l$), so the code has $k = 2q-2l$ logical qubits. 
In terms of the code space projector,
\begin{equation}
    \Pi_C = \prod_{a=1}^l \frac{\mathbb{I}+g_a^X}{2} \frac{\mathbb{I}+g_a^Z}{2},
\end{equation}
we have $X_P = 2^l \Pi_C$.

The matrix elements that appear in the Boltzmann weight, therefore, admit a simple interpretation: $\sbra{u_0^{\otimes q}} X_P \sket{u_0^{\otimes q}} = 2^l \sbra{u_0^{\otimes q}} \Pi_C \sket{u_0^{\otimes q}}$ is proportional to the probability of measuring a trivial syndrome on the state $\sket{u_0^{\otimes q}} = (u_0^{\otimes q}\otimes \mathbb{I})\sket{\mathbb I}$. 
Note also that the Bell state $\sket{\mathbb{I}}$ is a code state, so we may think of $u_0$ as a spatially uniform coherent error applied to all the left replicas. 
The same picture applies to $u_m$, except in that case we must also average over all four errors related to $u_m$ by a Pauli $P_\mu$. 

We now work in the local Bell basis on rungs, with states labeled by the eigenvalues of $X_{L,i} X_{R,i}$ and $Z_{L,i} Z_{R,i}$, $(-1)^{b_i^X}$ and $(-1)^{b_i^Z}$ respectively, for $b_i^X, b_i^Z\in \{0,1\}$. We denote these basis states by $\sket{\mathbf{b}^X,\mathbf{b}^Z}$. 
These are eigenstates of the code stabilizers:
\begin{equation}
    g_a^X \sket{\mathbf{b}^X,\mathbf{b}^Z}
    = \left( \prod_{i=1}^q (X_{L,i} X_{R,i})^{A_i,a} \right) \sket{\mathbf{b}^X,\mathbf{b}^Z}
    = (-1)^{\sum_i A_{i,a}b_i^X} \sket{\mathbf{b}^X,\mathbf{b}^Z}
\end{equation}
and similarly 
\begin{equation}
    g_a^Z \sket{\mathbf{b}^X,\mathbf{b}^Z}
    = (-1)^{\sum_i A_{i,a}b_i^Z} \sket{\mathbf{b}^X,\mathbf{b}^Z}.
\end{equation}
Therefore, they are also eigenstates of $X_P = 2^l \Pi_C$, with eigenvalue $2^l$ if all syndromes are trivial ($A^T \mathbf{b}^X = A^T \mathbf{b}^Z = 0$), and eigenvalue 0 otherwise. 
This means that the Bell-basis bitstrings $\mathbf{b}^X$, $\mathbf{b}^Z$ must be codewords for a classical code specified by the check matrix $A^T$, which we also denote by $C$.

Any one-qubit unitary $u$ defines a Pauli probability distribution $p_\zeta(u) = |\sbraket{P_\zeta}{u}|^2 = \frac14|\mathrm{Tr}(P_\zeta u)|^2$ over $\zeta \in \{0,x,y,z\}$. This is equivalently a distribution over the two bits $b^X, b^Z$, with the standard identification of Pauli matrices and Bell states. Let $(b^X, b^Z) \sim p(u)$ denote the drawing of two bits according to this distribution, and $(\mathbf{b}^X, \mathbf{b}^Z) \stackrel{\mathrm{i.i.d.}}{\sim} p(u)$ denote the drawing of $q$ pairs of bits independently and identically from the same distibution. 
Then we define the acceptance probability for our code $C$ as
\begin{equation}
    F_C(u)
    :=
    \Pr_{(\mathbf{b}^X, \mathbf{b}^Z) \stackrel{\mathrm{i.i.d.}}{\sim} p(u)}
    \left[
        A^T \mathbf{b}^X = A^T \mathbf{b}^Z = 0
    \right],
    \label{eq:app_general_q_FD}
\end{equation}
Since $X_P = 2^l \Pi_C$ is diagonal in the Bell basis, we can rewrite the trace terms in $W(X_P)$ in terms of the acceptance probability $F_C$:
\begin{align}
    \sbra{u_0^{\otimes q}} X \sket{u_0^{\otimes q}} 
    & = \sum_{\mathbf{b}^X, \mathbf{b}^Z}
    \sbraket{u_0^{\otimes q}}{\mathbf{b}^X,\mathbf{b}^Z} 
    (2^l\delta_{A^T\mathbf{b}^X}\delta_{A^T\mathbf{b}^Z})
    \sbraket{\mathbf{b}^X,\mathbf{b}^Z}{u_0^{\otimes q}} \nonumber \\
    & = 2^l \sum_{\mathbf{b}^X} \delta_{A^T\mathbf{b}^X} \sum_{\mathbf{b}^Z} \delta_{A^T\mathbf{b}^Z} \prod_{i=1}^q p_{(b_i^X,b_i^Z)}(u_0) \nonumber \\
    & = 2^l F_C(u_0).
\end{align}
Note also that transposing a rung replaces $u_0$ by $u_0^*$, but this has no effect on the result since 
$p_\zeta(u^*) = p_\zeta (u)$.

For the measurement-basis matrix element we have 
\begin{align}
    \sum_{\mu = 0,x,y,z} \sbra{(u_m P_\mu)^{\otimes q}} X \sket{(u_m P_\mu)^{\otimes q}} 
    & = 2^l \sum_{\mu = 0,x,y,z} \sbra{u_m^{\otimes q}} P_{\mu,R}^{\otimes q} \Pi_C P_{\mu,R}^{\otimes q} \sket{u_m^{\otimes q}} \nonumber \\
    & := 2^{l+2} \sbra{u_m^{\otimes q}} \mathcal{D}^{(q)}_R (\Pi_C) \sket{u_m^{\otimes q}},
\end{align}
where $\mathcal{D}_R^{(q)}$ is a quantum channel with Kraus operators $\{ \frac12 P_{\mu,R}^{\otimes q}:\, \mu = 0,x,y,z\}$, and $P_{\mu,R}:= \mathbb{I}\otimes P_{\mu}$ is a Pauli matrix acting on the right replica only. 
Now, if the $P_{\mu,R}^{\otimes q}$ are logical operators of the code for all $\mu$, then they commute with $\Pi_C$ and we simply obtain 
\begin{equation} 
W(X) = 2^{2(l-q+1)} F_C(u_0) F_C(u_m).  \label{eq:app_general_q_W_logical}
\end{equation}
Note $P_{\mu,R}^{\otimes q}$ cannot be a stabilizer, since all code stabilizers have equal support on the left and right replicas. 
The only remaining case is that $P_{\mu,R}^{\otimes q}$ anticommutes with some stabilizers. In this case we can always choose a set of generators with only one anticommuting element. Since the code $C$ is CSS with equal $X$ and $Z$ check matrices, the action of $\mathcal{D}_R^{(q)}$ eliminates exactly one $X$-type and one $Z$-type generator, leaving a code $\bar{C}$ defined by 
\begin{equation}
    \Pi_{\bar C} = 4\mathcal{D}_R^{(q)}(\Pi_C)
\end{equation}
with $\bar{l} = l-1$ generators of each type.
In this case we therefore obtain
\begin{equation}
    W(X) = 2^{2(l-q)} F_C(u_0) F_{\bar{C}}(u_m). \label{eq:app_general_q_W_nonlogical}
\end{equation}

We may concisely describe both cases by defining a variable 
\begin{equation}
    r = 
    \left\{ 
    \begin{aligned} 
    0 & \text{ if } \bar{C} = C, \\
    1 & \text{ otherwise}. 
    \end{aligned} 
    \right.
\end{equation}
In terms of $r$, we can combine Eqs.~\eqref{eq:app_general_q_W_logical}
and~\eqref{eq:app_general_q_W_nonlogical} as 
\begin{equation}
    W(X) = 4^{\bar{l}+1-q} F_C(u_0) F_{\bar C}(u_m)
    \leq 4^{\bar{l}+1-q} F_{\bar C}(u_0) F_{\bar C}(u_m), \label{eq:app_general_q_W_code_bound}
\end{equation}
where $\bar l = l-r$ and the inequality follows because $\Pi_C \leq \Pi_{\bar C}$. 

\subsection{Bounding the acceptance probability} \label{app:subsec_acceptance_prob}

Now we bound the acceptance probability $F_{\bar{C}}(u)$ for an arbitrary unitary $u$. Let $H_{\bar{C}} \in \mathbb{F}_2^{\bar l \times q}$ be the parity check matrix for the $Z$-type stabilizers (or $X$-type stabilizers, the two are the same). Since $H_{\bar C}$ has full rank $\bar l$, we may choose a gauge (a set of generators) where 
\begin{equation}
    H_{\bar C} = 
    \begin{pmatrix}
    \mathbb{I}_{\bar l} & B    
    \end{pmatrix},
    \qquad 
    B \in \mathbb{F}_2^{\bar l \times (q-\bar l)}.
\end{equation}
Consider a state $\sket{\mathbf{b}^X,\mathbf{b}^Z}$ in the rung Bell basis;
for ease of notation, let us combine $b := (b^X,b^Z) \in \mathbb{F}_2^2$, and write simply $\sket{\mathbf b}$ with $\mathbf{b} \in (\mathbb{F}_2^2)^q$. 
On this state, the syndrome reads $H_{\bar C}\mathbf{b} \in (\mathbb{F}_2^2)^{\bar l}$. In the chosen gauge, let $\mathbf{b} = (x_1,\dots x_{\bar l}, y_1, \dots y_{q-\bar l})$, with each $x_i$, $y_i\in \mathbb{F}_2^2$.
Then, the syndrome vector is 
\begin{equation}
    \left( H_{\bar C} \mathbf b \right)_a = x_a + \sum_{j=1}^{q-\bar l} B_{a,j} y_j. 
\end{equation}
For this to vanish, we must have identically $x_a = \sum_j B_{a,j} y_j$. 
Therefore, the acceptance probability can be expressed as the probability of drawing precisely $x = By$, so as to cancel out the syndrome produced by $y$:
\begin{equation}
    F_{\bar{C}}(u) 
    = \mathbb{E}_y \prod_{a=1}^{\bar l} p_{(By)_a}(u).
\end{equation}
Then, H\"older's inequality gives
\begin{equation}
    F_{\bar{C}}(u) 
    \leq \prod_{a=1}^{\bar l} \left[ \mathbb{E}_y \,  p_{(By)_a}(u)^{\bar l}\right]^{1/\bar{l}}  \label{eq:app_general_q_acceptance_holder}
\end{equation}
assuming $\bar{l}>0$. (For $\bar{l}=0$, $\bar{C}$ has no checks, and $F_{\bar C}(u) = 1$ for all $u$, which satisfies the bound.)

Now we recall that, by construction, the $\{ P_{\mu,R}^{\otimes q}\}$ are logical operators for $\bar{C}$; therefore the all-1 vector, $\bm{1}_q := (1,1,\dots 1) \in \mathbb{F}_2^q$, is a codeword for $H_{\bar C}$: $H_{\bar C}\bm{1}_q = 0$. It follows that $B\bm{1}_{q-\bar l} = \bm{1}_{\bar l}$, so all the rows of $B$ have odd Hamming weight, and in particular contain at least one nonzero entry. For row $a$, let $j(a)$ be a column with $B_{a,j(a)}=1$; then
\begin{equation}
    (By)_a = y_{j(a)} + \delta_a,
    \qquad \delta_a := \sum_{k\neq j(a)} B_{a,k} y_k.
\end{equation}
Now, since the individual entries of $y$ are i.i.d., $y_{j(a)}$ and $\delta_a$ are statistically independent. Let us then condition on a value of $\delta_a = d \in \mathbb{F}_2^2$; we have
\begin{align}
    \mathbb{E}_y \left[ p_{(By)_a}(u)^{\bar l} \right]
    & = \mathbb{E}_{d} \mathbb{E}_{y_{j(a)}} \left[ p_{y_{j(a)} + d}(u)^{\bar l} | \delta_a = d \right] \nonumber \\ 
    & = \mathbb{E}_{d} \sum_{y_{j(a)} \in \mathbb{F}_2^2} p_{y_{j(a)}}(u) p_{y_{j(a)}+d}(u)^{\bar l}.
\end{align}
H\"older's inequality with conjugate exponents $\bar l + 1$, $(\bar{l}+1)/\bar{l}$ gives
\begin{align}
     \sum_{y_j \in \mathbb{F}_2^2} p_{y_j}(u) p_{y_j+d}(u)^{\bar l}    
     & \leq 
     \left( \sum_{y_j \in \mathbb{F}_2^2} p_{y_j}(u)^{\bar l + 1} \right)^{1/(\bar l + 1)}
     \left( \sum_{y_j  \in \mathbb{F}_2^2} p_{y_j+d}(u)^{\bar l + 1} \right)^{\bar l /(\bar{l}+1)} \nonumber \\
     & =  \sum_{\zeta =0,x,y,z} p_\zeta (u)^{\bar l + 1}.
\end{align}
Here we absorbed $d$ into the summation variable in the second sum, and in the last line we restored the Pauli notation $\zeta = 0,x,y,z$ with the standard correspondence to $\mathbb{F}_2^2$. 
Since the bound is independent of $d$, we can now average over $\delta_a$ to conclude 
\begin{equation}
    \mathbb{E}_y \left[ p_{(By)_a}(u)^{\bar l} \right]
    \leq \sum_{\zeta = 0,x,y,z} p_\zeta(u)^{\bar l+1} = e^{-\bar l R_{PC,\bar l + 1}(u)}.
\end{equation}
Noting that the Pauli coherence entropy is nonincreasing in the R\'enyi index, and that $\bar{l} \leq q-1$ (because the code has at least one codeword by construction, the uniform vector $\bm{1}_q$), we have $R_{PC,\bar l +1}(u) \geq R_{PC,q}(u)$.
Substituting back into Eq.~\eqref{eq:app_general_q_acceptance_holder}, we conclude
\begin{equation}
    F_{\bar C}(u) \leq e^{-\bar{l} R_{PC,q}(u)}. 
\end{equation}

Using this bound for both $F_{\bar C}(u_0)$ and $F_{\bar C}(u_m)$ in Eq.~\eqref{eq:app_general_q_W_code_bound} gives
\begin{equation}
    W(X) \leq 4^{\bar l + 1 - q} e^{-\bar l [R_{PC,q}(u_0) + R_{PC,q}(u_m)]}.
\end{equation}
Lastly, letting $\gamma = \bar{l}/(q-1) \in [0,1]$, we may rewrite this as 
\begin{align}
    \varepsilon_{2q}(X^{T_R})
    & = -\ln W(X) \nonumber \\
    & \geq (q-1) \left[ (1-\gamma) \ln 4 + \gamma (R_{PC,q}(u_0) + R_{PC,q}(u_m)) \right] \nonumber \\
    & \geq (q-1) \min \left\{ \ln 4, R_{PC,q}(u_0) + R_{PC,q}(u_m) \right\}. 
\end{align}

This establishes the desired energy density lower bound for the last remaining class of pure projective monomials, completing the induction step. Alongside the results on pure unitary and mixed monomials in Sec.~\ref{subsec:app_unitary_mixed}, this completes the proof for all generalized Pauli monomials, and thus in particular for the case of interest $X = \Theta^{T_R}$, where $\Theta$ is a standard (non-generalized) Pauli monomial.

\subsection{Saturation of the bound}
\label{subsec:app_general_q_closing}

It remains to show that both values in
Theorem~\ref{thm:magic_general_q_bound} are attained.
For the random-Pauli configuration, the single-rung factor satisfies\footnote{When discussing single-rung matrix elements, we suppress the
rung index and use the same symbols $\Theta$ and $\Omega$ for the
corresponding single-rung factors of the global commutant
configurations.}
\begin{equation}
    \Omega_{2q}^{T_R}
    =
    2^{q-1}
    \sum_{P\in\mathcal P_1}
    \left(\sket{P}\sbra{P}\right)^{\otimes q}.
    \label{eq:app_general_q_omega_choi}
\end{equation}
For any unitary $u$ this gives
\begin{align}
    \sbra{u^{\otimes q}} \Omega_{2q}^{T_R} \sket{u^{\otimes q}}
    & = 2^{q-1} \sum_{\zeta = 0,x,y,z} |\sbraket{P_\zeta}{u}|^{2q} \nonumber \\
    & = 2^{q-1} \sum_{\zeta = 0,x,y,z} p_\zeta(u)^q \nonumber \\
    & = 2^{q-1} e^{-(q-1) R_{PC,q}(u)},     
\end{align}
and therefore 
\begin{align}
    \varepsilon_{2q}(\Omega_{2q})
    = - \ln W(\Omega_{2q}^{T_R})
    & = (q-1)[R_{PC,q}(u_0) + R_{PC,q}(u_m)],
\end{align}
which attains one branch of the minimum in the bound.

For the permutation family,
$\Theta_\pi\in\mathcal O_{2q}$, we have
\begin{equation}
    \Theta_\pi^{T_R}
    =
    \hat{\pi}_L \otimes \hat{\pi}_R.
\end{equation}
This operator simultaneously permutes the left and right replicas in the same way, so it keeps the two sides of each rung together. Thus it leaves
$\sket{u}^{\otimes q}$ invariant, giving $W(\Theta_\pi^{T_R}) = 4^{1-q}$ and $\varepsilon_{2q}(\Theta_\pi) = (q-1)\ln 4$, which attains the other branch of the minimum. 
This concludes the proof of Theorem~\ref{thm:magic_general_q_bound}.

\subsection{Proof of Lemma~\ref{lem:app_projective_conjugation}}
\label{app:conjugation_lemma}

Here we prove Lemma~\ref{lem:app_projective_conjugation}, stating that $X_P':=X_U^\dagger X_P X_U$ is a pure projective monomial of order $l_P$, the same as $X_P$. 

Temporarily allow the representation of generalized Pauli monomial $X$ in
Eq.~\eqref{eq:app_generalized_monomial} to have linearly dependent
columns in $V$. We first show that
$X_P'$ admits such a generalized Pauli-monomial
representation, which need not be reduced. Multiplying two generalized Pauli-monomial expressions simply
concatenates their Pauli strings. Hermitian conjugation reverses their
operator order and changes the pairwise phase matrix as
\begin{equation}
    M_{ab}
    \mapsto
    M_{ab}+v_a^T v_b
    \pmod 2,
    \qquad
    a<b.
\end{equation}
As a result, $X_P'$ admits a generalized Pauli monomial representation, which is not necessarily reduced. 

Next, we show that the representation is, in fact, reduced. By repeatedly applying generalized substitutions to eliminate linear
dependencies among the columns of $V$, $X'_P$ can be written as $X_P' = 2^\alpha X_r$ \cite{Bittel2026completetheoryof,Bittel2026operational}. It remains to show that $\alpha = 0$. To this end, note that every reduced generalized Pauli monomial has Hilbert-Schmidt norm $\mathrm{Tr}(X^\dagger X) = 2^{2q}$, since it is made of $4^l$ orthogonal Pauli strings of amplitude $2^{-l}$ each. Using unitary invariance of the Hilbert-Schmidt norm, we have
\begin{equation}
    2^{2q} = \| X_P \|^2 
    = \| X_P'\|^2 
    = \| 2^\alpha X_r \|^2
    = 4^\alpha \times 2^{2q},
\end{equation}
from which $\alpha = 0 $ follows. Hence $X_P'$ itself is reduced.

$X_P'$ also has the same spectrum as $X_P$, and therefore it is proportional to a projector.
Let $l_P'$ be the order of $X_P'$; 
since $X_P'$ is reduced, its trace is $\mathrm{Tr}(X_P')=2^{2q-l_P'}$ (only the identity contributes).
On the other hand, unitary invariance of the trace gives $\mathrm{Tr}(X_P') = \mathrm{Tr}(X_P) = 2^{2q-l_P}$,  hence $l_P'=l_P$.
Thus $X_P'$ is a positive projective generalized Pauli monomial of the same order as $X_P$, which proves the lemma.

\section{Enumeration of the tenth Clifford commutant}
\label{appendix:k10_enumeration}

In this appendix, we enumerate the reduced Pauli-monomial basis of the
tenth Clifford commutant to identify all configurations minimizing the
bulk energy at $q=5$. This allows us to check for additional degeneracies
beyond the two families identified in the main text.

For a reduced Pauli monomial $\Theta(V,M)$ at $q=5$, we denote the two
contractions entering Eq.~\eqref{eq:magic_general_q_energy} by
\begin{align}
    t_0(V,M;u_0)
    &:=
    \left\langle\!\left\langle
        u_0^{\otimes 5}
    \right|
        \Theta(V,M)^{T_R}
    \left|
        u_0^{\otimes 5}
    \right\rangle\!\right\rangle ,
    \label{eq:app_enum_t0}
    \\
    t_m(V,M;u_m)
    &:=
    \sum_{\zeta=0,x,y,z}
    \left\langle\!\left\langle
        (u_mP_\zeta)^{\otimes 5}
    \right|
        \Theta(V,M)^{T_R}
    \left|
        (u_mP_\zeta)^{\otimes 5}
    \right\rangle\!\right\rangle .
    \label{eq:app_enum_tm}
\end{align}
The enumeration amounts to maximizing the bulk weight
\begin{equation}
    W_5(V,M;u_0,u_m)
    :=2^{-10}
    \left|t_m(V,M;u_m)\,t_0(V,M;u_0)\right|
    \label{eq:app_enum_bulk_weight}
\end{equation}
over the complete reduced Pauli-monomial basis of
$\mathrm{Com}(\mathcal C_N^{\otimes10})$.

\subsection{Symmetry reduction of the enumeration}

At $q=5$, the columns of $V$ lie in the nine-dimensional even-parity
subspace of $\mathbb F_2^{10}$, so $0\leq l\leq9$.
Changes of basis $V\mapsto VA$, with $A\in GL(l,2)$, together with the
corresponding transformation of $M$, leave the Pauli monomial unchanged
\cite{Bittel2026completetheoryof}. We remove this redundancy by assigning each
$l$-dimensional subspace a unique canonical matrix $V$, obtained by
bringing $V^T$ to reduced row-echelon form through Gaussian elimination.

We further reduce the enumeration using a symmetry of the bulk weight.
Let $D_\pi=\pi_L\otimes\pi_R$ with $\pi\in S_5$.
Since $D_\pi\sket{u^{\otimes5}}=\sket{u^{\otimes5}}$, we have
\begin{equation}
    \sbra{u^{\otimes5}}\Theta^{T_R}\sket{u^{\otimes5}}
    =
    \sbra{u^{\otimes5}}D_\sigma\Theta^{T_R}D_{\pi^{-1}}
    \sket{u^{\otimes5}}
\end{equation}
for any $\sigma,\pi\in S_5$.
Thus, the bulk weight is invariant under the $S_5\times S_5$
action\footnote{Under this action, the identity has orbit
$\mathcal O_{10}$.}
\begin{equation}
    \Theta\mapsto
    \left[D_\sigma\Theta^{T_R}D_{\pi^{-1}}\right]^{T_R}
    =
    (\sigma_L\otimes\pi_R)\Theta
    (\pi_L^{-1}\otimes\sigma_R^{-1}).
\end{equation}
In our exact enumeration, we parametrize the commutant element
$\Theta'=\Theta\tau_{LR}^{\otimes5}$ by $(V,M)$.
Right multiplication by $\tau_{LR}^{\otimes5}$ permutes the
reduced Pauli-monomial basis, by the same argument as in
Sec.~\ref{app:conjugation_lemma}.
The above symmetry acts on $\Theta'$ as
\begin{equation}
    \Theta'\mapsto
    (\sigma_L\otimes\pi_R)\Theta'
    (\sigma_L^{-1}\otimes\pi_R^{-1}).
\end{equation}
Consider a Pauli monomial $\Theta'$ labelled by $(V,M)$,
with $V$ in canonical form. A permutation
$\tau=(\sigma,\pi)\in S_5\times S_5$ maps $(V,M)$ to
$(\tau V,M)$ without changing the bulk weight.
In general, $\tau V$ is not in canonical form.
Bringing it back to canonical form by a change of basis also
transforms $M$ into $M'$, giving a pair $(V',M')$ with the same
bulk weight.
Thus, the symmetry partitions the Pauli monomials into orbits,
and it suffices to consider one representative from each orbit.

\subsection{Result of the exhaustive enumeration}

For each sampled boundary-unitary pair $(u_0,u_m)$, the enumeration
covers the complete reduced Pauli-monomial basis, with bulk weights
evaluated numerically.
For the scanned gate pairs, away from special degeneracy points the
maximum is attained only by $\Omega_{10}$ or the permutation family
$\mathcal O_{10}$ \footnote{Here we need not only the representative $(V,M)$ but also all other elements in the orbit recovered using the representative.}, according to which of the two branches is larger.

\begin{figure}
    \centering
    \includegraphics[width=1.0\linewidth]{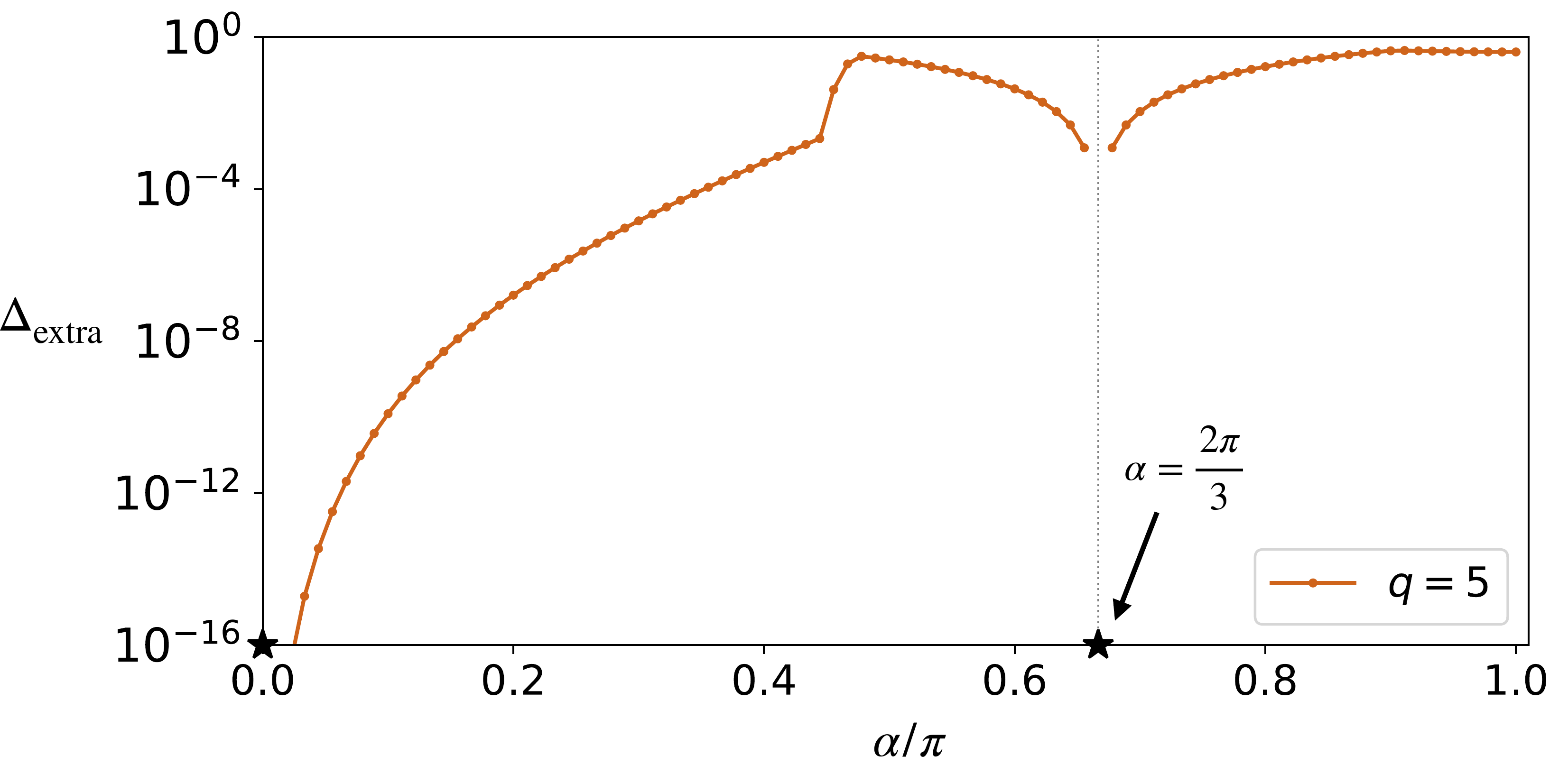}
    \caption{Bulk energy gap $\Delta_{\mathrm{extra}}(\alpha)$ defined in
Eq.~\eqref{eq:k10_extra_gap}, obtained from the $q=5$ commutant
enumeration for $u_m=S$ and
$u_0(\alpha)=\exp[-i\alpha(X+Y+Z)/(2\sqrt{3})]$.
Finite gap eliminates the possibility of other leading configuration beyond $\{\Omega_{10}\}\cup \mathcal{O}_{10}$. At $\alpha=0$ and $\alpha=2\pi/3$, the gap vanishes exactly; the stars below the
logarithmic scale marks this zero. We cut the vertical axis at $10^{-16}$.
}
    \label{fig:energy_gap}
\end{figure}

At the crossing point
\begin{equation}
    R_{PC,5} (u_0) + R_{PC,5}(u_m)=2\ln2,
\end{equation}
the two branches become degenerate and we still need to check whether additional commutant
configurations can attain the same maximal weight. For $u_m=S$ and $u_0(\alpha)=\exp[-i\alpha(X+Y+Z)/(2\sqrt3)]$,
Fig.~\ref{fig:energy_gap} shows the energy gap
\begin{equation}
    \Delta_{\mathrm{extra}}(\alpha)
    :=
    \min_{\Theta\notin\{\Omega_{10}\}\cup\mathcal O_{10}}
    \varepsilon_{10}(\Theta;\alpha)
    -4\min\!\left\{
        R_{PC,5} (u_0(\alpha)) + \ln 2,\,\ln4
    \right\}.
    \label{eq:k10_extra_gap}
\end{equation}
A positive gap excludes additional degeneracy except at $\alpha=0$ ($\tau_{LR}^{\otimes 5}$ operator is degenerate with $\Omega_{10}$) and the Clifford point $\alpha=2\pi/3$, where a
vanishing gap indicates additional degeneracies. We further discuss this behavior in
Appendix~\ref{appendix:magic_clifford_point}.

\section{Clifford points inside the Haar phase}
\label{appendix:magic_clifford_point}

In the main text, we encounter the Clifford point
\begin{equation}
    u_0
    =
    \frac{\mathbb I-iX-iY-iZ}{2},
    \qquad
    u_m=S .
    \label{eq:clifford_point}
\end{equation}
At this point, every projected state is a stabilizer state and therefore
has exactly zero magic. On the other hand,
\begin{equation}
    R_{PC,q} (u_0) + R_{PC,q} (u_m)>\ln4,
\end{equation}
so Eq.~\eqref{eq:magic_general_q_diagonal_max} places this point on the
Haar branch. Below we show that at the Clifford point, an enlarged family of commutant
configurations containing the Haar permutations becomes degenerate.
This family exactly recovers zero magic within the diagonal approximation.

Let $\mathcal T_q$ denote the reduced Pauli-monomial basis of
$\mathrm{Com}(\mathcal C_N^{\otimes q})$. We define
\begin{equation}
    \widehat\Theta=\Theta_L\otimes\Theta_R^T,
    \qquad
    \mathfrak S_{2q}
    :=\{\widehat\Theta:\Theta\in\mathcal T_q\}.
    \label{eq:clifford_family}
\end{equation}
For $N$ large enough at fixed $q$, the number of elements is $|\mathfrak S_{2q}|=\prod_{j=0}^{q-2}(2^j+1)$.

For a Clifford unitary $u$, the Choi state $\sket{u}$ is a stabilizer
state. Since reduced Pauli monomials have expectation value one on
stabilizer states \cite{Bittel2026completetheoryof}, for every
$\widehat\Theta\in\mathfrak S_{2q}$,
\begin{equation}
    \sbra{u_0^{\otimes q}}
    \widehat\Theta^{T_R}
    \sket{u_0^{\otimes q}}
    =
    \sbra{(u_mP_\zeta)^{\otimes q}}
    \widehat\Theta^{T_R}
    \sket{(u_mP_\zeta)^{\otimes q}}
    =1,
    \qquad \zeta=0,x,y,z.
\end{equation}
Substituting these contractions into Eq.~\eqref{eq:app_energy_density},
we obtain
\begin{equation}
    \varepsilon_{2q}(\widehat\Theta)
    =2q\ln2-\ln4
    =(q-1)\ln4.
    \label{eq:clifford_family_energy}
\end{equation}
Thus all configurations in $\mathfrak S_{2q}$ become degenerate at the
Clifford point.

Up to the common bulk factor, the contribution of this family is
\begin{equation}
    \sum_{\Theta\in\mathcal T_q}
    \mathrm{Tr}_A
    \left[
        \Theta_{0\sigma,A}^{(n)}\Theta_A
    \right]
    =
    \mathbb{Z}_{2N_A,q}\,
    \mathbb E_{\ket{\psi}\in\mathrm{Stab}(2N_A)}
    \left[
        \bra{\psi}^{\otimes q}
        \Theta_{0\sigma,A}^{(n)}
        \ket{\psi}^{\otimes q}
    \right],
    \qquad q=4n+1,
    \label{eq:clifford_boundary_stabilizer_average}
\end{equation}
where we used the uniform stabilizer moment identity \cite{Bittel2026completetheoryof},
with
\begin{equation}
    \mathbb{Z}_{2N_A,q}
    =2^{2N_A}\prod_{j=0}^{q-2}(2^{2N_A}+2^j).
    \label{eq:clifford_stabilizer_norm}
\end{equation}
The boundary operators are
\begin{equation}
    \Theta_{0-,A}^{(n)}=\mathbb I_A^{\otimes q},
    \qquad
    \Theta_{0+,A}^{(n)}
    =\mathbb I_A\otimes\Omega_{4,A}^{\otimes n}.
\end{equation}
Since every stabilizer state has zero SSRE, both operators have
expectation value one on $\ket{\psi}^{\otimes q}$. The boundary sum is
therefore $\mathbb{Z}_{2N_A,q}$ for both $\sigma=\pm$.
The two diagonal partition functions therefore agree for every positive
integer $n$. As in the main text, we assume that the leading contributions
obtained at fixed integer $q=4n+1$ can be continued to $q\to1$, or
equivalently $n\to0$, giving
\begin{equation}
    F_+=F_-,
    \qquad
    \overline R_M=0.
    \label{eq:clifford_zero_magic}
\end{equation}
Leaving the $A$ boundary open, the same normalized sum gives the moments
of uniformly distributed stabilizer states on $A$. Thus, within the
diagonal approximation, averaging the PE over the random Clifford unitary
$U$ gives the uniform stabilizer ensemble, with the same bulk free-energy
density as the surrounding Haar phase.

Finite-replica enumerations confirm that $\mathfrak S_{2q}$ exhausts the
leading configurations for $q=4,5$ at this Clifford point. For $q=4$, there
are $30$ configurations in $\mathfrak S_{2q}$: $24$ Haar permutations and
six additional ones. For $q=5$, the enumeration in
Appendix~\ref{appendix:k10_enumeration} finds $120$ Haar permutations and
$150$ additional ones, as predicted.
A proof that this family exhausts the leading configurations for general
integer $q$ is left for future work.

At this Clifford point, however, the PE does not concentrate around its
average over the random Clifford unitary $U$. For fixed $U$, the projected
states share the same stabilizer tableau up to signs and are therefore
related by Pauli operators. The PE is thus supported on a single Pauli
orbit, rather than on all stabilizer states. The uniform stabilizer
ensemble arises only after averaging over $U$.

\section{Scaling collapse for magic transition} \label{app:scalingcollapse}

Here we describe the method used for obtaining the critical point $\kappa_c$ and scaling exponent $\nu$ in Fig.~\ref{fig:magic_mixed}. 
We use the scaling ansatz
\begin{equation}
\overline{R}_M(\kappa, N) = F\!\left[(\kappa - \kappa_c)\, N^{1/\nu}\right].
\label{eq:scaling_ansatz}
\end{equation}
We introduce the rescaled variables
\begin{equation}
x_i = (\kappa_i - \kappa_c)\, N_{i}^{1/\nu}, 
\qquad 
y_i = \overline{R}_M(\kappa_i, N_{i}),
\end{equation}
where $i = 1 ,\dots n_{\rm pts}$ labels all data points in the regime $0.45\le \kappa \le 0.80$ sorted according to increasing $x_i$. We then define the cost function
\begin{equation}
\mathcal{C}(\kappa_c, \nu) = \frac{1}{n_{\rm pts}-2} \sum_{i=2}^{n_{\rm pts}-1} \left( y_i - \bar{y}_i \right)^2,
\label{eq:cost_function}
\end{equation}
where $\bar{y}_i$ is a local linear interpolation of neighboring points,
\begin{equation}
\bar{y}_i = 
\frac{(x_{i+1} - x_i)\, y_{i-1} - (x_{i-1} - x_i)\, y_{i+1}}
{x_{i+1} - x_{i-1}}.
\label{eq:interpolation}
\end{equation}
The optimal parameters $(\kappa_c, \nu)$ are obtained by minimizing $\mathcal{C}(\kappa_c, \nu)$. To give an estimate of uncertainties, we consider the region in parameter space satisfying $\mathcal{C} \leq 2\, \mathcal{C}_{\min}$, shown in Fig.~\ref{fig:magic_mixed}. Results are reported in the main text. 

\bibliographystyle{quantum}
\bibliography{replicas}

\end{document}